\documentclass[a4paper, 11 pt]{article}
\pdfoutput = 1

\usepackage{jheppub, bm}
\usepackage[utf8]{inputenc}
\usepackage{xcolor}

\usepackage{graphicx} 
\usepackage[export]{adjustbox}
\usepackage{subcaption} 
\usepackage{caption}
\usepackage{comment}

\usepackage{amssymb,mathrsfs}
\usepackage{slashed} 
\usepackage{physics} 
\usepackage[capitalise]{cleveref} 

\usepackage{hyperref}

\newcommand{\nn}{\nonumber}
\newcommand{\bef}{\begin{figure}[t]\centering}
\newcommand{\eef}{\end{figure}}
\def\bea#1\eea{\begin{align}#1\end{align}}
\def \be  {\begin{equation}}
\def \ee  {\end{equation}}
\def \ba  {\begin{eqnarray}}
\def \ea  {\end{eqnarray}}

\allowdisplaybreaks[2]
	
\title{Resummed Power Corrections in Deeply Virtual Compton Scattering with Nuclei}

\author[a,b]{John Terry,}
\author[a]{Ivan Vitev,}
\author[a,c,d]{Weiyao Ke,}
\author[e]{and Shohini Bhattacharya}

\affiliation[a]{Theoretical Division, Los Alamos National Laboratory, Los Alamos, New Mexico 87545, USA}
\affiliation[b]{Physics Division, Argonne National Laboratory, Lemont, Illinois 60439, USA}
\affiliation[c]{Institute of Particle Physics and Key Laboratory of Quark and Lepton Physics (MOE), Central China Normal University, Wuhan, Hubei, 430079, China}
\affiliation[d]{South China Center for Particle and Nuclear Physics, Southern Center for Nuclear-Science Theory (SCNT), Institute of Modern Physics, Chinese Academy of Sciences, Huizhou 516000, China}
\affiliation[e]{Physics Department, University of Connecticut, Storrs, CT 06269-3046, USA}

\emailAdd{terryj@anl.gov}
\emailAdd{ivitev@lanl.gov}
\emailAdd{weiyaoke@ccnu.edu.cn}
\emailAdd{shohinib@uconn.edu}

\abstract{
In this paper, we develop a theoretical framework for exploring the spatial partonic structure of nuclei in Deeply Virtual Compton Scattering (DVCS).
We demonstrate that nuclear-enhanced power corrections enter through field-strength insertions and resum these insertions to all orders.
We then demonstrate that the resummation of these corrections results in an effective shift in the longitudinal momentum fractions entering nuclear generalized parton distributions (GPDs).
We find that the shift that enters into this process is governed by the jet transport coefficient and we uncover a helicity-odd generalization of the jet transport coefficient. 
To generate theoretical predictions, we first constrain the free proton GPDs using Jefferson Lab measurements of the DVCS cross section. We then construct a phenomenological description of nuclear GPDs and provide predictions for nuclear DVCS observables at Jefferson Lab and the Electron–Ion Collider (EIC). Our analysis highlights the sensitivity of exclusive scattering to coherent multiple scattering through the nuclear medium. The resulting framework provides a foundation for a broader program of imaging the partonic structure and dynamics of cold nuclear matter at Jefferson Lab and the EIC.
}

\begin{document}
\preprint{LA-UR-25-31549}
\maketitle

\section{Introduction}
\label{sec:introduction}

Understanding the partonic structure of hadrons and nuclei is a central objective of modern nuclear physics and of the Electron--Ion Collider (EIC) program~\cite{Accardi:2012qut,AbdulKhalek:2021gbh}. Generalized parton distributions (GPDs) provide a framework for this investigation by relating longitudinal momentum fractions to transverse spatial information~\cite{Muller:1994ses,Ji:1996ek,Diehl:2003ny,Belitsky:2005qn}. At zero skewness, their transverse Fourier transforms admit an impact-parameter interpretation~\cite{Burkardt:2000za}. Deeply virtual Compton scattering (DVCS) accesses these distributions through the factorization of its leading-twist amplitude~\cite{Ji:1996nm,Collins:1998be}, while interference with the Bethe--Heitler process provides sensitivity to its real and imaginary parts \cite{Belitsky:2001ns}. In a nucleus, the spatial information carried by this amplitude is accompanied by sensitivity to coherent interactions with the surrounding nuclear matter. A systematic treatment of these interactions is therefore a natural part of nuclear imaging. In this work, we develop an off-forward formalism for nuclear-enhanced higher-twist corrections and resum a class of coherent multiple-scattering contributions to the Compton amplitude.

Global analyses of nuclear parton distribution functions (PDFs) have established a quantitative understanding of nuclear modifications to longitudinal parton momentum distributions \cite{Eskola:2016oht,Kovarik:2015cma,AbdulKhalek:2020yuc,Eskola:2021nhw,AbdulKhalek:2022fyi}. Complementary studies of nuclear transverse-momentum-dependent distributions and observables have investigated transverse momentum dependence and partonic correlations \cite{Alrashed:2021csd,Fang:2023thw,Gao:2023ulg}. Nuclear generalized parton distributions (GPDs) extend these investigations to off-forward scattering, providing access to the interplay between partonic momentum distributions and the spatial structure of nuclei. Early theoretical studies investigated nuclear binding, nucleon off-shellness, and coherent nuclear effects in deeply virtual Compton scattering (DVCS) \cite{Liuti:2005qj,Freund:2003wm,Guzey:2003jh}. Subsequent impulse-approximation calculations for helium-4 \cite{Fucini:2018gso,Fucini:2020lxi} and polarized helium-3 \cite{Rinaldi:2012pj,Rinaldi:2012ft} have provided quantitative nucleonic baselines, including sensitivity to neutron GPDs and the distinction between coherent and incoherent scattering channels \cite{Guzey:2008th}. More recently, projections for coherent DVCS on polarized helium-3 at the Electron-Ion Collider have investigated the sensitivity of spin asymmetries to nuclear Compton form factors \cite{Pybus:2026udh}. Within the impulse approximation, the hard probe interacts with a parton in a single bound nucleon, while the remaining nucleons act as spectators. Nuclear binding and Fermi motion are incorporated through nuclear momentum distributions and spectral functions, but additional rescattering of the struck partonic system with spectator nucleons is not treated explicitly. Perturbative and kinematic power corrections have also been investigated in studies of helium-4 nuclear tomography \cite{Martinez-Fernandez:2026web,Martinez-Fernandez:2026zog}. More recently, nuclear DVCS has been explored as a probe of the $D$-term in nuclear matter \cite{Guo:2026lzw}. Building upon these developments, the present work addresses an additional source of nuclear modifications arising from coherent multiple scattering of the struck quark with the surrounding nuclear medium. We systematically organize these interactions in an off-forward higher-twist expansion of the Compton amplitude and resum the leading nuclear size enhanced power corrections.

The relevance of the interactions we study is closely tied to longitudinal coherence. In the target rest frame, the characteristic Ioffe length grows parametrically as $n \cdot \zeta_C\sim 1/(M|x|)$, where $M$ is the nucleon mass and $x$ is defined relative to the nucleon longitudinal momentum \cite{Ioffe:1969kf,Frankfurt:2011cs}. Decreasing $|x|$ can therefore bring the coherence length into the range of internucleon separations and, eventually, the nuclear extent. Scattering from several nucleons can then contribute coherently, making the longitudinal momentum fraction a handle on multi-nucleon dynamics. The relevant distances are determined jointly by propagation phases and nuclear matrix elements. The former control interference, while the latter weight the available spatial configurations. Nuclear imaging consequently involves both the distribution of partons and the distances over which their interactions remain coherent.

This interplay between geometry and coherence is already central to small-$x$ diffraction. In the color-dipole picture, a long-lived quark--anti-quark fluctuation of the virtual photon scatters from the target \cite{Nikolaev:1990ja,Mueller:1993rr}. Impact-parameter-dependent dipole models use this description for inclusive scattering, DVCS, and exclusive vector-meson production \cite{Kowalski:2003hm,Kowalski:2006hc}. Coherent diffraction probes the average transverse scattering profile, whereas incoherent diffraction is sensitive to its fluctuations \cite{Mantysaari:2016jaz,Lappi:2010dd}. Applications to ultraperipheral nuclear collisions connect these measurements to nuclear geometry, nucleon substructure, and saturation effects \cite{Mantysaari:2017dwh,Mantysaari:2022sux,Mantysaari:2023xcu}. In Ref.~\cite{Salazar:2019ncp}, the authors further showed how coherent diffractive dijet production in impact-parameter-dependent saturation models resolves the geometry and angular structure of the dipole amplitude through target recoil and dijet correlations. These studies demonstrate how coherent processes expose the spatial organization of small-$x$ gluon fields. They also motivate a complementary question for GPD-dependent processes: how can the multiple interactions responsible for this sensitivity be organized systematically in an off-forward operator expansion?

The Compton amplitude provides a useful starting point for our study because it connects inclusive and exclusive observables within a common current correlator. Its forward discontinuity determines the hadronic tensor in deep inelastic scattering (DIS), while DVCS probes the full amplitude between hadronic states of different momenta. We begin with double deeply virtual Compton scattering (DDVCS), in which both photons are virtual. The additional photon virtuality allows the momentum fraction selected by the hard coefficient to vary independently of the skewness \cite{Belitsky:2002tf,Guidal:2002kt}, providing further access to the longitudinal structure of GPDs and motivating proposed measurements at Jefferson Lab and the EIC \cite{Zhao:2021zsm,Alvarado:2025uaj}. Working at the level of this amplitude allows us to understand how inclusive multiple-scattering mechanisms enter exclusive observables with nonzero momentum transfer.

The higher-twist expansion provides an operator framework for the evaluation of multiple scattering. Additional parton fields encode interactions beyond the leading-twist approximation, and longitudinal integrations can enhance their contributions in an extended nuclear target \cite{Luo:1994np}. The resulting hierarchy also offers a connection to the organization of multiple scattering in dense gluon fields and nonlinear small-$x$ evolution \cite{McLerran:1993ni,Kovchegov:1999yj}. A concrete example is the matching established in Ref.~\cite{Fu:2024sba} between Color Glass Condensate and high-twist descriptions through twist four for direct photon production in proton--nucleus collisions.

For inclusive DIS, the authors of Refs.~\cite{Qiu:2003vd,Qiu:2004qk} further organize nuclear-enhanced corrections through successive gluon-pair exchanges. Under conventional nuclear-size scaling, the characteristic expansion parameter is of order $A^{1/3}\Lambda_{\mathrm{QCD}}^2/Q^2$, where $A$ is the mass number of the nucleus, and the suppression by the hard scale competes with the sizeable longitudinal extent over which additional interactions can occur. When this enhancement makes successive terms important, resummation is needed to assess their combined effect. Within the approximations of that framework, the resummed contribution appears as a shift of the momentum fraction entering the PDFs. Applications to hadron and open-charm production \cite{Qiu:2004da,Vitev:2006bi}, together with higher-twist treatments of medium-induced radiation in DIS \cite{Guo:2000nz,Wang:2001ifa}, have shown how nuclear correlations and longitudinal interference are manifested across different observables. Coherent diffraction also underlies descriptions of leading-twist nuclear shadowing \cite{Frankfurt:2003zd,Goeke:2009tu,Frankfurt:2011cs}. Bringing these perspectives into an exclusive nucleon and nuclear imaging program requires keeping their operator content distinct: leading-twist nuclear modifications enter nuclear GPDs, while dynamical higher-twist corrections involve additional multiparton matrix elements.

Our formalism develops the off-forward treatment needed to investigate the latter contributions in DVCS. Starting from the Compton tensor, we construct a light-cone operator expansion with multiple gluon interactions along the intermediate quark line, retaining the momentum transfer, skewness, propagation phases, and longitudinal ordering, and organize the interactions into paired gluon field-strength insertions. In an independent-scattering approximation with a helicity-even, isotropic spectator correlation, the selected nuclear-enhanced series can be resummed to all orders into a longitudinal momentum-fraction shift in the GPD convolution. The forward limit and discontinuity of the Compton tensor connect the result directly to inclusive scattering, and the shifted function describes the rescattering-modified amplitude rather than a universal leading-twist nuclear GPD. The spectator correlations are closely related to those defining the jet transport coefficient $\hat q$~\cite{Vitev:2007ve,Kang:2011bp,Kang:2015mta,Ke:2022gkq}, which is constrained by twist-four analyses of broadening in semi-inclusive DIS and Drell--Yan production~\cite{Kang:2013raa,Kang:2016ron}, global extractions in cold nuclear matter~\cite{Ru:2019qvz}, and electron--jet and hadron-broadening studies for the EIC~\cite{Arratia:2019vju,Ru:2023ars}. Our expansion also identifies antisymmetric transverse gluonic operators that motivate a helicity-odd jet transport coefficient, whose systematic treatment we leave to future work. Initial results were reported in Ref.~\cite{Terry:2026nnj}, and the sensitivity of coherent DVCS to the spatial distribution of the jet transport coefficient was studied in Ref.~\cite{Terry:2026upi}.

Reliable nuclear predictions require a controlled proton baseline. HERA cross sections constrain the momentum-transfer dependence~\cite{H1:2005gdw,H1:2007vrx,ZEUS:2008hcd} and beam-charge asymmetries test Bethe--Heitler interference~\cite{H1:2009wnw}, while Jefferson Lab measurements probe scaling, large-$x_B$ behavior~\cite{JeffersonLabHallA:2006prd,JeffersonLabHallA:2022pnx}, and beam- and target-spin sensitivity to Compton form factors (CFFs)~\cite{CLAS:2008ahu,CLAS:2015bqi}; together these underpin GPD phenomenology~\cite{Kumericki:2016ehc}. We use a double-distribution parameterization~\cite{Radyushkin:1998es,Radyushkin:2011dh,Radyushkin:2013hca} constrained by the helicity-independent and helicity-dependent Hall~A cross sections of Ref.~\cite{Defurne:2017paw}, and extend it to heavy nuclei using proton and neutron inputs, realistic nuclear densities, and the rescattering shift. We then study helicity-dependent cross sections for lead at Jefferson Lab and gold at the EIC, which at our accuracy probe the imaginary part of the Compton amplitude through Bethe--Heitler interference. Light nuclei lie outside the region where the resummed corrections are controlled; for helium-4 this region lies beyond the kinematics of the existing coherent measurements~\cite{CLAS:2017udk}.

The remainder of this paper is organized as follows. Sec.~\ref{sec:Vacuum} reviews the kinematics, factorization, operator product expansion, and renormalization-group evolution of the off-forward Compton amplitude on a nucleon, together with its DIS and DVCS limits. Sec.~\ref{sec:proton-spacetime} develops the position-space picture of the proton amplitude, including the Ioffe coherence length and the formation length of the outgoing photon. Sec.~\ref{sec:PC} extends the analysis to nuclear targets, discussing the partonically correlated region, the power counting of nuclear-enhanced corrections, and the operator expansion with paired field-strength insertions. Sec.~\ref{sec:nGPDs} evaluates the nuclear matrix elements at twist two and twist four, relates the twist-four correlator to the jet transport coefficient, resums the multiple-scattering series, and compares the result with the DIS resummation of Ref.~\cite{Qiu:2003vd}. Sec.~\ref{sec:proton-Numerics} presents the proton GPD parameterization and its fit to Hall~A data, and Sec.~\ref{sec:n-Numerics} introduces the nuclear model and predictions for Jefferson Lab and the EIC. Sec.~\ref{sec:conclusions} summarizes our conclusions. Additional kinematic relations, Bethe--Heitler tensors, details of the method-of-regions analysis, the relation to transverse-momentum broadening, and the evaluation of the coherent path distribution are given in the appendices.

\section{Review of off-forward Compton scattering}
\label{sec:Vacuum}

In this section we review the leading-power description of off-forward Compton scattering on a free nucleon, which serves as a baseline for the nuclear processes. We work with DDVCS, whose Compton tensor contains both the DVCS amplitude and, through its forward discontinuity, the DIS hadronic tensor.

In Sec.~\ref{sec:kinematics-sym}, we introduce the symmetric frame and the kinematic variables. Sec.~\ref{subsec:Fact} decomposes the cross section into DDVCS, Bethe--Heitler, and interference contributions, isolating the Compton tensor. In Sec.~\ref{sec:power-counting}, we derive the leading-power Compton tensor in terms of quark GPDs, keeping the propagator poles and the separation between the current insertions explicit. Sec.~\ref{sec:gpd-rg} summarizes the evolution of the GPDs and coefficient functions, and Sec.~\ref{sec:dis-dvcs-limits} obtains the DIS and DVCS limits, which will serve as checks on the nuclear results.

\subsection{Kinematics}
\label{sec:kinematics-sym}

\begin{figure}[hbt]
    \centering
    \includegraphics[width=0.55\linewidth]{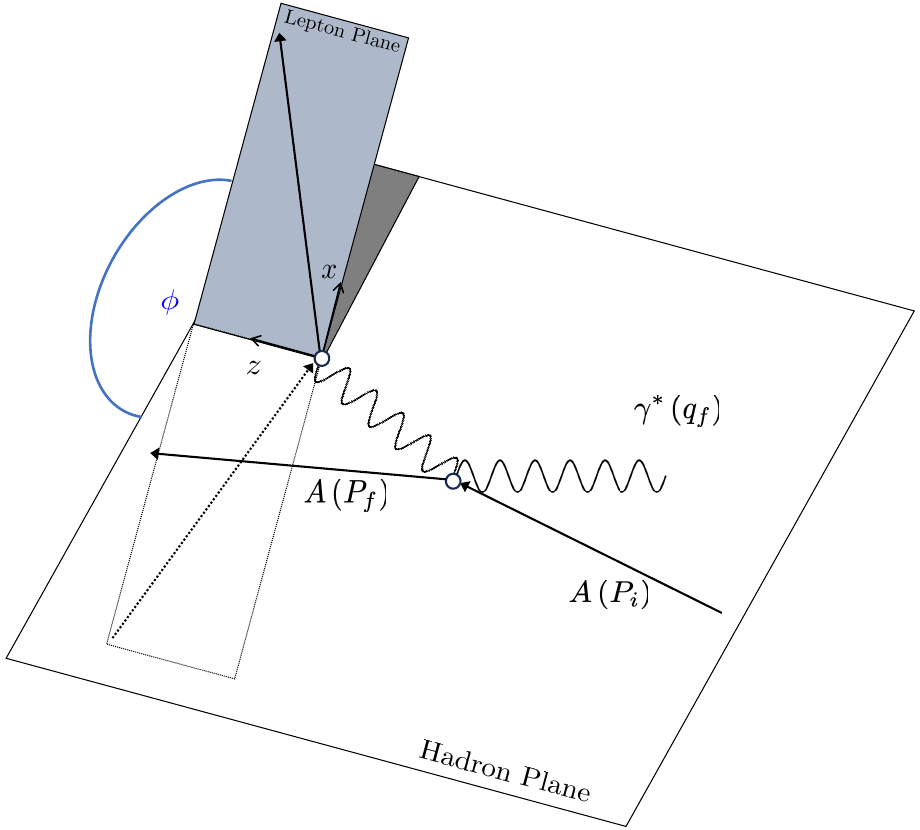}
    \caption{The lepton-scattering and Compton production planes in DDVCS at leading power.}
    \label{fig:kinematics}
\end{figure}

In this section, we provide the relevant kinematics. However, we leave the details of the derivation of these kinematics to App.~\ref{App:Kin}.

We consider the DDVCS process,
\begin{equation}
  e(\ell_i)+p(P_i)\to e(\ell_f)+p(P_f)+\gamma^*(q_f),
  \qquad q_i=\ell_i-\ell_f,
  \label{eq:kin-ddvcs-process}
\end{equation}
where the final-state photon decays into a lepton pair. For our analysis, we use the symmetric frame of Fig.~\ref{fig:kinematics}, in which the average hadron momentum $P$ has no transverse component and the incoming and outgoing protons carry opposite transverse momenta. To parameterize these momenta, we introduce light-like vectors $n$ and $\bar n$ satisfying $n\cdot\bar n=2$ and list light-cone components in the order
$(\bar n\cdot v,n\cdot v,v_\perp)$, so that
$v^2=(\bar n\cdot v)(n\cdot v)-|v_\perp|^2$. Here $n^\mu = (1,0,0,1)$ and $\bar{n}^\mu = (1,0,0,-1)$. In this frame, the relevant external momenta entering into the hadronic amplitude for an incoming and outgoing hadron of mass $M$ are given by
\begin{align}
    P_i^\mu
    &=
    \bar{n}\cdot P\left(
        1+\xi,
        \frac{\Delta_\perp^2 + 4 M^2}{4 (\bar{n}\cdot P)^2 \left(1+\xi\right)},
        -\frac{\bm\Delta_\perp}{2 \bar{n}\cdot P}
    \right),
    &
    q_i^\mu
    &=
    \bar{n}\cdot P\left(
        -2\xi' ,
        2 \xi',
        \frac{\bm\Delta_\perp}{2\bar{n}\cdot P}
    \right),
    \label{eq:pq}
    \\
    P_f^\mu
    &=
    \bar{n}\cdot P\left(
        1-\xi,
        \frac{\Delta_\perp^2 + 4 M^2}{4 (\bar{n}\cdot P)^2 \left(1-\xi\right)},
        \frac{\bm\Delta_\perp}{2 \bar{n}\cdot P}
    \right),
    &
    q_f^\mu
    &=
    \bar{n}\cdot P\left(
        2(\xi - \xi'),
        2\xi',
        -\frac{\bm\Delta_\perp}{2\bar{n}\cdot P}
    \right), \nn
\end{align}
where $\bar{n}\cdot P = Q/2\xi'$ is fixed from $q_i^2 = -Q^2$ while we denote the invariant mass of the final-state photon as $q_f^2 = {Q'}^2$. 
Additionally, $\bm{\Delta}_\perp$ denotes the transverse component of the momentum transfer $\Delta=P_f-P_i$, and with $t=\Delta^2$ its magnitude-squared is given by
\begin{align}
    \Delta_\perp^2
    \equiv
    \left|\bm\Delta_\perp\right|^2
    =
    -4M^2\xi^2+\xi^2t-t,
\end{align}
while it makes an azimuthal angle $\phi$ with the leptonic plane. In the expressions for the photon momenta we keep only the leading term in each component, dropping corrections of relative order $M^2/Q^2$ and $t/Q^2$. With $\Delta = P_f-P_i$, $P = (P_i+P_f)/2$, and $q = (q_i+q_f)/2$, the skewness variables are defined by
\begin{align}
    \xi = -\frac{\bar n\cdot\Delta}{2\,\bar n\cdot P},
    \qquad
    \xi' = -\frac{\bar n\cdot q_i}{2\,\bar n\cdot P},
    \qquad
    \rho \equiv 2\xi'-\xi.
\end{align}
In terms of invariants,
\begin{align}
    \xi = -\frac{\Delta\cdot q}{2\,P\cdot q}
          + \mathcal{O}\!\left(\frac{M^2}{Q^2},\frac{t}{Q^2}\right),
    \qquad
    \rho = -\frac{q^2}{2\, P\cdot q}
          + \mathcal{O}\!\left(\frac{M^2}{Q^2},\frac{t}{Q^2}\right).
\end{align}
Lastly, the usual DIS kinematic variables are given by
\begin{equation}
  x_B=\frac{Q^2}{2P_i\cdot q_i} = \frac{2\xi'}{1+\xi},
  \qquad
  y=\frac{P_i\cdot q_i}{P_i\cdot\ell_i},
  \label{eq:kin-xb-y}
\end{equation}
where we have dropped power corrections in the definition of $x_B$.

\subsection{Lorentz structure}
\label{subsec:Fact}

Having parameterized the momenta of the hadrons and photons, the differential cross section for DDVCS can then be written as~\cite{Deja:2023ahc}
\begin{align}
\frac{d\sigma}{dx_B\,dQ^2\,dQ'^2\,d|t|\,d\phi\,d\Omega_\ell} = & \frac{\alpha_{\rm em}^3}{16(2\pi)^3}\frac{x_B y^2}{Q^4\sqrt{1+\gamma^2}}
\left[
\mathcal{T}^{\mu\alpha}
\,
\mathcal{L}^{(e)}_{\alpha\beta}
\,
\frac{\alpha_{\rm em}}{{Q'}^2}\mathcal{L}^{(\ell)}_{\mu\nu }
\,
\bar{\mathcal{T}}^{\nu\beta}
\right]
(\xi, \xi', t, y, Q, \phi, \Omega_\ell) \nn \\
& + \mathcal{O}\left(\frac{\Lambda_{\rm QCD}^2}{Q^2}\right),
\label{eq:ddvcs}
\end{align}
where $\alpha_{\rm em}$ is the electromagnetic coupling constant, $\gamma = 2Mx_B/Q$, and $\Omega_\ell$ is the differential solid angle of the final-state leptons. The term on the right-hand side contains the contributions from both leptonic tensors, as well as the hadronic contributions entering into each amplitude.

To make the functional dependence transparent, we now write
\begin{align}
\left[
\mathcal{T}^{\mu\alpha}
\,
\mathcal{L}^{(e)}_{\alpha\beta}
\,
\frac{\alpha_{\rm em}}{{Q'}^2}\mathcal{L}^{(\ell)}_{\mu\nu}
\,
\bar{\mathcal{T}}^{\nu\beta}
\right]
& (\xi, \xi', t, y, Q, \phi, \Omega_\ell)
=
\frac{\alpha_{\rm em}}{{Q'}^2} \mathcal{L}^{(\ell)}_{\mu\nu}\left(\xi, \xi', Q, \Omega_\ell\right) \nn \\
\times & \Big[  \mathcal{T}^{\mu\alpha}_{\rm DDVCS}\left(\xi, \xi', t, Q\right)\,
\mathcal{L}^{(e)}_{\alpha\beta\,{\rm DDVCS}}\left(y, Q, \phi\right)\,
\bar{\mathcal{T}}^{\nu\beta}_{\rm DDVCS}\left(\xi, \xi', t, Q\right)
\nn\\
+ &
\mathcal{T}^{\alpha}_{\rm BH}\left(\xi, \xi', t, Q\right)\,
\mathcal{L}^{(e)\,\mu\nu}_{\alpha\beta\,{\rm BH}}\left(\xi, \xi', t, y, Q, \phi\right)\,
\bar{\mathcal{T}}^{\beta}_{\rm BH}\left(\xi, \xi', t, Q\right)
\nn\\
+ &
\mathcal{T}^{\mu\alpha}_{\rm DDVCS}\left(\xi, \xi', t, Q\right)\,
\mathcal{L}^{(e)\,\nu}_{\alpha\beta\,{\rm I}}\left(\xi, \xi', t, y, Q, \phi\right)\,
\bar{\mathcal{T}}^{\beta}_{\rm BH}\left(\xi, \xi', t, Q\right)
\nn\\
+ &
\mathcal{T}^{\alpha}_{\rm BH}\left(\xi, \xi', t, Q\right)\,
\bar{\mathcal{L}}^{(e)\,\mu}_{\alpha\beta\,{\rm I}}\left(\xi, \xi', t, y, Q, \phi\right)\,
\bar{\mathcal{T}}^{\nu\beta}_{\rm DDVCS}\left(\xi, \xi', t, Q\right)
\Big].
\label{eq:BHDVCS}
\end{align}
The first term inside the brackets corresponds to the pure DDVCS contribution. It consists of the DDVCS amplitude multiplied by its complex conjugate together with the corresponding electron-line leptonic tensor. The second term is the pure Bethe--Heitler contribution. It involves the BH amplitude and its complex conjugate together with the BH electron-line leptonic tensor. The third and fourth terms correspond to the interference between the DDVCS and BH photon production mechanisms. Together, these terms generate the real interference contribution to the cross section.

In Eq.~\eqref{eq:BHDVCS}, $\mathcal{T}^{\mu\alpha}$ denotes the hadronic production amplitude for the time-like photon, where the Lorentz index $\alpha$ corresponds to the incoming virtual photon and the Lorentz index $\mu$ corresponds to the outgoing time-like photon. The barred quantity $\bar{\mathcal{T}}^{\nu\beta}$ is the complex-conjugate amplitude. The DDVCS amplitude, $\mathcal{T}^{\mu\alpha}_{\rm DDVCS}\left(\xi,\xi',t,Q\right)$, depends on $\xi$ and $t$ because these variables characterize the nonperturbative hadronic transition. The amplitude depends on both $Q$ and $\xi'$ because the incoming and outgoing photons are both off-shell in the double deeply virtual process. In contrast, the Bethe--Heitler amplitude, $\mathcal{T}^{\alpha}_{\rm BH}(\xi,\xi',t,Q)$, carries only the single Lorentz index $\alpha$ of the exchanged photon, of momentum $\Delta$, and depends on $\xi$, $\xi'$, $t$, and $Q$. In this case the hadronic structure enters through the elastic proton matrix element, while the time-like photon decay is treated separately through the final-state leptonic tensor.

The tensor $\mathcal{L}^{(e)}_{\alpha\beta}$ denotes the leptonic tensor associated with the incoming electron line. This tensor encodes the purely leptonic kinematic factors generated by the incoming and scattered electron and carries the photon indices that contract with the hadronic amplitude. The DDVCS leptonic tensor, $\mathcal{L}^{(e)}_{\alpha\beta\,{\rm DDVCS}}\left(y,Q,\phi\right)$, depends on $y$ and $Q$ because it is constructed from the incoming lepton kinematics only. It also depends on $\phi$, which determines the orientation of the lepton scattering plane relative to the hadronic plane and, therefore, controls the angular harmonics appearing in the cross section. The BH leptonic tensor, $\mathcal{L}^{(e)\,\mu\nu}_{\alpha\beta\,{\rm BH}}\left(\xi,\xi',t,y,Q,\phi\right)$, carries the additional indices $\mu,\nu$ associated with the time-like photon emitted on the electron line and depends on $\xi$, $\xi'$, $t$, $y$, $Q$, and $\phi$. This additional dependence arises because the electron propagators appearing in the Bethe--Heitler diagrams depend on the kinematics of both the incoming space-like photon and the outgoing time-like photon. The interference leptonic tensor, $\mathcal{L}^{(e)\,\nu}_{\alpha\beta\,{\rm I}}\left(\xi,\xi',t,y,Q,\phi\right)$, carries the single time-like-photon index $\nu$ inherited from the BH side of the interference, and also depends on $\xi$, $\xi'$, $t$, $y$, $Q$, and $\phi$ for the same reason as the BH leptonic tensor. Finally,  $\mathcal{L}^{(\ell)}_{\mu\nu}\left(\xi,\xi',Q,\Omega_\ell\right)$ is  the leptonic decay tensor associated with the decay of the time-like photon into the final-state lepton pair. This tensor depends on $Q'$ and $\Omega_\ell$ because it describes the angular distribution of the decay leptons in the rest frame of the time-like photon. 
Additional discussion and definitions of the tensors that enter Eq.~(\ref{eq:BHDVCS})  can be found in App.~\ref{appendix:Tensors}. Our focus in this paper is on deriving nuclear power corrections to the Compton tensor. We avoid further discussion of the other terms entering into the differential cross section at this point.

\subsection{Power counting the Compton amplitude}
\label{sec:power-counting}

The hadronic amplitude entering in the DDVCS contribution to the cross section is determined by the Compton tensor,
\begin{align}
  \mathcal T_{\rm DDVCS}^{\mu\alpha}(\xi,\xi',t,Q)
  &=\int d^4\zeta\,e^{iq_f\cdot\zeta}
    \langle p(P_f)|T\{J^\mu(\zeta)J^\alpha(0)\}|p(P_i)\rangle,
  \label{eq:compton-tensor}
\end{align}
where $J^\mu=\sum_q e_q\bar\psi_q\gamma^\mu\psi_q$ and $e_q$ denotes the quark charge in units of the positron charge. We first identify the momentum regions relevant to this tensor and then construct its leading-power operator product expansion.

We work in the generalized Bjorken regime,
\begin{align}
Q^2 \gg |t|,\,M^2,\,\Lambda_{\rm QCD}^2 ,
\end{align}
and introduce the small expansion parameter
\begin{align}
\lambda \sim \frac{\Lambda_{\rm QCD}}{Q}.
\end{align}
This expansion parameter will be used in our simplification of the hadronic amplitude.
\begin{figure}[t]
  \centering
  \includegraphics[width=0.49\linewidth]{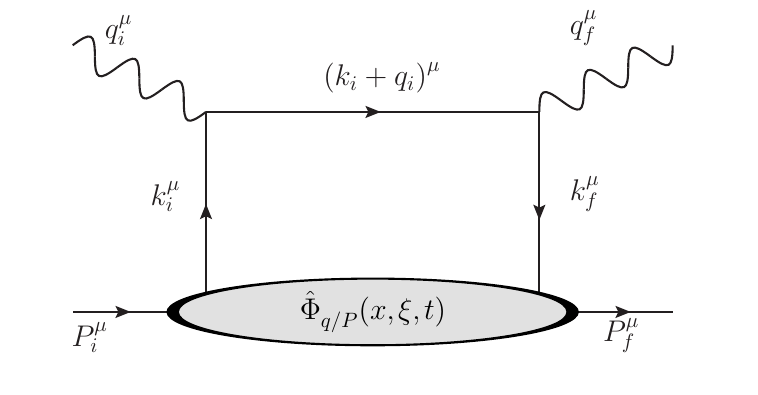}
  \hfill
  \includegraphics[width=0.49\linewidth]{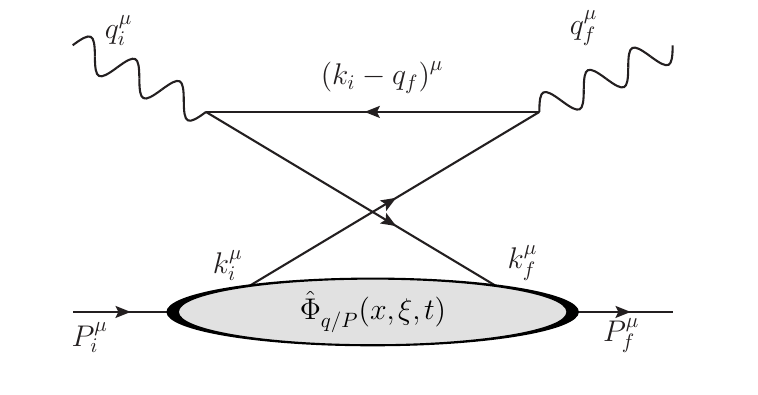}
  \caption{Tree-level contributions to the Compton tensor. Left: the $s$-channel sub-process associated with the quark contributions in the DIS limit. Right: the $u$-channel sub-process associated with the anti-quark contributions in the DIS limit.}
  \label{fig:tree}
\end{figure}
The average partonic fraction $x$ is defined by
\begin{align}
  \bar n\cdot k_i=(x+\xi)\, \bar n\cdot P,
  \qquad
  \bar n\cdot k_f=(x-\xi)\, \bar n\cdot P.
  \label{eq:parton-fractions}
\end{align}
It is an integration variable and differs from the measured Bjorken variable $x_B$. The external quark momenta have the collinear scaling
\begin{align}
  k_{i/f}^\mu\sim\bar n\cdot P\,(1,\lambda^2,\lambda),
  \label{eq:quark-collinear-scaling}
\end{align}
where components are ordered as $(\bar n\cdot k,n\cdot k,k_\perp)$. We refer to the components that go like $\bar{n}\cdot P$ and $\bar{n}\cdot P \lambda^2$ as the large and the small components, respectively.

The virtualities of the off-shell quarks in the $s$ and $u$-channels  are given by
\begin{align}
  k_s^2&=\frac{Q^2}{2\xi'}(x-\rho)
          +\mathcal O\left(\lambda^2 Q^2\right),
  &k_u^2&=-\frac{Q^2}{2\xi'}(x+\rho)
          +\mathcal O\left(\lambda^2 Q^2\right),
  \label{eq:tree-virtualities}
\end{align}
and the propagators contain poles at $x=\pm \rho$.
At tree level (Fig.~\ref{fig:tree}), contracting the intermediate quark gives
\begin{align}
  T\{J^\mu(\zeta)J^\alpha(0)\}
  \simeq\sum_q e_q^2\Big[
  &\bar\chi_c^q(\zeta)\gamma^\mu\Delta(\zeta)
     \gamma^\alpha\chi_c^q(0)+ \bar\chi_c^q(0)\gamma^\alpha\Delta(-\zeta)
     \gamma^\mu\chi_c^q(\zeta)\Big],
  \label{eq:vacuum-current-product}
\end{align}
as the contribution to Eq.~(\ref{eq:compton-tensor}). The first term is the $s$-channel contribution while the second term is the $u$-channel contribution. 
Here, $\chi_c^q$ denotes a collinear quark field and $\Delta(\zeta)$ is the free massless Feynman propagator, to be  distinguished from the momentum transfer $\Delta^\mu$. We use the following momentum-space representation
\begin{align}
  \Delta(\zeta)
  &=\int\frac{d^4k}{(2\pi)^4}\,
    e^{-ik\cdot\zeta}\frac{i\slashed k}{k^2+i0},
  \label{eq:vacuum-propagator-fourier}
  \\
  \bar\chi_c^q(\zeta)
  &=\int\frac{d^4k_f}{(2\pi)^4}\,
    e^{ik_f\cdot\zeta}\bar\chi_c^q(k_f),
  &
  \chi_c^q(\zeta)
  &=\int\frac{d^4k_i}{(2\pi)^4}\,
    e^{-ik_i\cdot\zeta}\chi_c^q(k_i).
  \label{eq:vacuum-field-fourier}
\end{align}
The opposite phases of the final-state and initial-state fields follow from outgoing and incoming quark momentum flow, respectively.
For the leading transverse Compton amplitude, the collinear spinor projections select the $\slashed{\bar n}$ component of the numerator. Since $n\cdot k_s=Q$ and $n\cdot k_u=-Q$ at leading power, Eq.~\eqref{eq:tree-virtualities} gives
\begin{align}
  \frac{\slashed k_s}{k_s^2+i0}
  =\frac{1}{\bar n\cdot P}
   \frac{\slashed{\bar n}}{2}
   \frac{1}{x-\rho+i0} + \mathcal{O}\left(\frac{\lambda}{\bar{n}\cdot P}\right),
  \nonumber\\
  \frac{\slashed k_u}{k_u^2+i0}
  =\frac{1}{\bar n\cdot P}
   \frac{\slashed{\bar n}}{2}
   \frac{1}{x+\rho-i0}+ \mathcal{O}\left(\frac{\lambda}{\bar{n}\cdot P}\right).
  \label{eq:tree-projections}
\end{align}
The opposite pole prescriptions follow from the opposite signs of $n\cdot k_s$ and $n\cdot k_u$ when the Feynman denominator is reduced to a linear light-cone denominator.
The projected propagators depend only on the large light-cone momentum component. Integrating over the remaining components restricts the field separation to $\zeta^\mu=(n\cdot \zeta)\bar n^\mu/2$. The inverse field transforms then give
\begin{align}
  &\int\frac{d^4k_f}{(2\pi)^4}
  \frac{\bar\chi_c^q(k_f)}
       {\bar n\cdot(k_f+q_f)+i0}
  =\int dx\,\frac{d(n\cdot \zeta)}{4\pi}
   \frac{e^{-i(x-\xi)P\cdot \zeta}}{x-\rho+i0}
   \bar\chi_c^q(\zeta),
  \nonumber\\
  &\int\frac{d^4k_i}{(2\pi)^4}
  \frac{\chi_c^q(k_i)}
       {\bar n\cdot(k_i-q_f)-i0}
  =\int dx\,\frac{d(n\cdot \zeta)}{4\pi}
   \frac{e^{i(x+\xi)P\cdot \zeta}}{x+\rho-i0}
   \chi_c^q(\zeta).
  \label{eq:vacuum-light-ray-fourier}
\end{align}
Here, the longitudinal integration measure supplies a factor $\bar n\cdot P$, which cancels the corresponding factor in the projected propagator, and the inverse transforms of $\bar\chi_c^q(k_f)$  and $\chi_c^q(k_i)$ carry opposite  phases. 

Combining these expressions, we find
\begin{align}
  \mathcal T_{\rm DDVCS}^{\mu\alpha}(\xi,\xi',t,Q)
  \simeq&i\sum_q e_q^2
  \int dx\,\frac{d(n\cdot \zeta)}{4\pi}
  \Bigg[
  \frac{e^{-i(x-\xi)P\cdot \zeta}}{x-\rho+i0}
  \langle p(P_f)|
  \bar\chi_c^q(\zeta)\gamma^\mu
  \frac{\slashed{\bar n}}{2}\gamma^\alpha
  \chi_c^q(0)|p(P_i)\rangle
  \nonumber\\
  &\qquad+
  \frac{e^{i(x+\xi)P\cdot \zeta}}{x+\rho-i0}
  \langle p(P_f)|
  \bar\chi_c^q(0)\gamma^\alpha
  \frac{\slashed{\bar n}}{2}\gamma^\mu
  \chi_c^q(\zeta)|p(P_i)\rangle
  \Bigg].
  \label{eq:vacuum-unsymmetrized-compton}
\end{align}
The first and second terms once again represent the $s$ and $u$-channel contributions, respectively. In the nuclear calculation, additional gluon insertions along the intermediate line introduce further position integrals and propagator denominators. Their Fourier phases and pole prescriptions must therefore be retained before reducing the result to a partonic convolution.
To further simplify the expression, we translate the quark field in each term, making both terms dependent on the same quark correlator
\begin{align}
  \hat\Phi_{q/P}^{lm}(x,\xi,t)
  &=\int\frac{d(n\cdot \zeta)}{4\pi}\,e^{ixP\cdot \zeta}
  \left \langle p(P_f)\left|
  \bar\chi_c^{q\,m}\left(-\frac{\zeta}{2}\right)\chi_c^{q\,l}\left(\frac{\zeta}{2}\right)
  \right |p(P_i) \right\rangle,
  \label{eq:quark-light-ray-correlator}
\end{align}
where the hat denotes a bare quantity. The indices $l,m$ belong to the quark fields. At leading power and tree level, the Compton tensor is
\begin{align}
  \mathcal T_{\rm DDVCS}^{\mu\alpha}(\xi,\xi',t,Q)
  =& i\sum_q e_q^2\int_{-1}^{1}dx \nn \\
  &\times 
  \operatorname{Tr}\!\left[
  \left(
    \frac{\gamma^\mu\slashed{\bar n}\gamma^\alpha}
         {2(x-\rho+i0)}
    +\frac{\gamma^\alpha\slashed{\bar n}\gamma^\mu}
          {2(x+\rho-i0)}
  \right)\hat\Phi_{q/P}(x,\xi,t)
  \right].
  \label{eq:vacuum-compton-factorization}
\end{align}
The integration range follows from the support of the proton correlator~Eq.~(\ref{eq:quark-light-ray-correlator}). Only the chiral-even vector and axial-vector projections contribute to this leading-power transverse amplitude. These projections of the full quark correlator, which we label by $V$ and $\tilde V$ following $H$ and $\tilde H$, are defined by
\begin{align}
  \hat\Phi_{V,q/P}(x,\xi,t)
  &=\operatorname{Tr}\!\left[
      \frac{\slashed{\bar n}}{2}\hat\Phi_{q/P}(x,\xi,t)
    \right],
  &\hat\Phi_{\tilde V,q/P}(x,\xi,t)
  &=\operatorname{Tr}\!\left[
      \frac{\slashed{\bar n}\gamma_5}{2}\hat\Phi_{q/P}(x,\xi,t)
    \right].
  \label{eq:vector-axial-projections}
\end{align}
After projecting out these contributions, the vector and axial-vector projections can be written in terms of the four leading-twist quark GPDs as
\begin{align}
  \Phi_{V,q/P}(x,\xi,t;\mu)
  &=\frac{1}{2\bar n\cdot P}\,
    \bar u(P_f)\left[
      \slashed{\bar n}\,H_{q/P}(x,\xi,t;\mu)
      +\frac{i\sigma^{\bar n\Delta}}{2M}E_{q/P}(x,\xi,t;\mu)
    \right]u(P_i),
    \nonumber\\
  \Phi_{\tilde V,q/P}(x,\xi,t;\mu)
  &=\frac{1}{2\bar n\cdot P}\,
    \bar u(P_f)\left[
      \slashed{\bar n}\gamma_5\,\tilde H_{q/P}(x,\xi,t;\mu)
      +\frac{\bar n\cdot\Delta}{2M}\gamma_5\,\tilde E_{q/P}(x,\xi,t;\mu)
    \right]u(P_i),
  \label{eq:quark-gpd-parametrizations}
\end{align}
written for the renormalized projections at the scale $\mu$ of Sec.~\ref{sec:gpd-rg}. The bare projections $\hat\Phi_{V,q/P}$ and $\hat\Phi_{\tilde V,q/P}$ have the same decomposition in terms of the bare GPDs, which depend on $(x,\xi,t)$. Here $\sigma^{\bar n\Delta}=\bar n_\mu\Delta_\nu\sigma^{\mu\nu}$, with $\sigma^{\mu\nu}=i[\gamma^\mu,\gamma^\nu]/2$. For further details see App.~\ref{appendix:Tensors}.

The symmetric and antisymmetric combinations of the photon vertices then give the coefficient functions. After renormalizing the QCD coupling, their perturbative expansion before collinear subtraction may be written as
\begin{align}
  \hat{C}_{V/\tilde V}(x,\rho, Q) & = \sum_{i = 0}^\infty \left(\frac{\alpha_s}{4\pi}\right)^i \hat{C}_{V/\tilde V}^{(i)}(x,\rho, Q),
\end{align}
where additional kinematic and regulator arguments are suppressed. The tree-level expressions are
\begin{align}
  \hat{C}_{V}^{(0)}(x,\rho, Q) &=\frac{1}{x-\rho+i0}
                +\frac{1}{x+\rho-i0},
  &\hat{C}_{\tilde V}^{(0)}(x,\rho, Q)&=\frac{1}{x-\rho+i0}
                -\frac{1}{x+\rho-i0}.
  \label{eq:ddvcs-vector-axial-kernels}
\end{align}
We use the corresponding Compton form factors
\begin{align}
  \mathcal F_{V/\tilde V}(\xi,\xi',t,Q)
  &=\sum_q e_q^2\int_{-1}^{1}dx\,
    \hat{C}_{V/\tilde V}(x,\rho,Q)\hat{F}_{V/\tilde V,q/P}(x,\xi,t),
  \label{eq:ddvcs-cff-master}
\end{align}
where $\hat{C}_V$ applies to $\hat{F}_{V,q/P}\in\{\hat H_{q/P},\hat E_{q/P}\}$ and $\hat{C}_{\tilde V}$ to
$\hat{F}_{\tilde V,q/P}$, the bare counterparts of $\tilde H_{q/P}$ and $\tilde E_{q/P}$.

\subsection{Renormalization-group evolution}
\label{sec:gpd-rg}

The bare matrix elements of the light-ray operators introduced above contain ultraviolet divergences whose subtraction defines the renormalized GPDs and their dependence on the renormalization group scale $\mu$. The renormalization of each of the GPDs is given by
\begin{align}
  \hat{F}_{V/\tilde V,q/P}\left(x, \xi, t\right)
  &=\left[Z_{V/\tilde V}\otimes F_{V/\tilde V}\right]_{q/P}(x, \xi, t),
\end{align}
where $\otimes$ denotes convolution over longitudinal momentum fractions and summation over parton indices. Additionally, the renormalization of the Wilson coefficient functions is given by
\begin{align}
  \hat{C}_{V/\tilde V,i}(x, \rho, Q)
  &= \sum_j\int_{-1}^{1}dy\,
  C_{V/\tilde V,j}(y, \rho, Q; \mu)\,
  Z^{-1}_{V/\tilde V,ji}(y,x;\xi,\mu,\epsilon),
  \label{eq:gpd-coefficient-renormalization}
\end{align}
where $Z^{-1}$ is the inverse kernel, $\sum_k\int dz\,Z^{-1}_{ik}(x,z)Z_{kj}(z,y)=\delta_{ij}\delta(x-y)$. Here, $Z_V$ and $Z_{\tilde V}$ denote the ultraviolet renormalization kernels of the vector and axial-vector light-ray operators, respectively. Their convolution with the renormalized GPDs is defined by
\begin{align}
  \left[Z_{V/\tilde V}\otimes F_{V/\tilde V}\right]_{i/P}(x,\xi,t)
  &=
  \sum_j\int_{-1}^{1}dy\,
  Z_{V/\tilde V,ij}(x,y;\xi,\mu,\epsilon)\,
  F_{V/\tilde V,j/P}(y,\xi,t;\mu),
\end{align}
where $i,j$ label the parton species, including quark--gluon mixing in the flavor-singlet sector. In dimensional regularization, with $d=4-2\epsilon$, the $\overline{\mathrm{MS}}$ kernels consist of the identity kernel, $\delta_{ij}\delta(x-y)$, and ultraviolet pole terms whose coefficients are fixed by requiring the renormalized matrix elements to be finite. These kernels are independent of the external hadronic state and of the momentum transfer $t$. The two relations are tied together by the finiteness of the amplitude. Namely, the kernels cancel between the coefficient functions and the GPDs. In the flavor non-singlet sector, the vector and axial-vector kernels coincide at $\mathcal{O}(\alpha_s)$ and differ from two loops onward; in the singlet sector they differ already at $\mathcal{O}(\alpha_s)$.

The evolution equations of the GPDs and the hard functions are given by
\begin{align}
  \frac{d}{d\ln\mu}F_{V/\tilde V,i/P}(x, \xi, t; \mu)
  &=\left[\gamma_{V/\tilde V} \otimes F_{V/\tilde V}\right]_{i/P}(x, \xi, t; \mu),
  \nonumber\\
  \frac{d}{d\ln\mu} C_{V/\tilde V,j}(y, \rho, Q; \mu)
  &=-\sum_i\int_{-1}^{1}dx\,C_{V/\tilde V,i}(x,\rho,Q;\mu)\,\gamma_{V/\tilde V,ij}(x,y;\xi,\mu),
  \label{eq:gpd-coefficient-rg}
\end{align}
where we have introduced
\begin{align}
    \gamma_{V/\tilde V,ij}(x,y;\xi,\mu) = -\sum_k\int_{-1}^{1}dz\,
Z^{-1}_{V/\tilde V,ik}(x,z;\xi,\mu,\epsilon)\,
\frac{d}{d\ln\mu}Z_{V/\tilde V,kj}(z,y;\xi,\mu,\epsilon).
\end{align}
In Appendix~\ref{app:Regions}, we derive the hard--collinear factorization at one loop in the quark channel using a method-of-regions analysis of the DDVCS amplitude. Separating the hard and proton-collinear regions identifies the short-distance matching and the collinear operator-renormalization contribution that underlies the RG resummation described here.

\subsection{The DIS and DVCS limits}
\label{sec:dis-dvcs-limits}

\begin{figure}[t]
  \centering
  \includegraphics[width=0.9\textwidth]{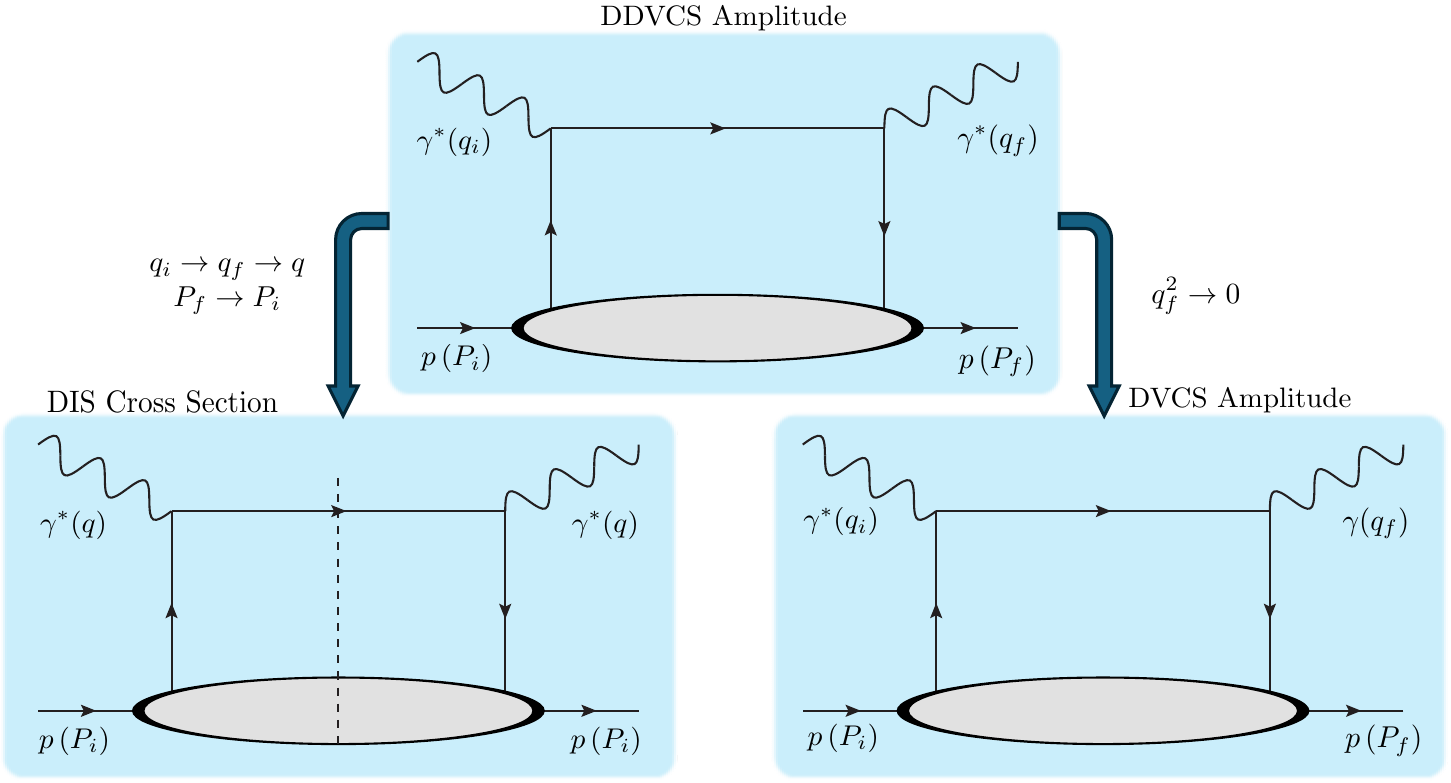}
  \caption{The Compton tensor as a common starting point for DIS and
  DVCS. DIS follows from its forward discontinuity with both photons
  space-like, while DVCS follows by placing the outgoing photon on shell.}
  \label{fig:processes}
\end{figure}

We now obtain the DIS and DVCS limits of the Compton tensor derived
above, as illustrated in Fig.~\ref{fig:processes}. We work at leading
power with the tree-level quark coefficient functions of
Eq.~\eqref{eq:ddvcs-vector-axial-kernels}, and set $\mu = Q$.

For DIS, we continue the outgoing photon to space-like virtuality and
take the forward limit, $P_f=P_i=P$ and $q_f=q_i=q$. The kinematic
variables then satisfy
\begin{align}
  Q'^2\to-Q^2,\qquad t\to0,\qquad \xi\to0,\qquad
  \xi'\to\frac{x_B}{2},\qquad \rho\to x_B.
  \label{eq:dis-forward-limit}
\end{align}
In this limit, the quark GPDs reduce
to the unpolarized and helicity PDFs. For $0<x<1$,
\begin{align}
  H_{q/P}\left(x,\xi = 0,t = 0;\mu \right)&=f_{q/P}\left(x;\mu \right),
  \nn \\
  H_{q/P}\left(-x,\xi = 0,t = 0;\mu \right)&=-f_{\bar q/P}\left(x;\mu \right),
  \nonumber\\
  \tilde H_{q/P}\left(x,\xi = 0,t = 0;\mu \right)&=\Delta f_{q/P}\left(x;\mu \right), \nn \\
  \tilde H_{q/P}\left(-x,\xi = 0,t = 0;\mu \right)&=\Delta f_{\bar q/P}\left(x;\mu \right).
  \label{eq:gpd-pdf-forward-limits}
\end{align}
The structures multiplying $E_{q/P}$ and $\tilde E_{q/P}$ vanish with
the momentum transfer.

The inclusive hadronic tensor is obtained from the discontinuity of
the forward Compton tensor. With the normalization of
Eq.~\eqref{eq:compton-tensor}, the optical theorem gives
\begin{align}
  W^{\mu\alpha}(x_B,Q)
  &=\frac{1}{4\pi}\operatorname{Disc}_s
    \mathcal T^{\mu\alpha}_{\rm DDVCS}\left(\xi = 0,\xi' = \frac{x_B}{2},t = 0,Q\right),
  \label{eq:dis-optical-theorem}
\end{align}
where $\operatorname{Disc}_s$ denotes the discontinuity across the
physical cut in $s=(P+q)^2$. The poles of the coefficient functions
select $x=\pm x_B$, yielding
\begin{align}
  F_1(x_B;\mu = Q)
  &=\frac12\sum_q e_q^2
    \left[f_{q/P}(x_B;\mu = Q)+f_{\bar q/P}(x_B;\mu = Q)\right],
  \nonumber\\
  F_2(x_B;\mu = Q)&=2x_BF_1(x_B;\mu = Q),
  \nonumber\\
  g_1(x_B;\mu = Q)
  &=\frac12\sum_q e_q^2
    \left[\Delta f_{q/P}(x_B;\mu = Q)+\Delta f_{\bar q/P}(x_B;\mu = Q)\right].
  \label{eq:dis-leading-order-structure-functions}
\end{align}

For DVCS, the outgoing photon is placed on shell while the proton
matrix element remains off-forward. At leading power,
\begin{align}
  Q'^2\to0,\qquad \xi'\to\xi,\qquad \rho\to\xi,
  \qquad \xi=\frac{x_B}{2-x_B}.
  \label{eq:dvcs-real-photon-limit}
\end{align}
The coefficient functions become
\begin{align}
  C_V^{(0)}(x,\rho = \xi,Q; \mu = Q)
  &=\frac{1}{x-\xi+i0}+\frac{1}{x+\xi-i0},
  \nonumber\\
  C_{\tilde V}^{(0)}(x,\rho = \xi,Q; \mu = Q)
  &=\frac{1}{x-\xi+i0}-\frac{1}{x+\xi-i0}.
  \label{eq:dvcs-coefficient-functions}
\end{align}
 Their convolution with the GPDs, as defined in
Eq.~\eqref{eq:ddvcs-cff-master}, gives the four DVCS Compton form
factors $\mathcal H$, $\mathcal E$, $\tilde{\mathcal H}$, and
$\tilde{\mathcal E}$, which differ by an overall sign from the convention of Ref.~\cite{Belitsky:2001ns}.
Separating the real and imaginary parts of the coefficient functions gives
\begin{align}
  \operatorname{Re}\left[\mathcal H (\xi,t,Q)\right]
  &=\sum_q e_q^2\,\mathrm{P.V.}\!\int_{-1}^{1}dx\left[\frac{1}{x-\xi}+\frac{1}{x+\xi}\right] H_{q/P}(x,\xi,t; \mu = Q),
  \nonumber\\
  \operatorname{Im}\left[\mathcal H(\xi,t,Q) \right]
  &=-\pi\sum_q e_q^2
    \left[H_{q/P}(\xi,\xi,t; \mu = Q)-H_{q/P}(-\xi,\xi,t; \mu = Q)\right],
  \nonumber\\
  \operatorname{Re}\left[\tilde{\mathcal H}(\xi,t,Q)\right]
  &=\sum_q e_q^2\,\mathrm{P.V.}\!\int_{-1}^{1}dx\left[\frac{1}{x-\xi}-\frac{1}{x+\xi}\right]\tilde H_{q/P}(x,\xi,t; \mu = Q),
  \nonumber\\
  \operatorname{Im}\left[\tilde{\mathcal H}(\xi,t,Q) \right]
  &=-\pi\sum_q e_q^2
    \left[\tilde H_{q/P}(\xi,\xi,t; \mu = Q)+\tilde H_{q/P}(-\xi,\xi,t; \mu = Q)\right].
  \label{eq:dvcs-cff-real-imaginary}
\end{align}
The Compton form factors $\mathcal E$ and $\tilde{\mathcal E}$
follow from the same expressions with $H_{q/P}\to E_{q/P}$ and
$\tilde H_{q/P}\to\tilde E_{q/P}$, respectively. The imaginary parts
sample the GPDs at the on-shell points $x=\pm\xi$, whereas the real
parts receive contributions from the full support in $x$. The two are
related by a dispersion relation in $\xi$ whose subtraction constant
is fixed by the D-term~\cite{Polyakov:1999gs,Diehl:2007jb,Anikin:2007yh},
so that the D-term contributes only to the real part. In DVCS
observables, the imaginary parts dominate the helicity-dependent cross section
through the interference with Bethe--Heitler production, the real
parts enter the helicity-independent interference, and both enter the
squared Compton amplitude.

\section{Position-space picture of DDVCS}
\label{sec:proton-spacetime}

In this section, we describe the proton DDVCS amplitude in position space. The amplitude is an integral over the separation between the two electromagnetic currents. At leading power this integral is dominated by separations near the light cone, and the product of currents reduces to quark fields on a light ray. Two kinematic length scales control which separations along this light ray contribute: the formation length, set by the virtuality of the intermediate quark, and the Ioffe coherence length, set by the Fourier phase of the light-ray correlator. Comparing them with the proton radius identifies which separations contribute to the exclusive amplitude. The same scales govern the nuclear effects of Sec.~\ref{sec:PC}, where separations larger than a nucleon can extend over several nucleons.

In Sec.~\ref{sec:proton-spacetime-lengths}, we define the formation length from the virtuality of the intermediate quark and the Ioffe coherence length from the Fourier phase of the light-ray correlator. In Sec.~\ref{sec:proton-spacetime-forward}, we examine the forward limit, where the formation length diverges at the propagator pole while the coherence length remains finite and can exceed the proton radius. In Sec.~\ref{sec:proton-spacetime-correlations}, we return to the off-forward amplitude and show that the proton matrix element, rather than the formation length, determines the spatial extent of the correlations that contribute to the exclusive final state.

\subsection{Coherence and formation lengths}
\label{sec:proton-spacetime-lengths}

The position-space description of DDVCS involves three
characteristic length scales. They are the proton radius, the Ioffe
coherence length, and the formation length of the outgoing
photon. The proton radius, $R_N$, characterizes the spatial
extent of the bound state. The Ioffe length is associated with the wavelengths of the QCD modes that contribute coherently to the scattering. Lastly, the formation length is the characteristic scale at which the hard process will tend to form the final-state photon. The proton radius is a quantity that is fixed by the non-perturbative characteristics of QCD, the Ioffe length is set by the photon kinematics, and the formation length is associated with integrated degrees of freedom of the struck quark, as we will show.

\begin{figure}[hbt!]
  \centering
  \includegraphics[
    width=0.75\textwidth]{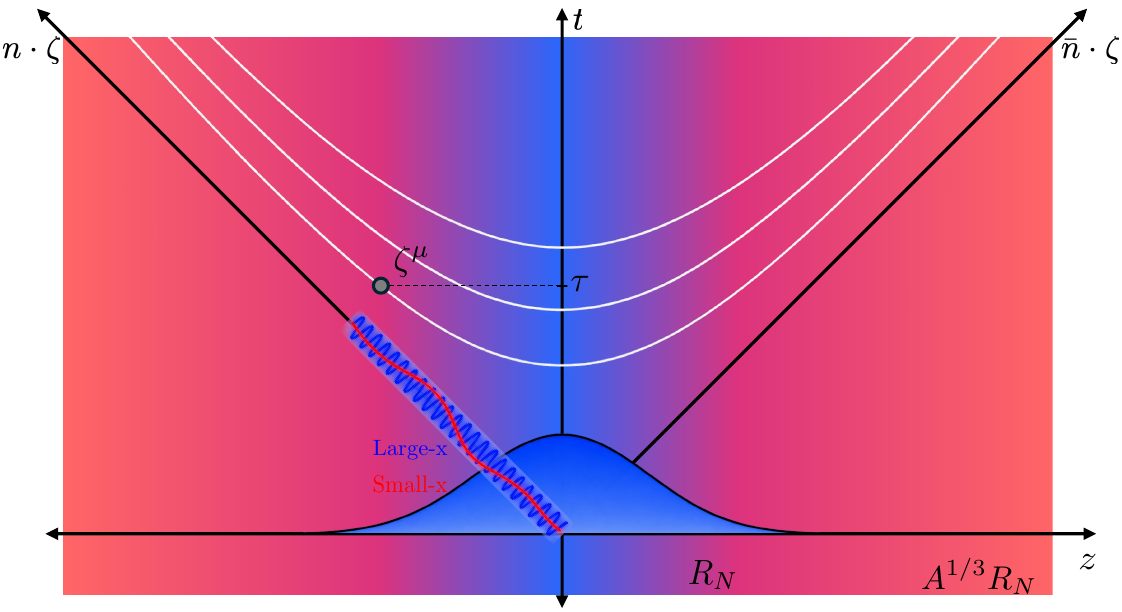}
  \caption{
  Space-time picture of DDVCS in the initial-proton rest frame. The two
  electromagnetic currents are inserted at the origin and at the point $\zeta$. The central region represents the proton, with characteristic radius $R_N$, and the surrounding region
  illustrates the additional spatial extent of nuclear matter. The waves along
  the light ray show the Fourier phase of the partonic correlation, whose
  period in the light-cone coordinate $n\cdot\zeta$ sets the Ioffe coherence length $n\cdot\zeta_C$.}
  \label{fig:proton-spacetime-lengths}
\end{figure}

Fig.~\ref{fig:proton-spacetime-lengths} illustrates the
scattering process in the initial-proton rest frame. The
two electromagnetic currents are inserted at $0^\mu$ and
$\zeta^\mu$, while the characteristic spatial extent of the
proton is denoted by $R_N$. The surrounding region
illustrates the additional spatial extent available in a
nuclear target, which will be considered in Sec.~\ref{sec:PC}.
We first examine the formation length associated with the
outgoing photon. At tree-level, the virtualities of the intermediate quarks for the $s$ and $u$-channel processes are given in Eq.~\eqref{eq:tree-virtualities}. The virtuality of the intermediate quark determines
the characteristic time associated with the formation
of the outgoing photon or the formation length of the intermediate state. For an energetic quark with
energy $E$ and virtuality $k^2$, the formation length of the particle is given by $\tau \sim 2 E/ |k^2|$. We refer to this scale
as the formation length of the outgoing photon. In the proton's rest frame, and using the virtualities of
Eq.~\eqref{eq:tree-virtualities}, we obtain
\begin{equation}
  \tau_s\sim\frac{1+\xi}{M|x-\rho|},
  \qquad
  \tau_u\sim\frac{1+\xi}{M|x+\rho|}.
  \label{eq:proton-spacetime-formation}
\end{equation}
We see from this expression that the formation length is controlled by the propagator pole ($|x\pm \rho|$) rather than directly by
the hard scale. As the intermediate quark approaches
its mass shell, the formation length becomes
arbitrarily large at leading power.

To represent the formation length in the space-time picture, we note that the virtuality of the intermediate quark bounds the invariant extent of its propagation,
\begin{equation}
  |\zeta^2| \sim \frac{1}{|k^2|},
  \label{eq:proton-spacetime-hyperbola}
\end{equation}
whose boundaries are the hyperbolas in Fig.~\ref{fig:proton-spacetime-lengths}. The distance along the light ray, and hence the formation length, is then $\tau\sim 2E\,|\zeta^2|$, which together with Eq.~\eqref{eq:proton-spacetime-hyperbola} reproduces Eq.~\eqref{eq:proton-spacetime-formation}. In Fig.~\ref{fig:proton-spacetime-lengths}, the formation length is the time at which the hyperbola comes within a distance $1/E$ of the light ray, marked by $\tau$ on the time axis. As $x$ approaches the pole, $|k^2|$ decreases, the hyperbola moves away from the origin, and the formation length grows without bound, while the separation remains close to the light ray, as expected for a nearly on-shell quark.

We now consider the Ioffe coherence length. The
factorization established in
Sec.~\ref{sec:power-counting} expresses the proton
matrix element in Eq.~\eqref{eq:quark-light-ray-correlator}, which contains a phase. The phase determines how
contributions from different longitudinal
separations combine at a fixed partonic momentum
fraction $x$. When the phase varies rapidly,
contributions from sufficiently separated points
can cancel. When it varies slowly, a larger range
of separations can contribute coherently.
Writing $x=\rho+(x-\rho)$, the part of the phase
proportional to $x-\rho$ is the propagation phase
associated with the formation length, while the part
proportional to $\rho$ is fixed by the external photons. The phase entering into the Compton tensor, which depends purely on $\rho$ and not on $x-\rho$ is given by
\begin{align}
    i \rho P\cdot \zeta & = \frac{i}{2} \rho\, \bar{n}\cdot P\, n\cdot \zeta,
    \\
    & = i \frac{n \cdot \zeta}{n\cdot \zeta_C},
\end{align}
where $n\cdot \zeta_C = 2/(\rho\, \bar{n}\cdot P)$ is the Ioffe coherence time along the light-cone. The separation along the $z$-direction in the proton rest frame is then $n\cdot \zeta_C/2 = 1/(\rho\, \bar{n}\cdot P)$. In the DIS limit, we have $\rho = x_B$ and $\bar n\cdot P = M$, so that the separation is $1/(Mx_B)$. This equals the nucleon diameter $2R_N$ at $x_B\approx 1/(2MR_N)\approx 0.12$.

The characteristic separation is obtained by
requiring an order-one variation of the latter,
\begin{equation}
  \rho P\cdot \zeta \sim 1,
  \qquad
  n\cdot \zeta_C
  = \frac{2}{\rho\,\bar n\cdot P}.
  \label{eq:proton-spacetime-coherence-coordinate}
\end{equation}
In the initial-proton rest frame,
$\bar n\cdot P=M/(1+\xi)$. We therefore identify the Ioffe coherence length as   
\begin{equation}
  n \cdot \zeta_C\sim\frac{2(1+\xi)}{M|\rho|}.
  \label{eq:proton-spacetime-coherence}
\end{equation}
In contrast to the formation length, which
depends on the distance from the propagator
pole, the Ioffe coherence length is fixed by the
external kinematics and strictly increases as
$|\rho|$ decreases.

Re-writing the Compton tensor in terms of these lengths,  for DDVCS we have
\begin{align}
  \mathcal T_{\rm DDVCS}^{\mu\alpha}(\xi,\xi',t,Q)
  =&i\sum_q e_q^2\int\frac{d(n\cdot\zeta)}{4\pi}
  \Bigg\{
  \int_{-\infty}^{\infty}d\tau_s\,
  e^{-in\cdot\zeta/n\cdot\zeta_C-in\cdot\zeta/(2\tau_s)}
  \left[\mathrm{P.V.}\frac{1}{\tau_s}
  -\frac{i\pi}{\tau_s^2}\,\delta\!\left(\frac{1}{\tau_s}\right)\right]
  \nonumber\\
  &\qquad\times
  \left\langle p(P_f)\left|
  \bar\chi_c^{q}\!\left(\frac{\zeta}{2}\right)
  \gamma^\mu\frac{\slashed{\bar n}}{2}\gamma^\alpha
  \chi_c^{q}\!\left(-\frac{\zeta}{2}\right)
  \right|p(P_i)\right\rangle + s \rightarrow u \Bigg\},
  \label{eq:proton-spacetime-formation-length-amplitude}
\end{align}
where $\tau_s=(1+\xi)/[M(x-\rho)]$ carries the sign of $x-\rho$, and the crossed term follows from $\rho\to-\rho$ and $\tau_s\to\tau_u$.
Eq.~\eqref{eq:proton-spacetime-formation-length-amplitude} contains all three length scales of this section. The Ioffe coherence length sets the Fourier
phase of the correlator and controls how field separations add coherently for a given $\rho$, the formation length sets the propagation phase for a measured $\rho$ and $x$, and the proton
radius enters through the support of the matrix element. For the proton radius, we note that higher order effects, such as resummation and a dipole picture make the interpretation of a strict proton radius ambiguous. In the dipole picture the dipole can form and subsequently decay far outside of the proton's radius. However, completely at tree-level, this picture represents a quark being translated from one point to another within the proton's radius.

By studying this expression, we see that the spatial separation is controlled by
\begin{align}
    n\cdot \zeta \lesssim \operatorname{min}\left(n \cdot \zeta_C, 2 \tau_s\right).
\end{align}
In the following subsections, we will study the dynamics of this expression.

\subsection{The forward limit}
\label{sec:proton-spacetime-forward}

The forward limit isolates the imaginary part of the amplitude and therefore
the infinite-formation length term of
Eq.~\eqref{eq:proton-spacetime-formation-length-amplitude}. As discussed in
Sec.~\ref{sec:dis-dvcs-limits}, this limit corresponds to $
    P_f=P_i=P,\ 
    q_f=q_i=q,\
    \xi\to 0,\ 
    \rho\to x_B. $
The generalized parton distributions reduce to the parton distributions, and
the inclusive DIS hadronic tensor follows from the discontinuity of the
forward Compton amplitude through the optical theorem. Inclusive DIS
therefore measures only the imaginary part.

In this limit, $\bar n\cdot P=M$ in the proton rest frame, and
Eq.~\eqref{eq:proton-spacetime-formation-length-amplitude} becomes
\begin{align}
  & \mathcal T_{\rm DDVCS}^{\mu\alpha}\!\left(\xi = 0,\xi' = \frac{x_B}{2},t = 0,Q\right)
  =i\sum_q e_q^2\int\frac{d(n\cdot\zeta)}{4\pi}
  \Bigg\{
  \int_{-\infty}^{\infty}d\tau_s\,
  e^{-iMx_B\,n\cdot\zeta/2-in\cdot\zeta/(2\tau_s)} \nn \\
  &\times \left[\mathrm{P.V.}\frac{1}{\tau_s}
  -\frac{i\pi}{\tau_s^2}\,\delta\!\left(\frac{1}{\tau_s}\right)\right] \left\langle p(P)\left|
  \bar\chi_c^{q}\!\left(\frac{\zeta}{2}\right)
  \gamma^\mu\frac{\slashed{\bar n}}{2}\gamma^\alpha
  \chi_c^{q}\!\left(-\frac{\zeta}{2}\right)
  \right|p(P)\right\rangle + s \rightarrow u \Bigg\}.
  \label{eq:proton-forward-formation-length-amplitude}
\end{align}
The imaginary part arises from the pole at
$x=x_B$, where the formation length is infinite. The delta function sets
$\tau \rightarrow \infty$, so the formation length phase drops out and only the Ioffe phase,
$Mx_B\,n\cdot\zeta/2=x_BP\cdot\zeta$, remains. This term is half the
discontinuity of the forward amplitude, and the optical theorem of
Eq.~\eqref{eq:dis-optical-theorem} gives the hadronic tensor of DIS,
\begin{align}
  W^{\mu\alpha}(x_B,Q)
  =& \frac12\sum_q e_q^2\int\frac{d(n\cdot\zeta)}{4\pi} \nn \\
  &\times 
  \Bigg\{
  e^{-ix_B P\cdot\zeta}
  \left\langle p(P)\left|
  \bar\chi_c^{q}\!\left(\frac{\zeta}{2}\right)
  \gamma^\mu\frac{\slashed{\bar n}}{2}\gamma^\alpha
  \chi_c^{q}\!\left(-\frac{\zeta}{2}\right)
  \right|p(P)\right\rangle + s \rightarrow u \Bigg\},
  \label{eq:proton-forward-coherence}
\end{align}
which reproduces the structure functions of
Eq.~\eqref{eq:dis-leading-order-structure-functions} at leading twist.
The integral is the light-ray matrix element that defines the quark
distribution at $x=x_B$. It extends over the entire light ray, and the
separations that contribute are limited only by the Ioffe coherence length.

As $x_B$ decreases, the Ioffe coherence length grows and eventually exceeds the proton diameter. With $R_N\approx0.85$~fm, the two are comparable at
$x_B\approx1/(2MR_N)\approx 0.12$, so coherence beyond the nucleon begins at
momentum fractions that are not particularly small. This has a natural
interpretation in the color-dipole picture of high-energy
scattering~\cite{Ioffe:1969kf,Nikolaev:1990ja,Mueller:1994jq}. In the proton
rest frame, the incoming virtual photon fluctuates into a quark--anti-quark
pair, which exists over the Ioffe coherence length. At small $x_B$, the
pair forms long before it reaches the proton and interacts with the proton's
color field only over the region occupied by the target. A large coherence
length therefore does not require the proton to extend over the same
distance. The extent of the dipole is set by the Ioffe coherence length on
the cut, not by the formation length of the struck quark, which is infinite
there. The dipole picture organizes the same dynamics that the parton
distributions encode and does not add a separate contribution to them.

In a nucleus, the same reasoning applies with the spacing between nucleons and the nuclear radius in place of $R_N$. When the Ioffe coherence length exceeds the spacing between nucleons, about $1.8$~fm, the two quark fields of the correlator can reside on different nucleons; this occurs for $x_B\lesssim0.12$ in DIS, and for $x_B\lesssim0.23$ in DVCS, where $\rho=\xi\simeq x_B/2$. For a heavy nucleus, with radius of about $7$~fm, the coherence length exceeds the nuclear radius for $x_B\lesssim0.03$ and the full diameter for $x_B\lesssim0.015$. These are the kinematic conditions under which nuclear shadowing becomes possible~\cite{Frankfurt:2011cs}.

The forward limit leads to two observations. First, on the cut the formation length
is infinite and imposes no restriction on the separations. Consequently, inclusive DIS
and the imaginary part in general constrains only the Ioffe coherence
length. Second, this length can greatly exceed the proton radius without the
proton itself extending over the same distance. The formation length restricts the
separations only through the real part and requires the off-forward amplitude, which we consider in
Sec.~\ref{sec:proton-spacetime-correlations}.

\subsection{The off-forward case}
\label{sec:proton-spacetime-correlations}

In DDVCS, interference with Bethe--Heitler production gives access
to both the real and imaginary parts of the off-forward Compton
amplitude. The imaginary part follows as in
Sec.~\ref{sec:proton-spacetime-forward}. At tree level, the
delta functions in Eq.~\eqref{eq:proton-spacetime-formation-length-amplitude}
select $x=\rho$ in the $s$-channel and $x=-\rho$ in the $u$-channel. In the DVCS limit, these reduce to the crossover points
$x=\pm\xi$. At either pole the formation length diverges. The remaining
longitudinal phase gives the Ioffe coherence length of
Eq.~\eqref{eq:proton-spacetime-coherence}, while the proton matrix
element determines the weight of each field separation.

For the real part, the principal value receives contributions from both
sides of each pole. To see how the formation length enters, we study Eq.~\eqref{eq:proton-spacetime-formation-length-amplitude}, in which the magnitude of $\tau_s$ is the formation length.
The principal-value contribution to the Compton tensor then reads
\begin{align}
  \left.\mathcal T_{\rm DDVCS}^{\mu\alpha}(\xi,\xi',t,Q)\right|_{\rm P.V.}
  &= i\sum_q e_q^2 \int\frac{d(n\cdot\zeta)}{4\pi}
  \Bigg\{
  e^{-iM\rho\,n\cdot\zeta/[2(1+\xi)]}
  \,\mathrm{P.V.}\!\int_{-\infty}^{\infty}\frac{d\tau_s}{\tau_s}\,
  e^{-in\cdot\zeta/(2\tau_s)}
  \nonumber\\
  &\times
  \left\langle p(P_f)\left|
  \bar\chi_c^q\!\left(\frac{\zeta}{2}\right)
  \gamma^\mu\frac{\slashed{\bar n}}{2}\gamma^\alpha
  \chi_c^q\!\left(-\frac{\zeta}{2}\right)
  \right|p(P_i)\right\rangle
  + (s\to u) \Bigg\}.
  \label{eq:proton-spacetime-real-part}
\end{align}
The first phase is fixed by the external photons. The second depends on
the virtuality of the intermediate quark. Here we have extended the
$x$ integration to the real line using the support of the GPD.

We can identify the separations to which a given range of formation
lengths contributes by combining the two signs of $\tau_s$. For
$a<|\tau_s|<b$, the resulting integral is
\begin{align}
  \int_{a<|\tau_s|<b}\frac{d\tau_s}{\tau_s}\,
  e^{-in\cdot\zeta/(2\tau_s)}
  &=-2i\int_a^b\frac{d\tau}{\tau}
  \sin\!\left(\frac{n\cdot\zeta}{2\tau}\right)
  \nonumber\\
  &=-2i\left[
  \operatorname{Si}\!\left(\frac{n\cdot\zeta}{2a}\right)
  -\operatorname{Si}\!\left(\frac{n\cdot\zeta}{2b}\right)
  \right],
  \label{eq:proton-spacetime-sine-integral}
\end{align}
where $\operatorname{Si}$ denotes the sine integral. For a fixed
separation, the phase oscillates rapidly when
$\tau\ll |n\cdot\zeta|/2$, while for $\tau\gg |n\cdot\zeta|/2$ the
contribution per unit $\ln\tau$ falls as $|n\cdot\zeta|/(2\tau)$.
Thus the characteristic formation length for a separation $\zeta$ is
of order $|n\cdot\zeta|/2$. When $a\ll |n\cdot\zeta|/2\ll b$, the
integral approaches $-i\pi\,\operatorname{sgn}(n\cdot\zeta)$, the
result for the full range of signed formation lengths. After integration over
$\tau_s$, the real and imaginary parts therefore contain the same
Ioffe phase and proton matrix element, with an additional sign weight
in the principal-value term. In momentum space this weight originates
from $1/(x-\rho)=M\tau_s/(1+\xi)$, which weights the GPD with opposite
signs on the two sides of the pole.

We can relate these formation lengths to the partonic kinematics.
The support $|x|\leq1$ gives a minimum
$|\tau_s|$ of $(1+\xi)/[M(1+|\rho|)]$, of order $1/M$. For
$\rho\ne0$, the endpoints $x=\pm1$ give different minimum lengths on
the two sides of the pole. Closer to the pole,
Eq.~\eqref{eq:proton-spacetime-hyperbola} gives
$|k_s^2|\sim\Lambda_{\rm QCD}^2$ when
$|\tau_s|\sim(1+\xi)Q^2/(2\xi'M\Lambda_{\rm QCD}^2)$. At this scale
the intermediate quark has hadronic virtuality. The leading-power
convolution retains the pole region through the principal-value
prescription in Eq.~\eqref{eq:proton-spacetime-real-part}.

For an exclusive proton final state, the relevant longitudinal
correlation is the matrix element between $p(P_i)$ and $p(P_f)$ in
Eq.~\eqref{eq:proton-spacetime-real-part}. A longer propagation
distance between the two currents probes this matrix element at a
larger light-ray separation. In a string picture, breaking the color
connection between the struck quark and the remnant can produce
additional hadrons. Such final states are excluded by the projection
onto $p(P_f)$. For a contribution extending over a distance of order
$R_N$, the formation length phase varies by order one across the proton when
$|\tau_s|\sim R_N$, or $|x-\rho|\sim(1+\xi)/(M R_N)$. Closer to the
pole this phase varies little over the same distance, so formation lengths
longer than $R_N$ resolve no further structure of the matrix element. The
proton radius, the partonic correlation length of the proton, therefore acts
as an effective upper limit on the formation lengths that matter. At large
$Q^2$ this limit lies far below the formation length at which the
intermediate quark acquires hadronic virtuality. At small
$|\rho|$, the Ioffe coherence length can exceed $R_N$, as in
the dipole picture discussed in Sec.~\ref{sec:proton-spacetime-forward}.
The weight of these larger separations depends on the proton light-ray
matrix element.

The momentum transfer $\Delta$ is conjugate to the position of the
current pair. Translating both currents by $r$ leaves their separation
$\zeta$ unchanged and multiplies the matrix element by
$e^{i\Delta\cdot r}$. Fourier transformation in the transverse momentum
transfer gives the impact-parameter dependence~\cite{Burkardt:2000za}.
For a displacement along the light ray, the phase varies by order one
over a longitudinal distance
$1/|\bar n\cdot\Delta|=(1+\xi)/(2|\xi|M)$ in the initial-proton rest
frame. In DVCS, where $\rho=\xi$, the spatial Ioffe length
$|n\cdot\zeta_C|/2$ is twice this distance. In DDVCS, varying the
outgoing photon virtuality at fixed $\xi$ changes the coherence length
while keeping the longitudinal momentum transfer fixed.

\section{Effects from nuclear matter}\label{sec:PC}

We now extend the analysis to a nuclear target. In a nucleus, the struck quark can be displaced between the two current insertions over distances larger than a nucleon, and along this path it can interact with the color fields of other nucleons. Recent studies have treated power corrections and parameterized GPDs beyond leading power in DDVCS and in light nuclei~\cite{Deja:2023ahc,Martinez-Fernandez:2026zog,Martinez-Fernandez:2026web}. The corrections considered here are instead generated dynamically through the rescattering of the struck quark through the gluon field of the nucleus. This section develops the physical picture, power counting, and operator expansion for these corrections, while the nuclear matrix elements are evaluated in Sec.~\ref{sec:nGPDs}.

In Sec.~\ref{sec:nuclear-states}, we organize the nuclear matrix element by the number of nucleons involved. We separate nucleons that are partonically correlated with the struck nucleon, whose effects are absorbed into an effective GPD, from spectator nucleons that interact with the struck quark through color-singlet exchanges. Sec.~\ref{sec:coherence} determines how much of the nucleus the struck quark samples. In Sec.~\ref{sec:power-counting-nuclear}, we show that the power suppression of each additional exchange is compensated by the path length, so that, within this framework, no finite truncation of the multiple-scattering series is justified. Finally, Sec.~\ref{sec:OPE-nuclear} constructs the operator expansion with an arbitrary number of gluon insertions, shows from the Dirac algebra that, neglecting the transverse momentum of the struck quark, they enter in pairs at leading power, and expresses the result through a two-field-strength operator along the path of the struck quark.

\subsection{Nuclear states and the per-nucleon picture}
\label{sec:nuclear-states}

The Ioffe length sets the longitudinal separation over which the phase
of the quark light-ray operator varies. For two nucleons
separated by a longitudinal distance $d$, this condition is
$|\rho|\lesssim(1+\xi)/(Md)$. Using the length scales of
Sec.~\ref{sec:proton-spacetime-forward}, the Ioffe length in DIS reaches
the characteristic internucleon spacing at $x_B\simeq0.12$ and the
radius of a heavy nucleus at $x_B\simeq0.03$. In DVCS,
$\rho=\xi\simeq x_B/2$ for a nuclear target (Eq.~\eqref{eq:nuclear-xi-xB}), so the spatial Ioffe length is
approximately twice as large at the same $x_B$. The corresponding
estimates are $x_B\simeq0.23$ and $x_B\simeq0.06$. These scales
indicate when the phase permits a contribution from quark fields on
different nucleons. Its size is determined by the nuclear matrix element.

For a proton, the fields at $-\zeta/2$ and $\zeta/2$ probe a partonic correlation
over a characteristic distance of order $R_N$. The projection onto
$|p(P_f)\rangle$ selects configurations that leave the proton intact,
as discussed in Sec.~\ref{sec:proton-spacetime-correlations}. For a
nuclear target, the final-state projection is onto $|A(P_{Af})\rangle$.
If a quark is removed from one nucleon and reinserted in a neighbor,
the nuclear wave function must accommodate the rearrangement of color
and flavor while retaining overlap with this final state. We denote
the characteristic range of the resulting light-ray correlation by
$R_{\rm eff}$.

To identify where these correlations enter, suppose that at the chosen
resolution the quark light-ray operator $\hat O(\zeta)$ admits a
matching onto operators in an $A$-nucleon Hilbert space. Grouping the
operators by the number of nucleons on which they act gives
\begin{align}
    \hat O_{\rm eff}(\zeta)
    &=
    \sum_{i=1}^{A}\hat o_i^{(1)}(\zeta)
    +\sum_{i<j}\hat o_{ij}^{(2)}(\zeta)
    +\cdots+\hat o_{1\cdots A}^{(A)}(\zeta),
    \label{eq:nuclear-body-expansion}
\end{align}
where each $\hat o^{(n)}$ includes its matching coefficient. Suppressing
spin labels and momentum-state normalization factors, we can write the
nuclear matrix element as
\begin{align}
    \langle A(P_{Af})|\hat O_{\rm eff}(\zeta)|A(P_{Ai})\rangle
    &=
    \sum_{n=1}^{A}\binom{A}{n}
    \operatorname{Tr}_{1\cdots n}\!
    \left[
        \hat\rho_{1\cdots n}(P_{Ai},P_{Af})\,
        \hat o_{1\cdots n}^{(n)}(\zeta)
    \right],
\end{align}
where $\hat\rho_{1\cdots n}(P_{Ai},P_{Af})
=\operatorname{Tr}_{n+1,\ldots,A}
\bigl[|A(P_{Ai})\rangle\langle A(P_{Af})|\bigr]$ is the reduced transition
density. The binomial coefficient counts the choices of $n$ nucleons,
with proton and neutron quantum numbers understood in the trace.
In the one-body term both quark fields act on the same nucleon.
The higher-body terms probe joint nucleon configurations and can
contribute to the same twist-two nuclear GPD. Leading-twist nuclear
shadowing in the forward limit is one example~\cite{Frankfurt:2011cs}.

The degrees of freedom used to describe these contributions depend on
the resolution. At nuclear scales the quark operator can be matched
onto nucleon and pion operators with the same symmetries
\cite{Moiseeva:2012zi}. Nucleon bilinears contribute to the one-body
term. Pion exchange and four-nucleon contact operators can contribute
to the two-body term~\cite{Chen:2004zx}. At shorter distances, models
of overlapping nucleons admit hidden-color six-quark configurations
in which two color-nonsinglet three-quark clusters form a singlet
\cite{Miller:2013hla}. If these configurations are unresolved, their
effects can enter the short-range matching coefficients.

Fig.~\ref{fig:proton-spacetime-lengths} illustrates the additional
range of separations available between $R_N$ and
$R_A\sim A^{1/3}R_N$. If $A_{\rm eff}$ nucleons occupy a correlated
region of approximately fixed density and comparable extent in each
spatial direction, its characteristic size scales as
\begin{align}
    R_{\rm eff}
    &\sim A_{\rm eff}^{1/3} R_N,
    \qquad 1\leq A_{\rm eff}\leq A.
    \label{eq:Reff}
\end{align}
This geometric estimate reduces to the nucleon scale for
$A_{\rm eff}=1$. Once $|n\cdot\zeta_C|/2\gtrsim R_{\rm eff}$, the
Ioffe phase varies slowly across the entire correlated region. The
transition density and the matched operator determine the weight of
those separations.

The imaginary part of the Compton amplitude offers a way to investigate
this range. At the pole $x=\rho$, the intermediate quark has a
formally infinite formation length and only the Ioffe phase remains.
Varying $|\rho|$ therefore changes the longitudinal separations to
which the amplitude is sensitive. As $|\rho|$ decreases, the growth of
the GPDs from leading-twist evolution competes with the suppression
from correlations between nucleons and from coherent rescattering, and
the length at which the suppression sets in characterizes $R_{\rm eff}$
for a given nucleus. Inferring $R_{\rm eff}$ from such
a scan would require accounting for the momentum and scale dependence
of the twist-two input and for higher-twist rescattering. The
$\Delta_\perp$ dependence in channels with an intact recoiling
fragment provides a complementary probe of transverse structure on
the fragment scale, as discussed in Sec.~\ref{sec:power-counting-nuclear}.
We leave these applications to future work.

For the calculation below, we keep only the one-body term of
Eq.~\eqref{eq:nuclear-body-expansion}, a per-nucleon description of the
twist-two matrix element. In this description, unresolved multi-nucleon
effects, including leading-twist shadowing, can be represented
phenomenologically through an effective bound-nucleon GPD. In the
kinematics of our predictions, the crossover region
$x\simeq\xi\gtrsim0.08$ lies near the transition from shadowing to anti-shadowing in global analyses of forward parton distributions~\cite{Eskola:2021nhw}, and we approximate
the effective GPD by free
proton and neutron GPDs, which enter the impulse approximation of
Sec.~\ref{sec:nuclear-twist2}.

Multi-nucleon dynamics also enters through a different operator at
twist four. In the length-enhanced contribution considered here, the
quark fields act on the struck nucleon and a color-singlet gluon pair
is supplied by a spectator nucleon, a two-body matrix element. Each
additional pair is supplied by another spectator, and the resummation
retains this series of multi-nucleon terms explicitly. We derive its operator structure
in Sec.~\ref{sec:OPE-nuclear} and evaluate its nuclear matrix element
in Sec.~\ref{sec:nuclear-matrix-elements}, and resum the series in
Sec.~\ref{sec:nuclear-resummation}.

\subsection{The emergence of coherence}
\label{sec:coherence}

We now consider when a quark struck in one nucleon can scatter coherently from the gluon fields of its neighbors and how this rescattering affects the Compton amplitude. We organize the discussion by the spatial Ioffe length, which the external kinematics fix through Eq.~\eqref{eq:proton-spacetime-coherence}. The formation length varies with the quark momentum fraction $x$, over which we integrate. On the $s$-channel cut it is infinite and only the Ioffe phase survives, while the real part depends on it through the principal-value integral (Secs.~\ref{sec:proton-spacetime-forward} and~\ref{sec:proton-spacetime-correlations}).

At large $x$, the phase in the light-ray correlator of Eq.~\eqref{eq:quark-light-ray-correlator} oscillates rapidly over the distance between nucleons. An appreciable change in the collinear motion of a large-$x$ quark would therefore require fluctuations in the medium at equally short wavelengths. We expect the fields of neighboring nucleons to be correlated over longer wavelengths, so the quark is more sensitive to them as $x$ decreases. The simplest way for the quark to couple to these fields is through a color-singlet pair of gluons. Such a pair can transfer momentum while leaving the spectator nucleon a color singlet. The struck quark can undergo several such exchanges.

To see when these exchanges add coherently, consider two spectators a distance $d$ apart along the quark's path. The Ioffe phase depends on the separation of the two quark fields. The gluon fields have their own position integrals in Eq.~\eqref{eq:OPE-composite-pair}, so estimating the relative phase of two exchanges requires an assumption about the longitudinal momentum they carry. If we take the characteristic spectator momentum to be of order the inverse Ioffe length, exchanges separated by $d$ differ in phase by order $M|\rho|d/(1+\xi)$. They add coherently in the amplitude while this phase is small and tend to cancel when it oscillates. This gives the estimate
\begin{equation}
    L_C = 
    \min\!\left(L, n \cdot \zeta_C/2, \tau_s\right),
    \label{eq:ellmax}
\end{equation}
where $L$ is the path length of the struck quark through the nucleus, and the $L$ term ensures that, when the Ioffe length exceeds the size of the medium, coherence extends only over the region where the medium exists.

When the Ioffe length is shorter than the nucleon diameter, $2 R_N$, the gluons that act coherently belong predominantly to the struck nucleon. Their contribution is already part of the nucleon's twist-four amplitude and carries no nuclear enhancement. As the Ioffe length grows beyond the nucleon diameter, the quark can scatter coherently from a close neighbor. Once it reaches the typical internucleon spacing of about $1.8$~fm, coherence no longer requires an unusually close pair. The same spacing sets the kinematic condition for leading-twist nuclear shadowing~\cite{Frankfurt:2011cs}, a property of the twist-two nuclear GPD. Transfer of the active quark between nucleons also belongs to that matrix element, as discussed in Sec.~\ref{sec:nuclear-states}. For the twist-four rescattering considered here, decreasing $|\rho|$ brings more spectators into coherence until the whole remaining path contributes. At fixed density the number of spectators along a typical path then grows as $A^{1/3}$, as in inclusive DIS~\cite{Qiu:2003vd,Qiu:2004qk}. The DVCS calculation in Sec.~\ref{sec:nuclear-resummation} evaluates the spectator gluon pair at zero longitudinal momentum fraction.

\subsection{Power counting for a nuclear target}
\label{sec:power-counting-nuclear}

In the previous subsection, we generated the physical picture for the re-scattering of a struck quark with the nuclear matter. We demonstrated that this re-scattering is associated with color-singlet pairs of gluons. In this sub-section, we perform the power counting and demonstrate that these terms can become large enough to require resummation.

Consider an intact nucleus at zero skewness. In the impulse approximation, scattering from a nucleon at transverse position $b_\perp$ contributes a phase $e^{i\Delta_\perp\cdot b_\perp}$. As $\Delta_\perp$ increases, the first appreciable cancellation occurs between production points separated by a distance of order $R_A$. The coherent peak therefore extends over $\Delta_\perp\sim 1/R_A$, or an interval in $|t|$ of order $1/R_A^2\sim A^{-2/3}\Lambda_{\rm QCD}^2$. The larger the nucleus, the narrower this peak becomes. For a heavy nucleus the intrinsic nucleon amplitude changes little over such a small interval in $t$, so the falloff is controlled primarily by the nuclear form factor. A recoil that remains coherent over a bound fragment of radius $R_B$ can instead have a width of order $1/R_B^2$. For scattering that resolves an individual nucleon, the intrinsic width is of order $1/R_N^2\sim\Lambda_{\rm QCD}^2$.

At finite skewness, the nucleus must also absorb longitudinal momentum. Even at $\Delta_\perp=0$ there is then a minimum value of $|t|$. To keep track of the mass in this relation, let $\xi_A$ denote the skewness defined relative to the momentum of the whole nucleus, and $M_A$ its mass. Elastic recoil gives
\begin{equation}
    |t|=\frac{\Delta_\perp^2+4\xi_A^2 M_A^2}{1-\xi_A^2},
    \qquad
    |t_{\rm min}|=\frac{4\xi_A^2 M_A^2}{1-\xi_A^2}
    \simeq 4\xi^2 M^2.
    \label{eq:nuclear-tmin}
\end{equation}
The last step uses $M_A\simeq AM$ and $\xi_A\simeq\xi/A$. The product $\xi_A M_A$ is therefore fixed by the per-nucleon skewness and the nucleon mass $M$. The nucleus obeys the same relation as a free target, $\xi_A=x_A/(2-x_A)$, with the nuclear Bjorken variable $x_A=x_B/A$. The per-nucleon skewness is therefore \begin{equation}     \xi=A\,\xi_A=\frac{x_B}{2-x_B/A}\simeq\frac{x_B}{2}.     \label{eq:nuclear-xi-xB} \end{equation} The recoil term in the proton relation $\xi=x_B/(2-x_B)$ is suppressed by $1/A$, since the whole nucleus absorbs the longitudinal momentum transfer. As $|\xi|$ increases, the most forward point moves to larger $|t|$. Once $|t_{\rm min}|$ is appreciably larger than $1/R_A^2$, even that point samples the tail of the nuclear form factor, causing the cross section to drop off quickly. Requiring the forward point to lie within the coherent peak gives, up to factors of order one,
\begin{equation}
    |\xi|\lesssim\frac{1}{M R_A}.
    \label{eq:xi-scaling}
\end{equation}
For gold, $R_A\simeq 7$~fm gives $1/(M R_A)\simeq 0.03$. Thus even at small values of $|\xi|$, it is expected that the cross section will drop off from the nuclear form factors alone.

Consider a color-singlet pair of transverse gluon insertions on the struck
quark, at the points $z$ and $\tilde z$. Each transverse insertion is
suppressed by $\lambda$, and, as discussed in Sec.~\ref{sec:coherence}, the
insertions enter in color-singlet pairs, so the pair contributes at relative
order $\lambda^2$. The two longitudinal integrals have different ranges.
The relative separation of the fields is set by their correlation length
within a spectator, which we take to be of order $1/\Lambda_{\rm QCD}$,
independent of $A$. Translating both fields together leaves their separation
unchanged and allows a different spectator to supply the pair. The nuclear
enhancement comes from this integral over the position of the pair as a whole.

Since the gluons couple to the quark line between the two electromagnetic
currents, one might expect the spatial Ioffe length to limit the range of the pair position.
The distinction becomes clear in Sec.~\ref{sec:OPE-nuclear}. With the
retarded boundary condition, the gauge field at each insertion is expressed
as an integral of a field strength downstream of that insertion. In this gauge, a spectator beyond the second current can therefore supply the pair. The integral over
the pair position extends to the nuclear surface, a distance $L$ from the
hard interaction along the quark's path. When the exchanges add coherently
over this full distance, the length-enhanced contribution of one pair counts
as $\lambda^2 A^{1/3}$. For fixed $A$ and sufficiently large $Q^2$, the power suppression of $\lambda^2 A^{1/3}$ is small and each successive rescattering gives a higher power correction. We are interested in kinematics where the nuclear length can compensate the suppression of a gluon pair. We therefore count $\lambda^2 A^{1/3}$ as order one and retain all powers $(\lambda^2 A^{1/3})^m$.

\subsection{Operator product expansion of the EM current}
\label{sec:OPE-nuclear}
\begin{figure}
    \centering
    \includegraphics[width=\linewidth]{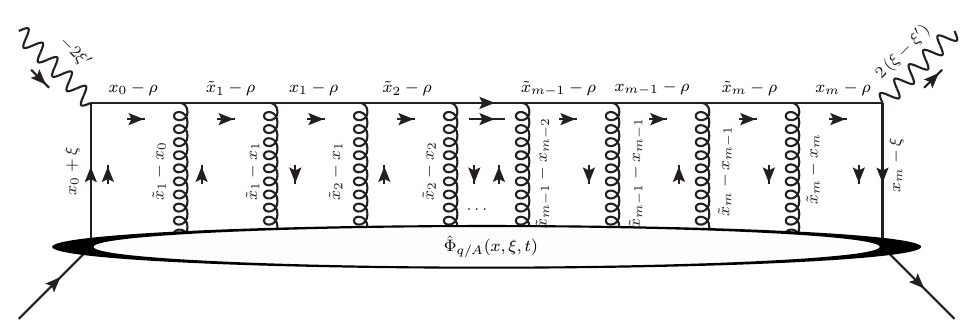}
    \caption{Momentum labeling for the $s$-channel Compton tensor with
    $m$ pairs of gluon insertions. The struck quark leaves the target with
    momentum fraction $x_0+\xi$, propagates through the correlated region
    of the nucleus, and returns to it with momentum fraction $x_m-\xi$.
    The labels give the momentum fractions of the quark lines,
    $x_i-\rho$ and $\tilde x_i-\rho$, and of the gluon lines,
    $\tilde x_i-x_{i-1}$ and $\tilde x_i-x_i$. In position space, the
    electromagnetic currents act at $0$ and $\zeta$, and the two field
    strengths of pair $i$ act at $\tilde \zeta_i$ and $\zeta_i$. These labels
    enumerate the insertions in their order along the quark line; they do
    not imply an ordering of the light-cone positions, which are
    integrated independently. The figure anticipates the result derived
    below, that the leading-power amplitude requires the
     insertions to appear in pairs. The lower blob denotes the nuclear matrix
    element, labeled by the quark correlator $\hat\Phi_{q/A}(x,\xi,t)$ to which it
    reduces in Eq.~\eqref{eq:nuclear-independent}.}
    \label{fig:DVCSn}
\end{figure}

The nuclear-enhanced corrections considered here arise from rescattering
of the struck quark off the gluon fields of spectator nucleons. A
color-singlet gluon pair supplied by one spectator gives the twist-four
two-body term discussed in Sec.~\ref{sec:nuclear-states}. In the
independent-scattering approximation of Sec.~\ref{sec:nuclear-matrix-elements},
each additional pair is supplied by a single spectator and is uncorrelated
with the others.

We construct the operator product expansion of the electromagnetic
currents by first writing their time-ordered product with an arbitrary
number of gluon insertions along the struck-quark line. In light-cone
gauge, we express each transverse gluon field in terms of the field
strength. This step requires a boundary condition on the gauge field.
We present the derivation with the retarded condition and repeat the
calculation with the advanced condition as a cross-check. The
leading-power Dirac structure groups the insertions into pairs, as
anticipated in Sec.~\ref{sec:power-counting-nuclear}. Finally, we
introduce the longitudinal momentum fractions, integrate over the
remaining longitudinal coordinates, and decompose the resulting
light-ray operator into its vector and axial-vector parts.

We begin by
contracting the quark field of $J^\mu(\zeta)$ with the anti-quark field of
$J^\alpha(0)$ in the background gluon field of the nucleus, and expand the
propagator of the struck quark in powers of that field.  Summing over the
number $m$ of interactions of the struck quark with the gluon field, the
time-ordered product of electromagnetic currents takes the form
\begin{align}
    \int & d^4\zeta\, e^{i q_f\cdot \zeta}\,
    T\left\{J^{\mu}\left(\zeta\right) J^{\alpha}\left(0\right)\right\}
    = \sum_{m = 0}^\infty \sum_{q} e_q^2
    \int d^4\zeta \, \prod_{i = 0}^{m-1} \left\{ d^4 \zeta_{m-i}\right\}
    e^{i q_f\cdot \zeta}
    \nn \\
    &\times\Bigg[
    \bar{\chi}_c^q\left(\zeta\right)\gamma^\mu\,
    \Delta\left(\zeta-\zeta_m\right)
    \prod_{i = 0}^{m-1}
    \left\{-i g_s \slashed{A}(\zeta_{m-i})\,
    \Delta\left(\zeta_{m-i}-\zeta_{m-i-1}\right) \right\}
    \gamma^\alpha \chi_c^q(0)\Big|_{\zeta_0=0}
    \nn \\
    &\quad+
    \bar{\chi}_c^q\left(0\right)\gamma^\alpha\,
    \Delta\left(-\zeta_m\right)
    \prod_{i = 0}^{m-1}
    \left\{-i g_s \slashed{A}(\zeta_{m-i})\,
    \Delta\left(\zeta_{m-i}-\zeta_{m-i-1}\right) \right\}
    \gamma^\mu \chi_c^q(\zeta)\Big|_{\zeta_0=\zeta}
    \Bigg],
    \label{eq:Tprod-position}
\end{align}
where $g_s$ is the strong coupling, with $\alpha_s=g_s^2/(4\pi)$, and $\zeta_1,\ldots,\zeta_m$ are the points at which the struck quark interacts
with the gluon field, enumerated in their order along the quark line from
the current at $\zeta_0=0$ to the current at $\zeta$. In
Eq.~\eqref{eq:Tprod-position} the index $m$ counts individual insertions.
Fig.~\ref{fig:DVCSn} anticipates the pairing derived below: there $m$
counts pairs, and the two insertions of pair $i$, at $\tilde \zeta_i$ and
$\zeta_i$, are introduced in Eq.~\eqref{eq:Tprod-paired}. We note that no
gauge links appear explicitly in Eq.~\eqref{eq:Tprod-position}. In the
light-cone gauge $\bar n\cdot A = 0$ adopted below they reduce to unity.

Eq.~\eqref{eq:Tprod-position} is a time-ordered product and therefore defines an amplitude rather than a cross section. Its absorptive part follows from the Cutkosky rules where the discontinuity is given by the sum over cuts in which a subset of intermediate lines is placed on shell. Two important points must be made in this case. First, as discussed in Sec.~\ref{sec:proton-spacetime-forward}, the imaginary part of the Compton amplitude is generated by the cut that places the struck quark on shell, at $x=\rho$ in the $s$-channel and $x=-\rho$ in the $u$-channel. It is precisely this configuration whose formation time goes to infinity, and in which case, the coherence is controlled only by the Ioffe time. Second, the medium insertions may lie on either side of the cut, and the sum over these placements reproduces the deep inelastic cross section in the forward limit through the optical theorem. Independently of the cut, both light-cone orderings of the points within a pair, $n\cdot\tilde \zeta_{m-i} \gtrless n\cdot \zeta_{m-i}$, arise within the amplitude itself, namely from the two residues of this amplitude, and both must be retained. In this paper we never explicitly sum over cuts. Rather, we perform the complete calculation, which contains both the dispersive and absorptive parts, and obtain the DIS hadronic tensor from the discontinuity of the forward limit of the final expression, as in Eq.~\eqref{eq:dis-optical-theorem}.

The first term in Eq.~\eqref{eq:Tprod-position} is the $s$-channel tree-level topology, in which the incoming current $J^\alpha(0)$ removes the struck quark and the outgoing current $J^\mu(\zeta)$ reinserts it after the chain of medium interactions. The second term is the $u$-channel topology so that the chain of
insertions runs from $\zeta$ to $0$. Since the gluon re-scattering of the struck quark is insensitive to the ordering of the two photon vertices, the entire multiple-scattering structure derived below applies identically to both channels, which carry the two poles $x=\pm\rho$ identified in Sec.~\ref{sec:power-counting}. We therefore carry out the analysis explicitly for the $s$-channel and restore the $u$-channel contribution at the level of the final Compton tensor through the crossing $x \to -x$, exactly as in the vacuum amplitude of Eq.~\eqref{eq:vacuum-unsymmetrized-compton}.

Re-ordering the exponentials
\begin{align}
    e^{-i k_m\cdot\left(\zeta-\zeta_m\right)}
    \prod_{i = 0}^{m-1}
    \left\{e^{-i k_{m-i-1}\cdot \left(\zeta_{m-i}-\zeta_{m-i-1}\right)} \right\}
    = e^{-i \zeta \cdot k_m}\,
    \prod_{i = 0}^{m-1}\left\{e^{i \zeta_{m-i}\cdot (k_{m-i}-k_{m-i-1})}
    \right\},
\end{align}
Eq.~\eqref{eq:Tprod-position} becomes
\begin{align}
    & \int d^4\zeta\, e^{i q_f\cdot \zeta}\,
    T\left\{J^{\mu}\left(\zeta\right) J^{\alpha}\left(0\right)\right\}
    = i \sum_{m = 0}^\infty g_s^m  \sum_{q} e_q^2\,
    \int d^4\zeta \frac{d^4 k_m}{(2\pi)^4} \,
    \prod_{i = 0}^{m-1} \left\{ d^4 \zeta_{m-i}
    \frac{d^4 k_{m-i-1}}{(2\pi)^4}\right\}
    \bar{\chi}_c^q\left(\zeta\right)\gamma^\mu \nn \\
    & \times \frac{\slashed{k}_m}{k_m^2+i0}\,
    e^{i \zeta\cdot\left(q_f - k_m\right)}\,
    \prod_{i = 0}^{m-1} \left\{\slashed{A}(\zeta_{m-i}) \,
    \frac{\slashed{k}_{m-i-1}}{k_{m-i-1}^2+i0}
    e^{i \zeta_{m-i}\cdot (k_{m-i}-k_{m-i-1})} \right\}
    \gamma^\alpha \chi_c^q(0)\,.
    \label{eq:Tprod-momentum}
\end{align}

We now express the gluon field in terms of the field-strength tensor.
In light-cone gauge, $\bar n\cdot A=0$, the definition
$F_{\alpha\beta}=\partial_\alpha A_\beta-\partial_\beta A_\alpha
+ig[A_\alpha,A_\beta]$ gives
$\bar n^\alpha F_{\alpha\beta}=\bar n\cdot\partial\,A_\beta$.
Reconstructing $A_\beta$ therefore requires a boundary value along
the ray $\zeta+s\bar n$. We specify both choices explicitly. In the
terminology used here, the retarded prescription sets
$A_\beta(\zeta+s\bar n)\to0$ as $s\to+\infty$, and the advanced
prescription sets it to zero as $s\to-\infty$.

For a test function $f$, the two inverses are
\begin{align}
 \left(\frac{1}{\bar n\cdot\partial}\right)^{\rm ret} f(\zeta)
 =-\int_0^\infty ds\,f(\zeta+s\bar n),
 \qquad
 \left(\frac{1}{\bar n\cdot\partial}\right)^{\rm adv} f(\zeta)
 =\int_{-\infty}^0 ds\,f(\zeta+s\bar n).
 \label{eq:advanced-inverse}
\end{align}
Applying them to the contracted field strength gives
\begin{align}
 A^{\rm ret}_\beta(\zeta)
 =-\int_0^\infty ds\,
 \bar n^\alpha F_{\alpha\beta}(\zeta+s\bar n),
 \qquad
 A^{\rm adv}_\beta(\zeta)
 =\int_{-\infty}^0 ds\,
 \bar n^\alpha F_{\alpha\beta}(\zeta+s\bar n).
 \label{eq:A-advanced}
\end{align}
The first representation samples the field strength downstream of the
insertion at $\zeta$ and the second samples it upstream. In a nuclear
matrix element, the longitudinal integration can extend over spectator
nucleons along the corresponding path.

With our Fourier convention $e^{i\ell\cdot \zeta}$, the same choice fixes
the pole prescription. Shifting $z=\zeta+s\bar n$ and regulating the
$s$ integral by $e^{-\epsilon |s|}$ gives
\begin{align}
 \int d^4\zeta\,e^{i\ell\cdot \zeta}A^{\rm ret}_\beta(\zeta)
 &=\frac{i}{\bar n\cdot\ell-i0}
 \int d^4z\,e^{i\ell\cdot z}
 \bar n^\alpha F_{\alpha\beta}(z),
 \label{eq:A-to-F}\\
 \int d^4\zeta\,e^{i\ell\cdot \zeta}A^{\rm adv}_\beta(\zeta)
 &=\frac{i}{\bar n\cdot\ell+i0}
 \int d^4z\,e^{i\ell\cdot z}
 \bar n^\alpha F_{\alpha\beta}(z).
 \label{eq:A-to-F-advanced}
\end{align}
The two prescriptions agree away from
$\bar n\cdot\ell=0$. Their difference is supported at this pole and
encodes the boundary condition on the gluon field.

We carry out the calculation in light-cone gauge throughout. We
present the derivation with the retarded boundary condition and
repeat it with the advanced boundary condition as a cross-check,
giving the corresponding results where the prescription enters.
In each calculation the same boundary condition applies to both
terms of Eq.~\eqref{eq:Tprod-position}. The representation of an
individual insertion depends on this choice, whereas the complete
gauge-invariant amplitude must be independent of it. Comparing the
two prescriptions therefore tests our treatment of the longitudinal
integrals and of any contributions from the boundary condition.

Applying Eq.~\eqref{eq:A-to-F} to each insertion with $\ell = k_{m-i} -
k_{m-i-1}$,
\begin{align}
    \slashed{A}(\zeta_{m-i})\,
    e^{i \zeta_{m-i}\cdot (k_{m-i}-k_{m-i-1})}
    \;\rightarrow\;
    \frac{i\,e^{i \zeta_{m-i}\cdot (k_{m-i}-k_{m-i-1})}}
    {\bar{n}\cdot (k_{m-i}-k_{m-i-1}) - i0}\,
    \bar{n}\cdot \slashed{F}(\zeta_{m-i}),
    \\
    \bar{n}\cdot \slashed{F}(\zeta) \equiv \bar{n}_\alpha F^{\alpha\beta}(\zeta)
    \gamma_\beta,
    \label{eq:F-replacement}
\end{align}
Eq.~\eqref{eq:Tprod-momentum} becomes
\begin{align}
    \int d^4\zeta\, e^{i q_f\cdot \zeta}\, &
    T\left\{J^{\mu}\left(\zeta\right) J^{\alpha}\left(0\right)\right\} \nn \\
    = &  i \sum_{m = 0}^\infty g_s^m \sum_{q} e_q^2\,
    \int d^4\zeta \frac{d^4 k_m}{(2\pi)^4}
    \prod_{i = 0}^{m-1}
    \left\{ d^4 \zeta_{m-i} \frac{d^4 k_{m-i-1}}{(2\pi)^4} \right\} \bar{\chi}_c^q\left(\zeta\right)\gamma^\mu \frac{\slashed{k}_m}{k_m^2+i0}\,
    e^{i \zeta\cdot\left(q_f - k_m\right)}
    \nn \\
    & \times \prod_{i = 0}^{m-1}
    \left\{
        \frac{i\, \bar{n}\cdot \slashed{F}(\zeta_{m-i})\,
        e^{i \zeta_{m-i}\cdot (k_{m-i}-k_{m-i-1})}}
        {\bar{n}\cdot (k_{m-i}-k_{m-i-1}) - i0}
        \frac{\slashed{k}_{m-i-1}}{k_{m-i-1}^2+i0}
    \right\}
    \gamma^\alpha \chi_c^q(0).
    \label{eq:Tprod-F}
\end{align}

We now identify which insertions survive at leading power. Following Refs.~\cite{Qiu:2003vd,Vitev:2006bi}, we retain the transverse gluon insertions with the struck quark at collinear kinematics. Additional subleading-power contributions involving the transverse momentum of the struck quark can enter at twist four, and their systematic treatment is left to future work. Here, we resum the same contributions that entered into \cite{Qiu:2003vd}. The chain in
Eq.~\eqref{eq:Tprod-F} contains $m+1$ quark propagators. Neglecting
transverse momenta, each numerator decomposes as
$\slashed{k} = (n\cdot k)\,\slashed{\bar n}/2
+ (\bar n\cdot k)\,\slashed{n}/2$, and the surrounding projectors retain
a single component from each. The propagators separating the two
insertions of a pair retain the $\slashed n$ term, while those separating
successive pairs retain the $\slashed{\bar n}$ term,
\begin{align}
    \frac{\slashed{\tilde k}}{\tilde k^2 + i0}
    \;\longrightarrow\;
    \frac{\slashed{n}}{2}\,\frac{1}{n\cdot\tilde k + i0},
    \qquad
    \frac{\slashed{k}}{k^2 + i0}
    \;\longrightarrow\;
    \frac{\slashed{\bar n}}{2}\,\frac{1}{\bar n\cdot k + i0}.
    \label{eq:LP-propagators}
\end{align}
The Dirac string therefore alternates between $\slashed{\bar n}$ and
$\slashed n$ projectors separated by the transverse insertions
$\bar n\cdot\slashed F$, and a nonzero trace against the external
$\gamma^\mu,\gamma^\alpha$ requires it to begin and end on
$\slashed{\bar n}$. This yields the structural result on which the power
counting of Sec.~\ref{sec:power-counting-nuclear} rests:

At leading power the amplitude requires an odd number of
quark propagators, and hence an even number of field-strength
insertions. The medium interactions therefore enter in pairs. We stress that, once the transverse momenta of the quark lines are neglected as above, this follows from the Dirac algebra, independently of any assumption about the nuclear state. It is the origin of the paired
structure shown in Fig.~\ref{fig:DVCSn}, in which each pair attaches at
the points $\zeta_{m-i}$ and $\tilde \zeta_{m-i}$, and it is what permits a pair
to be identified with a single color-singlet exchange in
Sec.~\ref{sec:power-counting-nuclear}. Restricting to $m\to 2m$
insertions and introducing the intermediate momenta $\tilde k_{m-i}$ and
positions $\tilde \zeta_{m-i}$, the time-ordered product reads
\begin{align}
    \int & d^4\zeta\, e^{i q_f\cdot \zeta}\, T\!\left\{J^\mu(\zeta)J^\alpha(0)\right\}
    = i \sum_{m = 0}^\infty g_s^{2m} \sum_q e_q^2
    \int d^4\zeta\,  \frac{d^4 k_m}{(2\pi)^4}\,
    \frac{e^{i \zeta\cdot\left(q_f-k_m\right)}}{\bar n\cdot k_m+i0} \nn \\
    & \times \prod_{i=0}^{m-1}
    \Bigg\{
    d^4 \zeta_{m-i}\,
    e^{i \zeta_{m-i}\cdot\left(k_{m-i}-\tilde{k}_{m-i}\right)}
    \frac{d^4 \tilde{k}_{m-i}}{(2\pi)^4}\,
    d^4 \tilde{\zeta}_{m-i}\,
    e^{i \tilde{\zeta}_{m-i}\cdot\left(\tilde{k}_{m-i}-k_{m-i-1}\right)}
    \frac{d^4 k_{m-i-1}}{(2\pi)^4}
    \nn \\
    &\times
    \frac{1}{\bar{n}\cdot (k_{m-i}-\tilde{k}_{m-i})-i0}\,
    \frac{1}{n\cdot \tilde{k}_{m-i}+i0}\,
    \frac{1}{\bar{n}\cdot (\tilde{k}_{m-i}-k_{m-i-1})-i0}\,
    \frac{1}{\bar{n}\cdot k_{m-i-1}+i0}
    \Bigg\}
    \nn \\
    &\times
    \bar{\chi}_c^q(\zeta)\,
    \gamma^\mu \frac{\slashed{\bar{n}}}{2}
    \prod_{i=0}^{m-1}
    \Big\{
    i\,\bar n\!\cdot\!\slashed{F}(\zeta_{m-i})\,
    \frac{\slashed{n}}{2}\,
    i\,\bar n\!\cdot\!\slashed{F}(\tilde{\zeta}_{m-i})\,
    \frac{\slashed{\bar{n}}}{2}
    \Big\}
    \gamma^\alpha
    \chi_c^q(0).
    \label{eq:Tprod-paired}
\end{align}
The two field strengths within a pair are separated by
$\zeta_{m-i}-\tilde \zeta_{m-i}$, whose magnitude is limited by the hadronic
correlation length, whereas the position of the pair as a whole ranges
over the trajectory of the struck quark. This is the separation of scales
underlying the counting of Sec.~\ref{sec:power-counting-nuclear}, in
which each pair supplies a single factor of the available propagation
length.

We now reduce the Dirac structure of the paired insertion. With
$\bar n\cdot F^{\nu} \equiv \bar n_\sigma F^{\sigma\nu}$, the spinor
content between the two field strengths is the projector of the internal
propagator in Eq.~\eqref{eq:LP-propagators}, so that the object to be
evaluated is $\gamma^\nu\,\tfrac{1}{2}\slashed{n}\,\gamma^\beta$
contracted with the two field strengths. Using the Chisholm identity
\begin{align}
    \gamma^\nu \gamma^\sigma \gamma^\beta
    = g^{\nu\sigma}\gamma^\beta - g^{\nu\beta}\gamma^\sigma
    + g^{\sigma\beta}\gamma^\nu
    + i\,\epsilon^{\nu\sigma\beta\delta}\gamma_\delta\gamma_5,
\end{align}
with $\gamma_5 = i\gamma^0\gamma^1\gamma^2\gamma^3$ and
$\epsilon^{0123}=+1$, contracting $\sigma$ with $n_\sigma$, and using that
$\nu,\beta$ are transverse (so $n^\nu=n^\beta=0$), the first and
third terms vanish and the surrounding projectors retain only the
$\slashed{n}$ component of $\gamma_\delta$. Defining
\begin{align}
    g_\perp^{\nu\beta} \equiv g^{\nu\beta}
    -\tfrac{1}{2}\left(n^\nu\bar n^\beta+\bar n^\nu n^\beta\right),
    \qquad
    \epsilon_\perp^{\nu\beta} \equiv \tfrac{1}{2}\,
    \epsilon^{\nu\beta\sigma\tau} n_\sigma \bar n_\tau,
    \qquad n\cdot\bar n = 2,
    \label{eq:epsperp-def}
\end{align}
normalized so that $\epsilon_\perp^{12}=1$, this gives
\begin{align}
    \bar n\!\cdot\!\slashed{F}(\zeta_{m-i})\,
    \frac{\slashed{n}}{2}\,
    \bar n\!\cdot\!\slashed{F}(\tilde{\zeta}_{m-i})
    = -\frac{\slashed{n}}{2}
    \left( g^{\nu\beta}_\perp + i\,\epsilon^{\nu\beta}_\perp
    \gamma_5 \right)
    \bar{n}\cdot F_{\nu}(\zeta_{m-i})\,
    \bar{n}\cdot F_{\beta}(\tilde{\zeta}_{m-i}).
    \label{eq:dirac-reduction}
\end{align}
The two structures carry distinct physical content. The symmetric term
$g^{\nu\beta}_\perp$ carries the \emph{vector}
coupling of the struck quark to the medium. The antisymmetric term
$\epsilon^{\nu\beta}_\perp$ carries an additional $\gamma_5$ and is an
\emph{axial-vector} coupling. This is the same vector and axial-vector
decomposition that governs the bilocal operator in the vacuum, where the
vector projection defines $H,E$ and
the axial-vector projection defines
$\tilde H,\tilde E$. Accordingly, the vector coupling dresses the
unpolarized distributions $H,E$ and the axial-vector coupling dresses the
polarized distributions $\tilde H,\tilde E$. Because the quark
line carries only $\slashed{\bar n}$ and $\slashed{n}$, with all
transverse indices residing on the field strengths, the interaction is
chirality conserving: no chiral-odd
transversity structure is generated at this order. This does not,
however, preclude correlations between the vector and axial-vector
quark projections through the antisymmetric medium insertions, as
made explicit by the Fierz decomposition below.

What remains is to organize the result in terms of longitudinal momentum
fractions. The ordering of the quark line is such that the first
propagator carries momentum $k_0$, followed by $\tilde k_1$, then $k_1$,
and so on, with the components $n\cdot k$ fixed by momentum conservation to $n\cdot\tilde k_i = n\cdot q_f$. We parameterize the momenta as
\begin{align}
    k_i^\mu = \bar{n}\cdot P \left(x_i-\rho\right) \frac{n^\mu}{2}
    + n\cdot q_f \frac{\bar{n}^\mu}{2},
    \qquad
    \tilde{k}_i^\mu = \bar{n}\cdot P \left(\tilde{x}_i-\rho\right)
    \frac{n^\mu}{2} + n\cdot q_f \frac{\bar{n}^\mu}{2},
    \label{eq:k-param}
\end{align}
as depicted in Fig.~\ref{fig:DVCSn}, so that
\begin{align}
    \bar{n}\cdot \left(k_i - \tilde{k}_i\right)
    = \bar{n}\cdot P \left(x_i - \tilde{x}_i\right),
    \qquad
    \bar{n}\cdot \left(\tilde{k}_i - k_{i-1}\right)
    = \bar{n}\cdot P \left(\tilde{x}_i- x_{i-1}\right).
    \label{eq:ktilde-param}
\end{align}
The momenta carrying independent integrations are $k_m$ together with
$\tilde k_{m-i}$ and $k_{m-i-1}$ for $i = 0,\ldots,m-1$, a total of
$2m+1$. We therefore insert the identity
\begin{align}
    & 1 = \int dx_m\,
    \delta\!\left[x_m - \rho - \frac{\bar{n}\cdot k_m}{\bar{n}\cdot P}\right]
    \nn \\
    & \times \prod_{i = 0}^{m-1} \int d\tilde{x}_{m-i}\, dx_{m-i-1}\,
    \delta\!\left[\tilde{x}_{m-i} - \rho - \frac{\bar{n}\cdot
    \tilde{k}_{m-i}}{\bar{n}\cdot P}\right]
    \delta\!\left[x_{m-i-1} - \rho - \frac{\bar{n}\cdot k_{m-i-1}}
    {\bar{n}\cdot P}\right],
    \label{eq:identity}
\end{align}
which assigns one momentum fraction to each independent momentum. Each
$\delta$ function converts a light-cone measure according to
\begin{align}
    \frac{d^4 k}{(2\pi)^4}
    = \frac{1}{2}\,\frac{d(\bar n\cdot k)\, d(n\cdot k)\, d^2 k_\perp}
    {(2\pi)^4}
    \;\longrightarrow\;
    \frac{\bar n\cdot P}{4\pi}\, dx\,
    \frac{d(n\cdot k)\, d^2 k_\perp}{(2\pi)^3}.
\end{align}
After this substitution, the time-ordered product takes the form
\begin{align}
    \int & d^4\zeta\, e^{i q_f\cdot \zeta}\, T\!\left\{J^\mu(\zeta)J^\alpha(0)\right\}
    = \frac{i}{4\pi} \sum_{m = 0}^\infty
    \frac{g_s^{2m}}{\left[(\bar{n}\cdot P)\,16 \pi^2\right]^{m}}
    \sum_q e_q^2\,
    \int d^4\zeta\,  dx_m\,
    \frac{d (n\cdot k_m)\, d^2 k_{m\, \perp}}{(2\pi)^3}\,
    \nn \\
    & \times
    \frac{e^{i \zeta\cdot\left(q_f-k_m\right)}}{x_m - \rho + i0}
    \prod_{i = 0}^{m-1} \Bigg\{
    d\tilde{x}_{m-i}\, dx_{m-i-1}\, d^4 \zeta_{m-i}\,
    \frac{d (n\cdot \tilde{k}_{m-i})\, d^2 \tilde{k}_{m-i\, \perp}}{(2\pi)^3}\,
    d^4 \tilde{\zeta}_{m-i}\,
    \frac{d (n\cdot k_{m-i-1})\, d^2 k_{m-i-1\, \perp}}{(2\pi)^3}
    \nn \\
    &\times
    \frac{e^{i \zeta_{m-i}\cdot\left(k_{m-i}-\tilde{k}_{m-i}\right)}}
    {x_{m-i}-\tilde{x}_{m-i}-i0}\,
    \frac{e^{i \tilde{\zeta}_{m-i}\cdot\left(\tilde{k}_{m-i}-k_{m-i-1}\right)}}
    {\tilde{x}_{m-i}-x_{m-i-1}-i0}\,
    \frac{1}{x_{m-i-1}-\rho+i0}\,
    \frac{1}{n\cdot \tilde{k}_{m-i}+i0}
    \Bigg\}
    \nn \\
    &\times
    \bar{\chi}_c^q(\zeta)\,
    \gamma^\mu \frac{\slashed{\bar{n}}}{2} 
    \prod_{i=0}^{m-1}
    \Big\{
    \left(g^{\nu \beta}_\perp - i\,\epsilon^{\nu \beta}_\perp
    \gamma_5\right)
    \bar{n}\cdot F_{\nu}(\zeta_{m-i})\,
    \bar{n}\cdot F_{\beta}(\tilde{\zeta}_{m-i})
    \Big\}
    \gamma^\alpha \chi_c^q(0).
    \label{eq:Tprod-final}
\end{align}

Eq.~\eqref{eq:Tprod-final} is the operator product expansion of the
electromagnetic current in the nuclear medium, organized as a sum over
the number of color-singlet exchanges with the spectator nucleons. The
perturbative structure is now explicit. The denominators
$x_{m-i}-\tilde x_{m-i}-i0$ and
$\tilde x_{m-i}-x_{m-i-1}-i0$ carry the retarded boundary condition, while the quark poles
$x_{m-i-1}-\rho+i0$ carry the propagation of the struck quark. All
remaining nonperturbative information resides in the matrix element of
the field-strength operators between nuclear states. It is this matrix
element that carries the two-body term of
Sec.~\ref{sec:nuclear-states}, and its evaluation, together with the
longitudinal phase integrals over $\zeta_{m-i}$ and $\tilde \zeta_{m-i}$ whose
oscillation determines the survival of the nuclear enhancement, is the
primary subject of this paper.

We now perform the remaining momentum integrals to express
Eq.~\eqref{eq:Tprod-final} in terms of operators on a single light ray.
We use the scalar ordering $j=1,\ldots,m$, while retaining the descending
order $m,\ldots,1$ of the field-strength matrices along the quark line.
Importantly, we do not impose an ordering between $n\cdot \zeta_j$ and
$n\cdot\tilde \zeta_j$: both possibilities are included in the time-ordered
product.

We begin with the $n\cdot\tilde k_j$ integral.  The pole of the
intermediate quark propagator gives
\begin{align}
    \int\!\frac{d(n\cdot\tilde k_j)}{2\pi}\,
    \frac{\exp\!\left[-\frac{i}{2}(n\cdot\tilde k_j)
        (\bar n\cdot \zeta_j-\bar n\cdot\tilde \zeta_j)\right]}
         {n\cdot\tilde k_j+i0}
    =-i\,\theta(\bar n\cdot \zeta_j-\bar n\cdot\tilde \zeta_j).
    \label{eq:OPE-integrate-tilde-minus}
\end{align}
For the longitudinal fraction $\tilde x_j$ the two poles lie on
opposite sides of the real axis.  Writing
$\delta_j=n\cdot \zeta_j-n\cdot\tilde \zeta_j$, their residues give
\begin{align}
  &\int_{-\infty}^{\infty}\!d\tilde x_j\,
   \frac{e^{-\frac{i}{2}(\bar n\cdot P)\tilde x_j\delta_j}}
   {(x_j-\tilde x_j-i0)
    (\tilde x_j-x_{j-1}-i0)}
  \notag\\
  &\quad =\frac{2\pi i}{x_j-x_{j-1}-i0}
   \left[\theta(\delta_j)
      e^{-\frac{i}{2}(\bar n\cdot P)x_j\delta_j}
   +\theta(-\delta_j)
      e^{-\frac{i}{2}(\bar n\cdot P)x_{j-1}\delta_j}\right].
   \label{eq:OPE-integrate-tilde-x}
\end{align}

The remaining fractions $x_0,x_1,\ldots,x_m$ can be integrated
sequentially.  The longitudinal phases organize the result into
ordered light-cone positions $n\cdot v_j$ on the trajectory of the struck quark, which are distinct from the original
field coordinates.  In particular, the $x_0$ integration produces
$\pi(\bar n\cdot P)\int_0^\infty\!d(n\cdot v_1)\,
\theta(n\cdot \zeta_1-n\cdot v_1)\theta(n\cdot\tilde \zeta_1-n\cdot v_1)$,
with the residual phase
$\exp\{\frac{i}{2}(\bar n\cdot P)(x_1-\rho)n\cdot v_1\}$.
Each subsequent integration introduces $n\cdot v_{j+1}\geq n\cdot v_j$ in the
same way.  After the terminal $x_m$ contour integral the complete
longitudinal-fraction factor is
\begin{align}
  -2\pi i\,[2\pi^2 i\,(\bar n\cdot P)]^m\,
  e^{-\frac{i}{2}(\bar n\cdot P)\rho\,n\cdot \zeta}\,
  & \theta(n\cdot \zeta)
  \int_0^{n\cdot \zeta}\!d(n\cdot v_1)
  \int_{n\cdot v_1}^{n\cdot \zeta}\!d(n\cdot v_2)\cdots
  \int_{n\cdot v_{m-1}}^{n\cdot \zeta}\!d(n\cdot v_m) \nn \\
  & \times 
  \prod_{j=1}^{m}
  \theta(n\cdot \zeta_j-n\cdot v_j)\,
  \theta(n\cdot\tilde \zeta_j-n\cdot v_j).
 \label{eq:OPE-fraction-integrals}
\end{align}
The phase $e^{-\frac{i}{2}(\bar n\cdot P)\rho\,n\cdot \zeta}$ cancels against
the term $+\frac{i}{2}(\bar n\cdot P)\rho\,n\cdot \zeta$ contained in
$-i\zeta\cdot k_m$, so that only the phase of $e^{iq_f\cdot \zeta}$ remains in the
final result.  For $m=0$, the ordered integrations and products are understood to be
unity.

The residual components $n\cdot k_j$, $k_{j\perp}$ and
$\tilde k_{j\perp}$ enter only through Fourier phases.  We use
\begin{align}
 &\int\!\frac{d(n\cdot k)\,d^2k_\perp}{(2\pi)^3}
 e^{\frac{i}{2}(n\cdot k)\bar n\cdot r+ik_\perp\cdot r_\perp}
 =2\,\delta(\bar n\cdot r)\delta^{(2)}(r_\perp),
 \notag\\
 &\int\!\frac{d^2\tilde k_\perp}{(2\pi)^2}
 e^{-i\tilde k_\perp\cdot(\zeta_{j\perp}-\tilde \zeta_{j\perp})}
 =\delta^{(2)}(\zeta_{j\perp}-\tilde \zeta_{j\perp}) .
 \label{eq:OPE-transverse-Fourier}
\end{align}
Their delta functions set all transverse field coordinates to zero
and impose
\begin{align}
 &\bar n\cdot\tilde \zeta_1=0,\qquad
 \bar n\cdot\tilde \zeta_j=\bar n\cdot \zeta_{j-1}\quad(j\geq2),
 \qquad \bar n\cdot \zeta=\bar n\cdot \zeta_m,
 \notag\\
 &0<\bar n\cdot \zeta_1<\bar n\cdot \zeta_2<\cdots<\bar n\cdot \zeta_m.
 \label{eq:OPE-barred-ordering}
\end{align}
What now remains is to perform the ordered $\bar n\cdot \zeta_j$ integrals.
We expand the fields about $\bar n\cdot \zeta_j=0$ but retain their
nonlocal dependence on $n\cdot \zeta_j$ and $n\cdot\tilde \zeta_j$.
Let $n\cdot\partial_{(j)}$ differentiate the ordered product of fields
whose $\bar n$ coordinate is $\bar n\cdot \zeta_j$.  Translating each
such set of fields to $\bar n\cdot \zeta_j=0$ gives
\begin{align}
   \int_0^\infty\!\prod_{j=1}^m d(\bar n\cdot \zeta_j)\,
   \prod_{j=1}^{m-1}\theta(\bar n\cdot \zeta_{j+1}-\bar n\cdot \zeta_j) & \exp\!\left\{\frac{i}{2}(n\cdot q_f)\bar n\cdot \zeta_m
   +\frac12\sum_{j=1}^m(\bar n\cdot \zeta_j)
   n\cdot\partial_{(j)}\right\} \nn \\
   & 
 =\prod_{j=1}^m
 \frac{2i}{n\cdot q_f-i\sum_{\ell=j}^m n\cdot\partial_{(\ell)}+i0}.
 \label{eq:OPE-barred-integrals}
\end{align}
Here the operator on the right acts on the original ordered product
of fields, now evaluated at zero $\bar n$ coordinate.  The identity
follows by setting $w_1=\bar n\cdot \zeta_1$ and
$w_j=\bar n\cdot \zeta_j-\bar n\cdot \zeta_{j-1}$ for $j>1$, so that all
$w_j\geq0$ are integrated independently.  For collinear fields,
$n\cdot\partial_{(j)}\ll n\cdot q_f$, and therefore
\begin{align}
 \prod_{j=1}^m
 \frac{2i}{n\cdot q_f-i\sum_{\ell=j}^m n\cdot\partial_{(\ell)}+i0}
 \simeq \left(\frac{2i}{n\cdot q_f+i0}\right)^m .
 \label{eq:OPE-barred-leading}
\end{align}
This is the first leading-power approximation in the present sequence
of integrations.  In particular, it does not set any of the
$n\cdot \zeta_j$ or $n\cdot\tilde \zeta_j$ to zero, nor does it introduce
a nuclear-size cutoff. There is no additional $1/m!$ from the
$\bar n$ integrations.

We can now reorganize the remaining longitudinal integrations.
Eq.~\eqref{eq:OPE-fraction-integrals} restricts the two field
coordinates within pair $j$ to
$n\cdot \zeta_j\geq n\cdot v_j$ and $n\cdot\tilde \zeta_j\geq n\cdot v_j$.
Changing the integration order, both original field-coordinate
integrals may be absorbed into the composite operator
\begin{align}
 \mathcal O_{\nu\beta}(n\cdot v)
 &\equiv \int_{n\cdot v}^\infty\!d(n\cdot z)
          \int_{n\cdot v}^\infty\!d(n\cdot\tilde z)\,
 \bar n\cdot F_\nu\!\left(\frac{\bar n}{2}\,n\cdot z\right)
 \bar n\cdot F_\beta\!\left(\frac{\bar n}{2}\,n\cdot\tilde z\right).
 \label{eq:OPE-composite-pair}
\end{align}
The order of the two color matrices in this operator is inherited
from the struck-quark line.  This is an operator definition, not a
factorization into nuclear matrix elements, and no short-distance
approximation between the two field strengths has been used. The positions $n\cdot v_j$ are
light-cone positions on the trajectory of the struck quark between the
two quark fields; they are not the positions of the field strengths,
which sit at $n\cdot z$ and $n\cdot\tilde z$ and are integrated inside
$\mathcal O_{\nu\beta}(n\cdot v_j)$ from $n\cdot v_j$ to infinity.

The $s$-channel electromagnetic current product becomes
\begin{align}
&\int d^4\zeta\,e^{iq_f\cdot \zeta}\,
T\!\left\{J^\mu(\zeta)J^\alpha(0)\right\}
\notag\\
&\simeq \frac12\sum_{m=0}^\infty
\left(\frac{i g_s^2}{8(n\cdot q_f+i0)}\right)^m
\sum_q e_q^2
\int_0^\infty\!d(n\cdot \zeta)\,
e^{\frac{i}{2}(\bar n\cdot q_f)\,n\cdot \zeta} \int_0^{n\cdot \zeta}\mathcal D_m v
\notag\\
&\qquad\times
\bar\chi_c^q\!\left(\frac{\bar n}{2}\,n\cdot \zeta\right)
\gamma^\mu\frac{\slashed{\bar n}}{2}
\prod_{i=0}^{m-1}
\left\{
\left(g_\perp^{\nu\beta}
-i\epsilon_\perp^{\nu\beta}\gamma_5\right)
\mathcal O_{\nu\beta}(n\cdot v_{m-i})
\right\}
\gamma^\alpha\chi_c^q(0),
\label{eq:OPE-light-ray-final}
\end{align}
where we have introduced the short-hand notation
\begin{align}
    \int_0^{n\cdot \zeta}\mathcal D_m v
\equiv
\int_{0\le n\cdot v_1\le\cdots\le n\cdot v_m\le n\cdot \zeta}
\prod_{j=1}^{m}d(n\cdot v_j).
\end{align}

Eq.~\eqref{eq:OPE-light-ray-final} is exact up to the leading-power
projections already made, and we do not approximate it further at the
operator level. In particular, the dependence of
$\mathcal O_{\nu\beta}$ on its lower limit is retained. In a nuclear
matrix element, $\mathcal O_{\nu\beta}(n\cdot v_j)$ measures the
field-strength correlations encountered by the struck quark beyond the
light-cone position $n\cdot v_j$, and therefore carries the remaining path
length of the struck quark through the nucleus.

The transverse delta functions of Eq.~\eqref{eq:OPE-transverse-Fourier}
set the transverse coordinates of all fields equal to that of
$\chi_c^q(0)$. Placing this common point at the transverse origin is a
choice of origin. It does not fix where the struck quark crosses the
nucleus. To make this explicit, we translate both currents by a
transverse vector $b_\perp$. Every field then acquires the same transverse
argument, and the composite operator becomes
\begin{align}
 \mathcal O_{\nu\beta}(n\cdot v,b_\perp)
 \equiv \int_{n\cdot v}^\infty\!d(n\cdot z) &
          \int_{n\cdot v}^\infty\!d(n\cdot\tilde z)\,
          \nn \\
 & \bar n\cdot F_\nu\!\left(\frac{\bar n}{2}\,n\cdot z+b_\perp\right)
 \bar n\cdot F_\beta\!\left(\frac{\bar n}{2}\,n\cdot\tilde z+b_\perp\right).
 \label{eq:OPE-composite-pair-b}
\end{align}
No ordering between $n\cdot z$ and $n\cdot\tilde z$ is imposed in
Eq.~\eqref{eq:OPE-composite-pair-b}. The two residues of
Eq.~\eqref{eq:OPE-integrate-tilde-x} supply the two orderings, and their
sum is unordered.  Equivalently,
$\mathcal O_{\nu\beta}=\mathcal O^{>}_{\nu\beta}+\mathcal O^{<}_{\nu\beta}$,
where $\mathcal O^{>}_{\nu\beta}$ and $\mathcal O^{<}_{\nu\beta}$ carry
$\theta(n\cdot z-n\cdot\tilde z)$ and $\theta(n\cdot\tilde z-n\cdot z)$
inside the integrals. Matrix elements defined with one ordering, as in
Ref.~\cite{Qiu:2003vd}, correspond to one of these two terms. With this notation, Eq.~\eqref{eq:OPE-light-ray-final} becomes
\begin{align}
&\int d^4\zeta\,e^{iq_f\cdot \zeta}\,
T\!\left\{J^\mu(\zeta+b_\perp)J^\alpha(b_\perp)\right\}
\simeq \frac12\sum_{m=0}^\infty
\left(\frac{i g_s^2}{8(n\cdot q_f+i0)}\right)^m
\sum_q e_q^2
\int_0^\infty\!d(n\cdot \zeta)
\notag\\
&\qquad\times e^{\frac{i}{2}(\bar n\cdot q_f)\,n\cdot \zeta}
\int_0^{n\cdot \zeta}\mathcal D_m v\;
\bar\chi_c^q\!\left(\frac{\bar n}{2}\,n\cdot \zeta+b_\perp\right)
\gamma^\mu\frac{\slashed{\bar n}}{2} \nn \\
&\qquad \times 
\prod_{i=0}^{m-1}
\left\{
\left(g_\perp^{\nu\beta}
-i\epsilon_\perp^{\nu\beta}\gamma_5\right)
\mathcal O_{\nu\beta}(n\cdot v_{m-i},b_\perp)
\right\}
\gamma^\alpha\chi_c^q(b_\perp).
\label{eq:OPE-light-ray-b}
\end{align}
For a target of definite momentum, the forward matrix element of the left
side is independent of $b_\perp$ by translation invariance. The dependence
on $b_\perp$ becomes physical once the matrix element is resolved in the
transverse plane. At zero skewness the forward matrix element of any
operator on the light ray through the transverse origin can be written as
\begin{align}
\big\langle P\big|\,\mathcal O\,\big|P\big\rangle
=\int d^2b_\perp\int\frac{d^2\Delta_\perp}{(2\pi)^2}\,
e^{-i\Delta_\perp\cdot b_\perp}\,
\Big\langle P+\tfrac{\Delta_\perp}{2}\Big|\,\mathcal O\,
\Big|P-\tfrac{\Delta_\perp}{2}\Big\rangle ,
\label{eq:OPE-impact-parameter}
\end{align}
where the integrand is the matrix element with the light ray at
transverse distance $b_\perp$ from the transverse center of momentum of
the target. In this representation $b_\perp$ is the impact parameter of the
struck quark, and $\mathcal O_{\nu\beta}(n\cdot v_j,b_\perp)$ samples the
gluon field of the nucleus along the line at $b_\perp$, beyond the
light-cone position $n\cdot v_j$. Its matrix elements therefore depend on
the impact parameter in two ways: through the length of that line inside
the nucleus, and through the local strength of the gluon correlations
along it. We assume neither to be uniform.

To organize the Dirac structure we introduce, at each chain position,
the symmetric and antisymmetric transverse contractions
\begin{align}
\mathcal S(n\cdot v_j,b_\perp) &\equiv
g_\perp^{\nu\beta}\mathcal O_{\nu\beta}(n\cdot v_j,b_\perp),
&
\mathcal A(n\cdot v_j,b_\perp) &\equiv
\epsilon_\perp^{\nu\beta}\mathcal O_{\nu\beta}(n\cdot v_j,b_\perp).
\end{align}
Since $\gamma_5$ commutes with the color matrices, the ordered product of
insertions separates into contributions with even and odd numbers of
antisymmetric contractions,
\begin{align}
\prod_{i=0}^{m-1}\left[\mathcal S(n\cdot v_{m-i},b_\perp)
-i\gamma_5\,\mathcal A(n\cdot v_{m-i},b_\perp)\right]
= E_m-i\gamma_5O_m,
\end{align}
where
\begin{align}
E_m
=\frac12\Bigg\{
& \prod_{i=0}^{m-1}\left[\mathcal S(n\cdot v_{m-i},b_\perp)-i\mathcal A(n\cdot v_{m-i},b_\perp)\right]
\nn \\
+ & \prod_{i=0}^{m-1}\left[\mathcal S(n\cdot v_{m-i},b_\perp)+i\mathcal A(n\cdot v_{m-i},b_\perp)\right]
\Bigg\},
\\
O_m
=\frac{1}{2i}\Bigg\{
& \prod_{i=0}^{m-1}\left[\mathcal S(n\cdot v_{m-i},b_\perp)+i\mathcal A(n\cdot v_{m-i},b_\perp)\right] \nn \\
- & \prod_{i=0}^{m-1}\left[\mathcal S(n\cdot v_{m-i},b_\perp)-i\mathcal A(n\cdot v_{m-i},b_\perp)\right]
\Bigg\}.
\end{align}
These definitions preserve the ordering of the medium operators along the
quark line and do not require $\mathcal S$ and $\mathcal A$ to commute.
For $m=0$, $E_0=1$ and $O_0=0$.

We now perform a Fierz decomposition of the quark bilinear. Using
$\gamma_\perp^\mu\slashed{\bar n}\gamma_\perp^\alpha
=-g_\perp^{\mu\alpha}\slashed{\bar n}
+i\epsilon_\perp^{\mu\alpha}\slashed{\bar n}\gamma_5$, at leading twist
\begin{align}
\bar\chi_c^q\!\left(\frac{\bar n}{2}n\cdot \zeta+b_\perp\right)
\gamma^\mu\frac{\slashed{\bar n}}{2} &
\left(E_m-i\gamma_5O_m\right)
\gamma^\alpha\chi_c^q(b_\perp) \nn \\
\qquad = &
-g_\perp^{\mu\alpha}
\bar\chi_c^q\!\left(\frac{\bar n}{2}n\cdot \zeta+b_\perp\right)
\frac{\slashed{\bar n}}{2}
\left(E_m+i\gamma_5O_m\right)
\chi_c^q(b_\perp) \nn \\
\qquad & -
\epsilon_\perp^{\mu\alpha}
\bar\chi_c^q\!\left(\frac{\bar n}{2}n\cdot \zeta+b_\perp\right)
\frac{\slashed{\bar n}}{2}
\left(O_m-i\gamma_5E_m\right)
\chi_c^q(b_\perp).
\label{eq:OPE-light-ray-fierz}
\end{align}
The $s$-channel product of electromagnetic currents is therefore
\begin{align}
\int d^4\zeta\,e^{iq_f\cdot \zeta}\,
T\!\left\{J^\mu(\zeta+b_\perp)J^\alpha(b_\perp)\right\}
\simeq \sum_{m = 0}^\infty \mathcal{J}^{\mu\alpha}_m \left(q_f, b_\perp \right).
\label{eq:OPE-light-ray-decomposed}
\end{align}
where we have used the short-hand
\begin{align}
\mathcal{J}^{\mu\alpha}_m \left(q_f, b_\perp \right) & 
\simeq \frac12 
\left(\frac{i g_s^2}{8(n\cdot q_f+i0)}\right)^m \sum_q e_q^2
\int_0^\infty d(n\cdot \zeta)\,
e^{\frac{i}{2}(\bar n\cdot q_f)\,n\cdot \zeta} \nn \\
&\times
\int_0^{n\cdot \zeta}\mathcal D_m v \Bigg\{
-g_\perp^{\mu\alpha}
\bar\chi_c^q\!\left(\frac{\bar n}{2}n\cdot \zeta+b_\perp\right)
\frac{\slashed{\bar n}}{2}
\left(E_m+i\gamma_5O_m\right)
\chi_c^q(b_\perp)
\notag\\
&
-\epsilon_\perp^{\mu\alpha}
\bar\chi_c^q\!\left(\frac{\bar n}{2}n\cdot \zeta+b_\perp\right)
\frac{\slashed{\bar n}}{2}
\left(O_m-i\gamma_5E_m\right)
\chi_c^q(b_\perp)
\Bigg\}.
\label{eq:OPE-light-ray-decomposed2}
\end{align}
Equations~\eqref{eq:OPE-light-ray-decomposed}
and~\eqref{eq:OPE-light-ray-decomposed2} give the $s$-channel term of
Eq.~\eqref{eq:Tprod-position} with the retarded boundary condition. With
the advanced boundary condition, Eq.~\eqref{eq:A-to-F-advanced} reverses
the sign of $i0$ in every eikonal denominator. Repeating the
integrations above, the chain $0\le n\cdot v_1\le\cdots\le n\cdot v_m\le
n\cdot \zeta$ and all prefactors are unchanged, while both field strengths of
each pair now lie upstream of their chain point. The pair operator becomes
\begin{align}
 \mathcal O^{\rm adv}_{\nu\beta}(n\cdot v,b_\perp)
 \equiv \int_{-\infty}^{n\cdot v}\!d(n\cdot z) &
          \int_{-\infty}^{n\cdot v}\!d(n\cdot\tilde z)\,
          \nn \\
 & \bar n\cdot F_\nu\!\left(\frac{\bar n}{2}\,n\cdot z+b_\perp\right)
 \bar n\cdot F_\beta\!\left(\frac{\bar n}{2}\,n\cdot\tilde z+b_\perp\right),
 \label{eq:OPE-composite-pair-adv}
\end{align}
with the color ordering again inherited from the quark line, and
Eqs.~\eqref{eq:OPE-light-ray-decomposed}
and~\eqref{eq:OPE-light-ray-decomposed2} hold with
$\mathcal O_{\nu\beta}\to\mathcal O^{\rm adv}_{\nu\beta}$ in the
definitions of $\mathcal S$, $\mathcal A$, $E_m$ and
$O_m$. We denote the two results by
$\mathcal J^{\mu\alpha,{\rm ret}}_m$ and
$\mathcal J^{\mu\alpha,{\rm adv}}_m$. The $u$-channel term follows by the crossing $x\to-x$ at the level of the Compton tensor, as discussed above. As we will later show, the result does not depend on the boundary condition. 

\section{The nuclear Compton tensor}
\label{sec:nGPDs}

We now evaluate the nuclear matrix
elements of these operators for the Compton amplitude. In Sec.~\ref{sec:nuclear-twist2}, we evaluate the twist-two amplitude
in the static impulse approximation and obtain its nuclear form factor.
In Sec.~\ref{sec:nuclear-matrix-elements}, we evaluate the twist-four
term with one gluon pair, relate its matrix element to the jet transport
coefficient $\hat q$, and determine how the correction depends on the
remaining path. In Sec.~\ref{sec:nuclear-resummation}, we sum over an
arbitrary number of independent spectator exchanges while retaining the
finite path through the nucleus. Finally, in
Sec.~\ref{sec:nuclear-dis-resummation}, we take the forward DIS limit and
compare the length-enhanced contribution to the transverse structure
function with the corresponding inclusive resummation.

\subsection{Nuclear Compton tensor at twist-2}
\label{sec:nuclear-twist2}

We first evaluate the term with no field-strength insertions in
Eq.~\eqref{eq:OPE-light-ray-decomposed}. For $m=0$ the ordered
integral is unity, $E_0=1$, and $O_0=0$. The
$s$-channel current product then reduces to
\begin{align}
\mathcal{J}^{\mu\alpha}_0 \left(q_f, b_\perp \right) \simeq & \frac12\sum_q e_q^2
\int_0^\infty d(n\cdot \zeta)\,
e^{\frac{i}{2}(\bar n\cdot q_f)n\cdot \zeta}
\Bigg\{
-g_\perp^{\mu\alpha}
\bar\chi_c^q\!\left(\frac{\bar n}{2}n\cdot \zeta+b_\perp\right)
\frac{\slashed{\bar n}}{2}\chi_c^q(b_\perp)
\nn\\
&+i\epsilon_\perp^{\mu\alpha}
\bar\chi_c^q\!\left(\frac{\bar n}{2}n\cdot \zeta+b_\perp\right)
\frac{\slashed{\bar n}}{2}\gamma_5\chi_c^q(b_\perp)
\Bigg\}.
\label{eq:twist2-current-start}
\end{align}

We take the matrix element of Eq.~\eqref{eq:twist2-current-start}
between the nuclear states $|A(P_{Ai})\rangle$ and $|A(P_{Af})\rangle$,
and use the average momentum per nucleon
$ P=(P_{Ai}+P_{Af})/(2A)$. We collect the vector and axial
projections of Eq.~\eqref{eq:vector-axial-projections} into the tensor
\begin{align}
\Phi_{q/A}^{\mu\nu}(x,\xi,t; \mu = Q)
=\left[-g_\perp^{\mu\nu}\Phi_{V,q/A}(x,\xi,t; \mu = Q)
+i\epsilon_\perp^{\mu\nu}\Phi_{\tilde V,q/A}(x,\xi,t; \mu = Q) \right],
\end{align}
where, working at leading order, we have replaced the bare quark correlator by the renormalized one at $\mu=Q$, as in Sec.~\ref{sec:Vacuum}. Fourier transforming with respect to $b_\perp$ at fixed $\xi$, $\xi'$,
and $Q$ gives
\begin{align}
\mathcal T_{{\rm DDVCS},A}^{\mu\alpha}
(\xi,\xi',b_\perp,Q) = \int \frac{d^2\Delta_\perp}{(2\pi)^2}\,
e^{-i\Delta_\perp\cdot b_\perp} \mathcal T_{{\rm DDVCS},A}^{\mu\alpha}
(\xi,\xi',t,Q).
\label{eq:twist2-nuclear-amplitude}
\end{align}

We evaluate this matrix element in the static impulse approximation.
Both quark fields act on the same nucleon, and the coherent amplitude
includes a sum over the position of that nucleon. We neglect binding
and Fermi motion and describe the positions of the nucleon centers by a
density $\rho_A(b_\perp',z_N)$, normalized such that
$\int d^2b_\perp'\,dz_N\,\rho_A(b_\perp',z_N)=A$. We work in the
rest frame of the initial nucleus, with the struck quark moving along
the $-z$ axis for the light-cone vectors of Sec.~\ref{sec:kinematics-sym}, so that $\bar n\cdot P\simeq M$.
Here, $b_\perp'$ is the transverse position of the nucleon center, and
$z_N$ is its position along the direction of motion of the struck quark.

The quark fields in Eq.~\eqref{eq:twist2-current-start} are positioned
relative to the center of the nucleus, while the nucleon matrix element
positions them relative to the center of the struck nucleon. For a
nucleon centered at $(b_\perp',z_N)$, the two differ by the transverse
shift $b_\perp'$ and by the longitudinal displacement
\begin{equation}
r^\mu=\frac{z_N}{2}\left(\bar n^\mu-n^\mu\right),
\label{eq:twist2-nucleon-position}
\end{equation}
which is the displacement $z_N$ along the direction of motion of the struck quark written in light-cone
components. Between momentum eigenstates of the struck nucleon,
translation invariance relates the helicity-even operator at the two
positions,
\begin{align}
&\Big\langle N(p_f)\Big|
\bar\chi_c^q\!\left(\frac{\bar n}{2}n\cdot \zeta+b_\perp-b_\perp'-r\right)
\frac{\slashed{\bar n}}{2}\chi_c^q(b_\perp-b_\perp'-r)\Big|N(p_i)\Big\rangle
\nn\\
&\qquad=e^{-i\Delta\cdot r}\,
\Big\langle N(p_f)\Big|
\bar\chi_c^q\!\left(\frac{\bar n}{2}n\cdot \zeta+b_\perp-b_\perp'\right)
\frac{\slashed{\bar n}}{2}\chi_c^q(b_\perp-b_\perp')\Big|N(p_i)\Big\rangle ,
\label{eq:twist2-translation}
\end{align}
where $p_f-p_i=\Delta$, since the struck nucleon absorbs the full
momentum transfer. The helicity-odd operator, with
$\slashed{\bar n}\gamma_5/2$, translates in the same way. The phase is
\begin{equation}
-\Delta\cdot r=\frac{z_N}{2}\left[n\cdot\Delta
-\bar n\cdot\Delta\right].
\label{eq:twist2-phase-lightcone}
\end{equation}
The large component is fixed by the skewness,
$\bar n\cdot\Delta=-2\xi\,\bar n\cdot P\simeq-2\xi M$. The
small component is fixed by the energy transfer,
$\Delta^0=\tfrac12\left(n\cdot\Delta+\bar n\cdot\Delta\right)$,
which is the recoil energy of the nucleus, of order $-t/(2M_A)$. We
neglect it, which gives $n\cdot\Delta\simeq2\xi M$. Each
component then contributes half of the phase, and
\begin{equation}
-\Delta\cdot r\simeq2\xi Mz_N .
\label{eq:twist2-longitudinal-phase}
\end{equation}
The nucleus recoils along the direction of motion of the struck quark,
and nucleons at different depths contribute with different phases.

Summing over the position of the struck nucleon, the quark sits at the
transverse position $b_\perp-b_\perp'$ relative to the nucleon center,
and the longitudinal translation supplies the phase of
Eq.~\eqref{eq:twist2-longitudinal-phase},
\begin{equation}
\Phi_{q/A}^{\mu\nu}(x,\xi,b_\perp; \mu = Q)\simeq
\int d^2b_\perp'\,dz_N\,\rho_A(b_\perp',z_N)\,e^{2i\xi M z_N}
\Phi_{q/N}^{\mu\nu}(x,\xi,b_\perp-b_\perp'; \mu = Q),
\label{eq:twist2-impulse-profile}
\end{equation}
where $\Phi_{q/N}^{\mu\nu}$ is the same tensor between nucleon states, and we have used a common spatial density for the nucleons. The
transverse displacement could be translated in the same way; we keep
it as a shift, which becomes the phase $e^{i\Delta_\perp\cdot b_\perp'}$
after the Fourier transform of Eq.~\eqref{eq:twist2-nuclear-amplitude}.
The remaining path of the struck quark is not symmetric in $z_N$, so reversing the sign of the longitudinal phase complex-conjugates the path-weighted geometric weights at twist four; we return to this point in Sec.~\ref{sec:nuclear-matrix-elements}.
At twist two the $z_N$ integral only produces the nuclear form factor;
at twist four and beyond it requires additional care.

The transverse convolution becomes a product after Fourier
transformation,
\begin{equation}
\Phi_{q/A}^{\mu\nu}(x,\xi,t; \mu = Q)\simeq
\left[\int d^2b_\perp'\,dz_N\,\rho_A(b_\perp',z_N)\,
e^{i\Delta_\perp\cdot b_\perp'+2i\xi M z_N}\right]
\Phi_{q/N}^{\mu\nu}(x,\xi,t; \mu = Q).
\label{eq:twist2-struck-sum}
\end{equation}
Equation~\eqref{eq:twist2-struck-sum} holds for any density of nucleon
centers. In Sec.~\ref{sec:nuclear-parameterization} we evaluate the
integral in brackets with realistic densities.

To illustrate how the nuclear density shapes the $t$ dependence, we
take the nucleon centers to be uniformly distributed in a sphere of radius
$R_A=r_0A^{1/3}$,
\begin{equation}
\rho_A(b_\perp',z_N)=\rho_0\,
\theta\!\left(R_A^2- b_\perp'^2-z_N^2\right),
\qquad
\rho_0=\frac{3}{4\pi r_0^3},
\label{eq:twist2-density}
\end{equation}
which satisfies the normalization above. The integral over the nucleon
centers is then
\begin{align}
&\int d^2b_\perp'\,dz_N\,\rho_A(b_\perp',z_N)\,
e^{i\Delta_\perp\cdot b_\perp'+2i\xi M z_N}
=3A\sqrt{\frac{\pi}{2}}\,
\frac{J_{3/2}\!\left(R_A\sqrt{\Delta_\perp^2+4\xi^2M^2}\right)}
{\left(R_A\sqrt{\Delta_\perp^2+4\xi^2M^2}\right)^{3/2}},
\label{eq:sphere-FF-3d}
\end{align}
and with $\Delta_\perp^2+4\xi^2M^2\simeq-(1-\xi^2/A^2)\,t\simeq-t$,
\begin{equation}
\int d^2b_\perp'\,dz_N\,\rho_A(b_\perp',z_N)\,
e^{i\Delta_\perp\cdot b_\perp'+2i\xi M z_N}
\simeq 3A\sqrt{\frac{\pi}{2}}\,
\frac{J_{3/2}\!\left(R_A\sqrt{-t}\right)}
{\left(R_A\sqrt{-t}\right)^{3/2}}.
\label{eq:sphere-FF-t}
\end{equation}
This weight approaches $A$ in the forward limit, as required by the
normalization of $\rho_A$. For a heavy nucleus it varies over
$|t-t_{\rm min}|$ of order $1/R_A^2$, much faster than the nucleon matrix
element, and its zeros produce diffractive minima in the coherent
amplitude,
\begin{align}
\left.\mathcal T_{{\rm DDVCS},A}^{\mu\alpha}
(\xi,\xi',t,Q)\right|_{s,\,m=0}
\simeq & 3A\sqrt{\frac{\pi}{2}}\,
\frac{J_{3/2}\!\left(R_A\sqrt{-t}\right)}
{\left(R_A\sqrt{-t}\right)^{3/2}}\,
i \nn \\
&\times \sum_q e_q^2\int dx\,
\frac{\Phi_{q/N}^{\mu\alpha}(x,\xi,t; \mu = Q)}{x-\rho+i0}.
\label{eq:twist2-coherent-amplitude}
\end{align}
The $u$-channel contribution follows from the crossing $x\to-x$, as in
the vacuum amplitude of Eq.~\eqref{eq:vacuum-unsymmetrized-compton}.

\subsection{Compton tensor at twist-4 and the connection to jet transport}
\label{sec:nuclear-matrix-elements}

To understand the origin of nuclear-enhanced power corrections, we first evaluate the term with one field-strength pair in
Eq.~\eqref{eq:OPE-light-ray-decomposed}. This is the twist-four term
within the multiple-scattering series considered here. We proceed in
three steps, including factorization of the nuclear matrix element, the local
transport approximation for the gluon pair, and the remaining
longitudinal integrations.
Keeping the finite path length
explicit distinguishes the length-enhanced contribution from the
terms associated with the ends of the path.

For $m=1$ the ordered products reduce to a single insertion,
$E_1=\mathcal S(a_1,b_\perp)$ and
$O_1=\mathcal A(a_1,b_\perp)$, and
Eq.~\eqref{eq:OPE-light-ray-decomposed} gives
\begin{align}
\mathcal{J}^{\mu\alpha}_1 \left(q_f, b_\perp \right) = &\frac12\,\frac{i g_s^2}{8(n\cdot q_f+i0)}\sum_q e_q^2
\int_0^\infty d(n\cdot \zeta)\,
e^{\frac{i}{2}(\bar n\cdot q_f)\,n\cdot \zeta}
\int_0^{n\cdot \zeta}\! da_1 \nn
\\
&\times\Bigg\{
-g_\perp^{\mu\alpha}
\bar\chi_c^q\!\left(\frac{\bar n}{2}n\cdot \zeta+b_\perp\right)
\frac{\slashed{\bar n}}{2}
\Big[\mathcal S(a_1,b_\perp)+i\gamma_5\,\mathcal A(a_1,b_\perp)\Big]
\chi_c^q(b_\perp) \nn
\\
&\qquad
-\epsilon_\perp^{\mu\alpha}
\bar\chi_c^q\!\left(\frac{\bar n}{2}n\cdot \zeta+b_\perp\right)
\frac{\slashed{\bar n}}{2}
\Big[\mathcal A(a_1,b_\perp)-i\gamma_5\,\mathcal S(a_1,b_\perp)\Big]
\chi_c^q(b_\perp)
\Bigg\}.
\label{eq:twist4-start}
\end{align}
Here, $a_1\equiv n\cdot v_1$ is the chain variable of Eq.~\eqref{eq:OPE-fraction-integrals},
a light-cone position on the trajectory of the struck quark between the
two quark fields.  It is not the position of a field strength: the two
field strengths of the pair sit at $n\cdot z$ and $n\cdot\tilde z$, which
are integrated inside $\mathcal S(a_1,b_\perp)$ and
$\mathcal A(a_1,b_\perp)$ from $a_1$ to infinity, and may therefore lie
anywhere downstream of $a_1$, including beyond $n\cdot \zeta$.

We take the matrix element of Eq.~\eqref{eq:twist4-start} between the
nuclear states $|A(P_{Ai})\rangle$ and $|A(P_{Af})\rangle$ of Sec.~\ref{sec:nuclear-twist2},
with $P$ the average momentum per nucleon.  The operators in Eq.~\eqref{eq:twist4-start} are joint
quark--gluon operators, and separating them into a quark bilocal and a
gluon factor is an approximation to the nuclear state.  To describe the
gluon factor we use the normalized transition matrix element in the spectator
medium,
\begin{equation}
\langle\mathcal X\rangle_{\rm med}
\equiv \frac{\operatorname{Tr}_{\rm med}
\big(\widehat\varrho_{\rm med}\,\mathcal X\big)}
{\operatorname{Tr}_{\rm med}\,\widehat\varrho_{\rm med}},
\label{eq:nuclear-medium-average}
\end{equation}
where the transition density operator $\widehat\varrho_{\rm med}$ describes the
spectator system between the initial and final nuclear states for a specified nuclear geometry and polarization, and the trace runs over the quantum states of the medium.  
It is distinct
from the color trace $\operatorname{tr}_c$ used below.  The brackets do not denote an average over impact parameter, the
position of the hard interaction, or nuclear helicity. Those averages
must be specified separately. A localized description is needed to
locate the nuclear surface relative to the light ray; a forward
momentum-eigenstate expectation value alone does not supply that
geometry.

To describe the gluon factor we use the static model of
Sec.~\ref{sec:nuclear-twist2}.  The spectator medium consists of
nucleons at fixed positions with density $\rho_A$, each in its ground
state and uncorrelated with the others and with the struck nucleon.
The struck nucleon is excluded: gluon correlations within it belong to the nucleon twist-four matrix element.

At fixed nuclear geometry, the independent-scattering approximation treats the field-strength pair as
a color singlet uncorrelated with the struck-quark operator.  Its
symmetric contraction then acts on the color indices of the quark fields
as a multiple of the unit matrix,
\begin{equation}
\langle\mathcal S(a_1,b_\perp)\rangle_{{\rm med},ij}
=\frac{\delta_{ij}}{N_c}
\left\langle\operatorname{tr}_c
\mathcal S(a_1,b_\perp)\right\rangle_{\rm med},
\label{eq:nuclear-color-fierz}
\end{equation}
and the same holds for $\mathcal A$.  For
$\Gamma=\slashed{\bar n}/2$ or $\slashed{\bar n}\gamma_5/2$, the matrix
element therefore factorizes as
\begin{align}
\Big\langle A(P_{Af}) \Big|
\bar\chi_c^q\,\Gamma\,
\mathcal S(a_1,b_\perp)\,
\chi_c^q\Big| A(P_{Ai})\Big\rangle \simeq &
\Big\langle A(P_{Af})\Big|\bar\chi_c^q\,\Gamma\,\chi_c^q\Big|A(P_{Ai})\Big\rangle\,
\nn \\
&\times \frac{1}{N_c}
\left\langle\operatorname{tr}_c
\mathcal S(a_1,b_\perp)\right\rangle_{\rm med},
\label{eq:nuclear-independent}
\end{align}
with the field arguments of Eq.~\eqref{eq:twist4-start}.  The gluon factor is normalized because the quark matrix element
already carries the external-state normalization. This equation is a
fixed-geometry factorization ansatz, not an identity between arbitrary
off-forward matrix elements. In a nuclear calculation, the quark
production weight and the spectator profile must be combined before
averaging over the location of the hard interaction.

The two contractions distinguish the helicity-even and helicity-odd
responses of the gluon field along the trajectory of the struck quark.
The symmetric contraction
$-g_\perp^{\nu\beta}\,\bar n\cdot F_\nu\,\bar n\cdot F_\beta$ is the
correlator that defines the unpolarized gluon distribution, and its medium average defines the local helicity-even jet transport
coefficient,
\begin{align}
\hat q(n\cdot z,b_\perp)
\equiv &
-\frac{g_s^2M}{2N_c(\bar n\cdot P)}\,
g_\perp^{\nu\beta} \nn \\
& \times 
\int_{-\infty}^{\infty}d(n\cdot\tilde z)\,
\left\langle\operatorname{tr}_c
\left[
\bar n\cdot F_\nu\!
\left(\frac{\bar n}{2}n\cdot z+b_\perp\right)
\bar n\cdot F_\beta\!
\left(\frac{\bar n}{2}n\cdot\tilde z+b_\perp\right)
\right]\right\rangle_{\rm med}.
\label{eq:nuclear-qhat-operator}
\end{align}
In the near-forward limit, we approximate this off-forward gluonic correlator by its forward counterpart, which is the jet transport coefficient defined in inclusive processes. The approximation is motivated by a separation of time scales. The fast quark traverses the nuclear medium before the medium can respond to the recoil, so the gluonic correlations it probes are those of the unperturbed medium, while the coherence associated with the overall nuclear recoil is retained in the nuclear transition matrix element. Gauge connections between the field strengths are understood, with the
gauge and boundary prescription of Sec.~\ref{sec:OPE-nuclear}.  The
first field is held at the light-cone distance $n\cdot z$ downstream of
the struck quark, at the transverse position $b_\perp$, and the second is
integrated over its separation from that point.  The normalization
corresponds to transport per unit rest-frame path length, where a
displacement along the ray corresponds to
\begin{equation}
d\ell=\frac{\bar n\cdot P}{2M}\,d(n\cdot z).
\label{eq:nuclear-path-conversion}
\end{equation} 
With this convention $\hat q$ has mass
dimension three and $\int d\ell\,\hat q$ is the transverse-momentum
broadening accumulated along the path (App.~\ref{app:broadening}).  The antisymmetric contraction
$i\epsilon_\perp^{\nu\beta}\,\bar n\cdot F_\nu\,\bar n\cdot F_\beta$ is
the correlator that defines the gluon helicity distribution, and defines
the helicity-odd jet transport coefficient,
\begin{align}
& \hat q_\Delta(n\cdot z,b_\perp)
\equiv 
\frac{i g_s^2M}{2N_c(\bar n\cdot P)}\,
\epsilon_\perp^{\nu\beta} \nn \\
&\qquad \times 
\int_{-\infty}^{\infty}d(n\cdot\tilde z)\,
\left\langle\operatorname{tr}_c
\left[
\bar n\cdot F_\nu\!
\left(\frac{\bar n}{2}n\cdot z+b_\perp\right)
\bar n\cdot F_\beta\!
\left(\frac{\bar n}{2}n\cdot\tilde z+b_\perp\right)
\right]\right\rangle_{\rm med}.
\label{eq:nuclear-qhat-odd}
\end{align}
Both coefficients refer to a specified medium profile along the ray.
Their local interpretation assumes a short pair correlation length.
A sharp vanishing outside the nucleus is an additional local-density
idealization.

The contraction $\mathcal A$ carries an additional $\gamma_5$ relative
to $\mathcal S$. Through the Fierz decomposition, it couples the
helicity-sensitive gluon response to the opposite vector or axial-vector
quark projection. The resulting amplitudes can therefore involve both
unpolarized and helicity GPDs. This coupling does not redefine the GPDs.

The phase-free integral in Eq.~\eqref{eq:nuclear-qhat-odd} requires
care. In the usual translationally invariant forward limit, the
polarized gluon correlator is odd under reversal of the relative
separation. Its full-line integral vanishes if it is regular and
convergent. Equivalently, a continuous odd Fourier transform vanishes
at zero momentum fraction; oddness alone does not establish a finite
one-sided limit of $x\Delta g_N(x)$. Finite longitudinal phases,
boundaries, and connected quark--gluon correlations require a separate
analysis. We retain the definition of $\hat q_\Delta$ but do not assume
that polarization alone makes its zero-frequency limit nonzero.

For the present calculation we neglect the helicity-odd matrix element,
\begin{equation}
\langle\mathcal A(a_1,b_\perp)\rangle_{{\rm med},ij}\simeq0,
\label{eq:nuclear-scalar-restriction}
\end{equation}
and keep the color-singlet expectation value of $\mathcal S$ in
Eq.~\eqref{eq:nuclear-color-fierz}. This restriction is imposed on the
matrix element, rather than on the operator. At higher orders, even
products of helicity-odd insertions can survive in an unpolarized
medium through connected correlations, which are also excluded by the
independent-scattering approximation.

We now express the symmetric pair factor through $\hat q$.  By
Eq.~\eqref{eq:OPE-composite-pair-b}, the integration domain of the pair
is
\begin{align}
\frac{1}{N_c}
\left\langle\operatorname{tr}_c
\mathcal S(a_1,b_\perp)\right\rangle_{\rm med} & = \frac{g_\perp^{\nu\beta}}{N_c}
\int_{a_1}^{\infty}d(n\cdot z)
\int_{a_1}^{\infty}d(n\cdot\tilde z) \nn
\\
&\times\left\langle\operatorname{tr}_c
\left[
\bar n\cdot F_\nu\!
\left(\frac{\bar n}{2}n\cdot z+b_\perp\right)
\bar n\cdot F_\beta\!
\left(\frac{\bar n}{2}n\cdot\tilde z+b_\perp\right)
\right]\right\rangle_{\rm med}.
\label{eq:nuclear-S-exact}
\end{align}
Both field strengths lie downstream of the chain position $a_1$.
Their separation is limited by the correlation length of the gluon field,
which is short compared with the path length through the nucleus.  The
inner integral can therefore be extended over the complete relative
separation, except within one correlation length of the lower limit,
and
\begin{equation}
\frac{1}{N_c}
\left\langle\operatorname{tr}_c
\mathcal S(a_1,b_\perp)\right\rangle_{\rm med}
\simeq
-\frac{2(\bar n\cdot P)}{g_s^2M}
\int_{a_1}^{\infty}d(n\cdot z)\,
\hat q(n\cdot z,b_\perp).
\label{eq:nuclear-S-qhat}
\end{equation}
The pair attached at the chain position $a_1$ thus collects the
jet transport coefficient along the remaining path of the struck quark.

We take the jet transport coefficient to depend on the impact parameter
but to be constant along the ray inside the nucleus,
\begin{equation}
\hat q(n\cdot z,b_\perp)=\hat q(b_\perp)\,
\theta\big(n\cdot z-n\cdot \zeta_{\rm in}(b_\perp)\big)\,
\theta\big(n\cdot \zeta_{\rm out}(b_\perp)-n\cdot z\big),
\label{eq:twist4-qhat-const}
\end{equation}
where $n\cdot \zeta_{\rm in}\leq0$ is the upstream surface and
$n\cdot \zeta_{\rm out}(b_\perp)$ is the light-cone distance from the
struck quark to the downstream surface of the nucleus on the line at
$b_\perp$.  The pair factor then becomes
\begin{equation}
\frac{1}{N_c}
\left\langle\operatorname{tr}_c
\mathcal S(a_1,b_\perp)\right\rangle_{\rm med}
\simeq
-\frac{2(\bar n\cdot P)}{g_s^2M}\,
\hat q(b_\perp)
\big[n\cdot \zeta_{\rm out}(b_\perp)-a_1\big]\,
\theta\!\big(n\cdot \zeta_{\rm out}(b_\perp)-a_1\big).
\label{eq:nuclear-L}
\end{equation}
The step function expresses that a chain position beyond the surface has
no medium in front of it.  The pair factor depends on the impact
parameter in two ways: through the strength $\hat q(b_\perp)$ of the
gluon correlations on the line, and through the remaining path length of
the struck quark. The light-cone distance $n\cdot \zeta_{\rm out}(b_\perp)$ corresponds to a
path length in the rest frame of the nucleus.  In that frame
$P^\mu\simeq(M,\vec 0)$, and writing $\bar n^\mu=\eta\,(1,\hat e)$ with
$|\hat e|=1$ gives $\bar n\cdot P=\eta M$; the light-like displacement
$\frac{\bar n^\mu}{2}\,n\cdot z$ then has spatial length
$\frac{\eta}{2}\,n\cdot z$.  The remaining path length of the struck
quark is therefore
\begin{equation}
L(b_\perp)=\frac{\bar n\cdot P}{2M}\,n\cdot \zeta_{\rm out}(b_\perp),
\label{eq:twist4-L}
\end{equation}
which is invariant under boosts along the light ray, since
$\bar n\cdot P$ and $n\cdot \zeta_{\rm out}$ scale oppositely.
For a sphere of radius $R_A$, the upstream and downstream intersections
of the ray satisfy
\begin{equation}
\frac{\bar n\cdot P}{2M}
\big[n\cdot \zeta_{\rm out}(b_\perp)-n\cdot \zeta_{\rm in}(b_\perp)\big]
=2\sqrt{R_A^2- b_\perp^2},
\qquad  b_\perp<R_A,
\label{eq:nuclear-chord}
\end{equation}
with $n\cdot \zeta_{\rm in}\le0\le n\cdot \zeta_{\rm out}$, so that $L(b_\perp)$
is set by the chord and by the position of the struck quark within it.
For a dilute system of independent nucleons,
\begin{equation}
\hat q(b_\perp)
\simeq
\frac{4\pi^2\alpha_s C_F}{N_c^2-1}\,
\rho_A(b_\perp)\,
G_0(\mu),
\qquad
G_0(\mu)\equiv\lim_{x\to0^+}x\,g_N(x,\mu),
\label{eq:nuclear-qhat-dilute}
\end{equation}
provided this small-$x$ limit exists. Here $g_N$ is the gluon distribution of a nucleon and $\rho_A(b_\perp)$
is the rest-frame nucleon number density on the line at $b_\perp$.  For a
uniform sphere with $R_A=r_0A^{1/3}$, the density
$\rho_0=3/(4\pi r_0^3)$ and therefore $\hat q$ are independent of both
$b_\perp$ and $A$, and the dependence on the impact parameter and on the
nucleus enters through the path length alone. Here $\rho_A$ is a
volume density, not the transverse thickness. Using the smooth total
density to represent spectator nucleons is a large-$A$ approximation;
its extrapolation to $A=1$ must be specified separately.

We next denote by $\Phi_{q/A}^{\mu\nu}$ the complete vector and axial-vector
quark structure, including the external-state kinematic factors.
Its normalization is fixed by
\begin{equation}
\begin{split}
\Bigg[\Big\langle A(P_{Af})\Big|
-g_\perp^{\mu\nu}
\bar\chi_c^q\!\left(\frac{\bar n}{2}n\cdot \zeta\right)
\frac{\slashed{\bar n}}{2}\chi_c^q(0) & +i\epsilon_\perp^{\mu\nu}
\bar\chi_c^q\!\left(\frac{\bar n}{2}n\cdot \zeta\right)
\frac{\slashed{\bar n}}{2}\gamma_5\chi_c^q(0)
\Big|A(P_{Ai})\Big\rangle\Bigg]_{b_\perp}
\\
&\qquad=
(\bar n\cdot P)\int dx\,
e^{\frac{i}{2}(x-\xi)(\bar n\cdot P)n\cdot \zeta}
\Phi_{q/A}^{\mu\nu}(x,\xi,b_\perp; \mu = Q).
\end{split}
\label{eq:twist4-quark-ME}
\end{equation}
Here $[\cdots]_{b_\perp}$ means the transverse Fourier transform of
the off-forward matrix element, not a forward matrix element of a
transversely shifted operator:
\begin{equation}
\Phi_{q/A}^{\mu\nu}(x,\xi,b_\perp; \mu = Q)
=\int\frac{d^2\Delta_\perp}{(2\pi)^2}
e^{-i\Delta_\perp\cdot b_\perp}
\Phi_{q/A}^{\mu\nu}(x,\xi,t; \mu = Q).
\label{eq:nuclear-impact-GPD}
\end{equation}
The phase $e^{-i\xi(\bar n\cdot P)n\cdot \zeta/2}$ follows from
translating the quark bilocal to symmetric positions.
The Fourier transform acts on the full helicity matrix element.
For a spin-$1/2$ target its vector and axial-vector decomposition
contains $H,E$ and $\tilde H,\tilde E$, with that target's
momenta and mass; a nuclear matrix element cannot in general be
replaced by nucleon spinors. For a nucleon we write
$\Phi_{q/N}^{\mu\nu}$ instead.

For one pair, substituting Eqs.~\eqref{eq:nuclear-S-qhat} and
\eqref{eq:twist4-quark-ME} into Eq.~\eqref{eq:twist4-start} gives
\begin{align}
\left.\mathcal T_{{\rm DDVCS},A}^{\mu\alpha}
(\xi,\xi',b_\perp,Q)\right|_{s,\,m=1}
=&-\frac{i(\bar n\cdot P)^2}{8M(n\cdot q_f)}
\sum_q e_q^2\int dx\,\Phi_{q/A}^{\mu\alpha}(x,\xi,b_\perp; \mu = Q) \nn
\\
\times\int_0^\infty d(n\cdot \zeta)\, &
e^{\frac{i}{2}(\bar n\cdot P)(x-\rho+i0)n\cdot \zeta}
\int_0^{n\cdot \zeta}da_1\int_{a_1}^{\infty}d(n\cdot z)\,
\hat q(n\cdot z,b_\perp).
\label{eq:twist4-assembled}
\end{align}
The three longitudinal variables retain their previous meanings:
$n\cdot \zeta$ is the separation of the quark fields, $a_1$ is the
auxiliary chain position, and $n\cdot z$ is the position of the gluon
pair in the local transport approximation. For a given $n\cdot z$,
the allowed chain positions satisfy
$0\leq a_1\leq\min(n\cdot \zeta,n\cdot z)$. Consequently,
\begin{equation}
\int_0^{n\cdot \zeta}da_1\int_{a_1}^{\infty}d(n\cdot z)\,
\hat q(n\cdot z,b_\perp)
=\int_0^\infty d(n\cdot z)\,
\hat q(n\cdot z,b_\perp)\min(n\cdot \zeta,n\cdot z).
\label{eq:twist4-min}
\end{equation}
For the uniform profile of Eq.~\eqref{eq:twist4-qhat-const}, this is
\begin{align}
\int_0^{n\cdot \zeta}da_1\int_{a_1}^{\infty} & d(n\cdot z)\,
\hat q(n\cdot z,b_\perp) \nn \\
& =\hat q(b_\perp)
\begin{cases}
(n\cdot \zeta)(n\cdot \zeta_{\rm out})-\frac12(n\cdot \zeta)^2,
&0\leq n\cdot \zeta<n\cdot \zeta_{\rm out},\\[2pt]
\frac12(n\cdot \zeta_{\rm out})^2,
&n\cdot \zeta\geq n\cdot \zeta_{\rm out}.
\end{cases}
\label{eq:twist4-min-uniform}
\end{align}
For a short quark separation, the first term grows with the remaining
path through the nucleus. Once the separation exceeds that path,
the integral saturates. Both branches are needed in the Fourier
integral, whose upper limit remains infinity. In Ref.~\cite{Qiu:2003vd}, the authors retained the first term with $0 < n\cdot \zeta < n\cdot \zeta_{\rm out}$ while they dropped the remaining terms.

The remaining integration follows from
\begin{equation}
\begin{split}
&\int_0^\infty d(n\cdot \zeta)\,
e^{\frac{i}{2}(\bar n\cdot P)(x-\rho+i0)n\cdot \zeta}
\min(n\cdot \zeta,n\cdot z) =
\frac{4\left[e^{\frac{i}{2}(\bar n\cdot P)
(x-\rho+i0)n\cdot z}-1\right]}
{(\bar n\cdot P)^2(x-\rho+i0)^2}.
\end{split}
\label{eq:twist4-kernel}
\end{equation}
Integrating $n\cdot z$ from zero to $n\cdot \zeta_{\rm out}$ then yields
\begin{align}
\left.\mathcal T_{{\rm DDVCS},A}^{\mu\alpha}
(\xi,\xi',b_\perp,Q)\right|_{s,\,m=1}
=&i\sum_q e_q^2\int dx\,
\Phi_{q/A}^{\mu\alpha}(x,\xi,b_\perp; \mu = Q) \Bigg\{
\frac{\hat q(b_\perp)L(b_\perp)}
{2P \cdot q_f(x-\rho+i0)^2} \nn
\\
&-
\frac{2 i\xi' \hat q(b_\perp)}
{M Q^2}
\frac{1-e^{\frac{i}{2}(\bar n\cdot P)
(x-\rho+i0)n\cdot \zeta_{\rm out}(b_\perp)}}
{(x-\rho+i0)^3}
\Bigg\}.
\label{eq:twist4-exact}
\end{align}
Here $L(b_\perp)$ is the rest-frame path already defined in
Eq.~\eqref{eq:twist4-L}. To identify the length-enhanced contribution, it is useful to
integrate by parts in $x$. We identify three terms after performing this integration
\begin{align}
\left.\mathcal T_{{\rm DDVCS},A}^{\mu\alpha}(\xi,\xi',b_\perp,Q)\right|_{s,\,m=1}
=&\left.\mathcal T_{{\rm DDVCS},A}^{\mu\alpha\, {\rm shift}}(\xi,\xi',b_\perp,Q)\right|_{s,\,m=1}
+\left.\mathcal T_{{\rm DDVCS},A}^{\mu\alpha\, {\rm dis}}(\xi,\xi',b_\perp,Q)\right|_{s,\,m=1}
\nn\\
&+\left.\mathcal T_{{\rm DDVCS},A}^{\mu\alpha\, {\rm surf}}(\xi,\xi',b_\perp,Q)\right|_{s,\,m=1},
\label{eq:twist4-three-terms}
\end{align}
where the name of each of the terms will become clear shortly. The first term is defined by
\begin{align}
\left.\mathcal T_{{\rm DDVCS},A}^{\mu\alpha\, {\rm shift}}(\xi,\xi',b_\perp,Q)\right|_{s,\,m=1}
=&i\sum_q e_q^2\int dx\,
\frac{\delta x(b_\perp)\,\partial_x \Phi_{q/A}^{\mu\alpha}(x,\xi,b_\perp; \mu = Q)}{x-\rho+i0},
\end{align}
where we have introduced the short-hand notation
\begin{align}
\delta x(b_\perp)= & \frac{\hat q(b_\perp)L(b_\perp)}{2P \cdot q_f},
\label{eq:twist4-shift-term}
\end{align}
where we have used $P\cdot q_f  = Q^2/4\xi'$. The remaining terms are given by
\begin{align}
\left.\mathcal T_{{\rm DDVCS},A}^{\mu\alpha\, {\rm dis}}(\xi,\xi',b_\perp,Q)\right|_{s,\,m=1}
=&\frac{\xi' \hat q(b_\perp)}{M Q^2}
\sum_q e_q^2\int dx\,
\frac{\partial_x^2 \Phi_{q/A}^{\mu\alpha}(x,\xi,b_\perp; \mu = Q)}{x-\rho+i0},
\label{eq:twist4-dispersive-term}
\end{align}
\begin{align}
\left.\mathcal T_{{\rm DDVCS},A}^{\mu\alpha\, {\rm surf}}(\xi,\xi',b_\perp,Q)\right|_{s,\,m=1}
=&-2 \xi' \frac{\hat q(b_\perp)}{M\,Q^2}
\sum_q e_q^2\int dx\,
\frac{e^{\frac{i}{2}(\bar n\cdot P)(x-\rho+i0)\,n\cdot \zeta_{\rm out}(b_\perp)}}
{(x-\rho+i0)^3}\,
\nn \\
&\times 
\Phi_{q/A}^{\mu\alpha}(x,\xi,b_\perp; \mu = Q).
\label{eq:twist4-surface-term}
\end{align}
Each of these terms depends differently on the coherence length and also on the size of the medium. The first is proportional to $L(b_\perp)$ through
$\delta x(b_\perp)$ and is the term enhanced by the nuclear size; relative to
the twist-two amplitude it is of order
$\hat q L/[2P \cdot q_f]$ divided by the interval in $x$
over which the GPD varies, the $\lambda^2A^{1/3}$ of
Sec.~\ref{sec:power-counting-nuclear}. As we will later show, and as can be anticipated by the first derivative, this term shifts the $x$ distribution of the partons in the nuclear matter by the amount $\delta x(b_\perp)$. The second term is independent of the nuclear size. It originates in the
quadratic term of Eq.~\eqref{eq:twist4-min-uniform}, which arises between the two currents. The length that enters is the propagation distance of the quark, $n\cdot \zeta$, which is controlled by the formation length and the Ioffe length. Relative to the first term it scales like $n\cdot \zeta / L$. 
While the first term can be interpreted as a shift associated with re-scattering with the gluon fields, this term depends on the separation $n\cdot \zeta$, and thus partons which exhibit different wavelengths will be affected differently. As $n\cdot \zeta \sim L$ this term becomes comparable with the first, resulting in large corrections to the small-$x$ distributions. However, for $n\cdot \zeta \ll L$, this term is suppressed relative to the first. This term thus admits the interpretation of being a dispersive contribution to cold nuclear matter. The surface term arises once $n\cdot \zeta > L$ where we expect both the formation length and the Ioffe length to exceed the extent of the nuclear matter. In the dipole picture, the generated quark anti-quark pair interacts with the medium and then annihilates. Related effects of the finite extent of the medium have recently been studied for jets in hot QCD matter, including the onset of the medium relative to the formation time of the jet~\cite{Lamas:2026ntq} and transverse boundaries in momentum broadening~\cite{Carrio:2026bzc}.

By studying these three terms, we see that the shift dominates the region where the coherence length is small relative to $L$. In the region where the coherence length becomes the same order of magnitude as $L$, all three terms become equally important, although they have different physical interpretations. The focus of this paper will be the region where $L_C < L$ such that the first term dominates. However, we retain the other two terms in expressions when possible. 

We now combine the fixed-path result with the static
production model introduced at twist two. The production
position is not measured and must be integrated over, while
the transverse momentum transfer remains fixed. We measure the longitudinal coordinate $z_N$ along the
direction of motion of the struck quark. For a nucleon
centered at $(b_\perp',z_N)$, the remaining path is
\begin{equation}
\begin{split}
L(b_\perp',z_N)
&=\sqrt{R_A^2- b_\perp'^2}-z_N,
\\
-\sqrt{R_A^2- b_\perp'^2}
&\leq z_N\leq
\sqrt{R_A^2- b_\perp'^2}.
\end{split}
\label{eq:twist4-production-path}
\end{equation}
Here we evaluate the path at the nucleon center, neglecting
its variation across the intrinsic transverse extent of
the nucleon. This is an additional geometric approximation.
The intrinsic transverse profile can still be retained in
the quark matrix element, as in the twist-two convolution.

Each production position contributes the intrinsic
nucleon matrix element
$\Phi_{q/N}^{\mu\nu}(x,\xi,b_\perp-b_\perp'; \mu = Q)$,
multiplied by the fixed-path factors derived above.
The transverse convolution becomes a product after
Fourier transformation. We use the same spin projections,
intrinsic nucleon input, and small-skewness kinematic
approximations as in the twist-two impulse model.
For the uniform sphere, $\hat q$ is constant inside the
nucleus and can be taken outside the geometric integrals.
Eq.~\eqref{eq:twist4-exact} then gives
\begin{align}
\left.\mathcal T_{{\rm DDVCS},A}^{\mu\alpha}(\xi,\xi',t,Q)\right|_{s,\,m=1}
\simeq &
\int d^2b_\perp'\,dz_N\,\rho_A(b_\perp',z_N)\,
e^{i\Delta_\perp\cdot b_\perp'+2i\xi Mz_N} \nn \\
& 
\left.\mathcal T_{{\rm DDVCS},N}^{\mu\alpha}
\Big(\xi,\xi',t,Q;\,L(b_\perp',z_N)\Big)\right|_{s,\,m=1}.
\label{eq:twist4-coherent-sum}
\end{align}
The transverse integration variable in this expression
labels the nucleon center. These integrals construct the
nuclear correction from the intrinsic nucleon input;
they are not additional production averages to be applied
to an already integrated nuclear GPD. At twist-4, the longitudinal phase factor becomes important. In the limit that $\xi \ll 1/(M R_A)$, the contributions to the amplitude add coherently. Outside this region, these contributions give important phases that need to be considered. For the purposes of this paper, we will work in the region where
$R_N\lesssim L_C\ll R_A$, such that $1/(MR_A)\ll\xi\lesssim1/(MR_N)$. In this
region the production phase varies by many radians across the nucleus, so
production points at different depths no longer add in phase, and since their
remaining paths differ, the rescattering correction is weighted differently from the twist-two amplitude.

To integrate in $b_\perp'$, we need a model for $\hat{q}(b_\perp)$. The effect of the spatial profile of $\hat q$ on coherent DVCS is studied in Ref.~\cite{Terry:2026upi}, and Sec.~\ref{sec:nuclear-parameterization} uses a density-dependent $\hat q$. Here we take the uniform sphere, for which $\hat{q}$ is independent of $b_\perp'$. In this model, recovering the $t$-dependence of the dispersive term is the simplest. Its geometric weight reduces to the same one that enters in the twist-2 case in Eq.~\eqref{eq:sphere-FF-t}. Thus we can obtain
\begin{align}
\left.\mathcal T_{{\rm DDVCS},A}^{\mu\alpha\,{\rm dis}}(\xi,\xi',t,Q)\right|_{s,\,m=1}
\simeq & 3A\sqrt{\frac{\pi}{2}}\,
\frac{J_{3/2}\!\left(R_A\sqrt{-t}\right)}{\left(R_A\sqrt{-t}\right)^{3/2}}\,
\xi' \frac{\hat q}{M\,Q^2} \nn \\
& \times 
\sum_q e_q^2\int dx\,
\frac{\partial_x^2 \Phi_{q/N}^{\mu\alpha}(x,\xi,t; \mu = Q)}{x-\rho+i0}.
\label{eq:twist4-dispersive-t}
\end{align}

The shift term at fixed momentum transfer follows by summing the fixed-path
shift term over production points with the coherent phase, as at twist two,
\begin{align}
\left.\mathcal T_{{\rm DDVCS},A}^{\mu\alpha\,{\rm shift}}(\xi,\xi',t,Q)\right|_{s,\,m=1}
= & \int d^2b_\perp\,dz_N\,\rho_A(b_\perp,z_N)\,
e^{i\Delta_\perp\cdot b_\perp+2i\xi Mz_N} \nn \\
& \times 
i\sum_q e_q^2\int dx\,
\frac{\delta x(b_\perp,z_N)\,\partial_x \Phi_{q/N}^{\mu\alpha}(x,\xi,t; \mu = Q)}{x-\rho+i0},
\end{align}
where $b_\perp$ now labels the nucleon center and
\begin{equation}
\delta x(b_\perp,z_N)=\frac{\hat q}
{2P \cdot q_f} \left(\sqrt{R_A^2-b_\perp^2}-z_N\right).
\end{equation}
Since $\hat q$ is constant inside the uniform sphere, the production
point enters only through the remaining path
$L(b_\perp,z_N)=\sqrt{R_A^2-b_\perp^2}-z_N$. We therefore group together the
nucleons with the same remaining path, with the coherent path
distribution
\begin{equation}
\mathcal P_A(L,\xi,t)\equiv\int d^2b_\perp\,dz_N\,\rho_A(b_\perp,z_N)\,
e^{i\Delta_\perp\cdot b_\perp+2i\xi Mz_N}\,
\delta\big(L-L(b_\perp,z_N)\big).
\label{eq:twist4-P}
\end{equation}
The shift term then becomes
\begin{align}
\left.\mathcal T_{{\rm DDVCS},A}^{\mu\alpha\,{\rm shift}}(\xi,\xi',t,Q)\right|_{s,\,m=1}
= & i\sum_q e_q^2\int\frac{dx}{x-\rho+i0}
\partial_x \Phi_{q/N}^{\mu\alpha}(x,\xi,t; \mu = Q)
\nn \\
&\times \int_0^{2R_A}dL\,
\mathcal P_A(L,\xi,t)\,\delta x(L)
,
\label{eq:twist4-shift-P}
\end{align}
where $\delta x(L) = 2 \xi' \hat{q} L /Q^2$. The integral of $\mathcal P_A$ over $L$ is the twist-two weight,
Eq.~\eqref{eq:sphere-FF-t}. Integrating over $z_N$ fixes
$z_N=\sqrt{R_A^2-b_\perp^2}-L$, which leaves
\begin{equation}
\mathcal P_A(L,\xi,t)=2\pi\rho_0\int_0^{\sqrt{R_A^2-L^2/4}}db_\perp\,b_\perp\,
J_0(|\Delta_\perp|b_\perp)\,\cos\left(2\xi M\left(\sqrt{R_A^2-b_\perp^2}-L\right)\right),
\label{eq:twist4-P-1d}
\end{equation}
where $0\leq L\leq2R_A$. We have not found a closed form for this integral at
$\Delta_\perp\neq0$; its evaluation is discussed in
App.~\ref{app:geometry}. We also note that to arrive at this expression, we have dropped the imaginary part entering into the integral. We do this since it is odd in $\xi$ and thus breaks time-reversal invariance, under which the Compton amplitude is even in $\xi$ at fixed $\rho$ and $t$.

In the forward limit the production phase is absent, and $\mathcal P_A$
is $A$ times the distribution of remaining paths,
\begin{equation}
\mathcal P_A(L,\xi = 0,t = 0)=A\,\frac{3}{4R_A}\left(1-\frac{L^2}{4R_A^2}\right),
\label{eq:twist4-P-forward}
\end{equation}
whose mean is $3R_A/4$. The shift is then real and evaluated at the
mean path. At finite skewness the production phase depends on the depth
of the struck nucleon and hence on its remaining path. For $\xi MR_A\gg1$
the phase oscillates rapidly along the beam, and contributions from the
interior cancel. Integrated against a function of $L$ that varies slowly
over the length $1/(2\xi M)$, the distribution of Eq.~\eqref{eq:twist4-P},
before its real part is taken, then reduces to its two endpoints,
\begin{equation}
\mathcal P_A(L,\xi,t)\simeq-\frac{3A}{2\left(R_A\sqrt{-t}\right)^2}
\left[e^{iR_A\sqrt{-t}}\,\delta(L)
+e^{-iR_A\sqrt{-t}}\,\delta\!\left(L-\frac{4\xi MR_A}{\sqrt{-t}}\right)\right],
\label{eq:twist4-P-edge}
\end{equation}
up to corrections of relative order $1/(R_A\sqrt{-t})$. Its real part, which enters Eq.~\eqref{eq:twist4-P-1d}, follows by replacing $e^{\pm iR_A\sqrt{-t}}$ with $\cos(R_A\sqrt{-t})$ at both ends. We keep the complex forms in the intermediate steps below, where they distinguish the front and back of the nucleus, and take the real part at the end. A quark struck
at the back of the nucleus has no remaining path. A quark struck at the
front traverses $4\xi MR_A/\sqrt{-t}$, which is the full diameter at
$t_{\rm min}$. Only the front therefore contributes to the shift. Since
$R_A\sqrt{-t}$ is of order ten for heavy nuclei in the kinematics of
interest, the numerical results use Eq.~\eqref{eq:twist4-P-1d}
directly.

The surface term at fixed momentum transfer follows in the same way. A
nucleon centered at $(b_\perp,z_N)$ contributes the fixed-path surface term
\begin{align}
\left.\mathcal T_{{\rm DDVCS},A}^{\mu\alpha\,{\rm surf}}(\xi,\xi',t,Q)\right|_{s,\,m=1}
=&-2 \xi' \frac{\hat q}{M\,Q^2}\sum_q e_q^2\int dx\,
\frac{\Phi_{q/N}^{\mu\alpha}(x,\xi,t; \mu = Q)}{(x-\rho+i0)^3}
\nn\\
\times\int d^2b_\perp\,dz_N\, & \rho_A(b_\perp,z_N)\,
e^{i\Delta_\perp\cdot b_\perp+2i\xi Mz_N}\,
e^{iM(x-\rho+i0)\left(\sqrt{R_A^2-b_\perp^2}-z_N\right)}.
\end{align}
The geometric weight now depends on $x$, because the phase accumulated up to
the exit from the nucleus depends on the formation length of the intermediate quark.
For $|x-\rho|\ll2\xi$ this phase varies slowly compared with the production
phase. Performing the $z_N$ integral and expanding about the front and back of
the nucleus as for the shift term, we obtain
\begin{align}
\left.\mathcal T_{{\rm DDVCS},A}^{\mu\alpha\,{\rm surf}}(\xi,\xi',t,Q)\right|_{s,\,m=1}
\simeq{}&\frac{3A}{2\left(R_A\sqrt{-t}\right)^2}\,
\frac{2 \xi' \hat q}{M\,Q^2}
\sum_q e_q^2\int dx\,
\frac{\Phi_{q/N}^{\mu\alpha}(x,\xi,t; \mu = Q)}{(x-\rho+i0)^3}
\nn\\
\times\Bigg[e^{iR_A\sqrt{-t}}
& +e^{-iR_A\sqrt{-t}}\,
\exp\!\left(2iM(x-\rho+i0)R_A\,\frac{2\xi M}{\sqrt{-t}}\right)\Bigg].
\label{eq:twist4-surface-t}
\end{align}
The first term comes from the back of the nucleus, where no exit phase is
accumulated; the second from the front, where the quark traverses the path
$2R_A\cdot2\xi M/\sqrt{-t}$. For $|x-\rho|\gtrsim2\xi$ the exit phase
oscillates rapidly in $x$, and these contributions are suppressed after
integration against a smooth nucleon input.

To compare with the dispersive term, we use
$(\bar n\cdot P)(n\cdot q_f)=2P\cdot q_f$, integrate by parts twice in
$x$, and keep the leading behavior of its geometric weight for
$R_A\sqrt{-t}\gg1$,
\begin{align}
\left.\mathcal T_{{\rm DDVCS},A}^{\mu\alpha\,{\rm dis}}(\xi,\xi',t,Q)\right|_{s,\,m=1}
\simeq{}&-\frac{3A}{2\left(R_A\sqrt{-t}\right)^2}
\left[e^{iR_A\sqrt{-t}}+e^{-iR_A\sqrt{-t}}\right]
\frac{2 \xi' \hat q}{M\,Q^2}
\nn\\
&\times\sum_q e_q^2\int dx\,
\frac{\Phi_{q/N}^{\mu\alpha}(x,\xi,t; \mu = Q)}{(x-\rho+i0)^3}.
\label{eq:twist4-dispersive-t-edge}
\end{align}
The contribution of the back of the nucleus, proportional to
$e^{iR_A\sqrt{-t}}$, cancels between the dispersive and surface terms, as it
must, since a quark struck at the back has no medium ahead of it. Their sum
comes only from the front,
\begin{align}
&\left.\mathcal T_{{\rm DDVCS},A}^{\mu\alpha\,{\rm dis}}(\xi,\xi',t,Q)\right|_{s,\,m=1}
+\left.\mathcal T_{{\rm DDVCS},A}^{\mu\alpha\,{\rm surf}}(\xi,\xi',t,Q)\right|_{s,\,m=1} \simeq-\frac{3A\,e^{-iR_A\sqrt{-t}}}{2\left(R_A\sqrt{-t}\right)^2}\,
\frac{2 \xi' \hat q}{M\,Q^2} \nn \\
&\qquad \times 
\sum_q e_q^2\int dx\,
\frac{\Phi_{q/N}^{\mu\alpha}(x,\xi,t; \mu = Q)}{(x-\rho+i0)^3}
\left[1-\exp\!\left(2iM(x-\rho+i0)R_A\,\frac{2\xi M}{\sqrt{-t}}\right)\right].
\label{eq:twist4-dis-surf-t}
\end{align}
This is the fixed-path result for a quark with remaining path
$2R_A\cdot2\xi M/\sqrt{-t}$, weighted by the contribution of the front of the
nucleus to the twist-two amplitude. Near $x=\rho$ the bracket vanishes
linearly, leaving a double pole, which cancels against the shift term,
Eq.~\eqref{eq:twist4-shift-P}, before its integration by parts. Away from the
pole, over intervals $|x-\rho|\gtrsim\sqrt{-t}/(4\xi M^2R_A)$, the exponential
oscillates rapidly and averages out against a nucleon input that is smooth on
the scale of $\xi$. The remaining term in brackets then gives, after
integration by parts, the dispersive contribution from the front of the
nucleus.

In the region considered here the dispersive and surface terms are
subleading. At fixed path, for a nucleon input that varies on the scale
$|\rho|$ near $x=\rho$, their ratio to the shift term in
Eq.~\eqref{eq:twist4-exact} is of order $1/(M|\rho|L)$, which is the
Ioffe length divided by the path. The coherent path distribution
weights paths up to the diameter of the nucleus. In the forward limit
their mean is $3R_A/4$; for $\xi MR_A\gg1$ only the path
$4\xi MR_A/\sqrt{-t}$ from the front contributes, which is the full
diameter at $t_{\rm min}$. For $R_N\lesssim L_C\ll R_A$ we therefore keep
only the shift term. This requires the input to be smooth at $x=\rho$
on the scale $1/(ML)$. In DVCS, where $\rho=\xi$, a GPD with a
discontinuous derivative at $x=\xi$ makes the shift term alone
divergent, and the complete result must be used.

Through twist four, the Compton tensor is then the twist-two amplitude
plus the shift term,
\begin{align}
\left.\mathcal T_{{\rm DDVCS},A}^{\mu\alpha}(\xi,\xi',t,Q)\right|_{s,\,m\leq1}
\simeq & i\sum_q e_q^2\int\frac{dx}{x-\rho+i0} \nn \\
\times \int_0^{2R_A}dL\,
\mathcal P_A(L,\xi,t) & 
\Big[\Phi_{q/N}^{\mu\alpha}(x,\xi,t; \mu = Q)
+\delta x(L)\,\partial_x \Phi_{q/N}^{\mu\alpha}(x,\xi,t; \mu = Q)\Big].
\label{eq:twist4-compton-final}
\end{align}
The two terms carry different geometric weights: the twist-two term
the integral of $\mathcal P_A$, and the shift its first moment. In the
forward limit, Eq.~\eqref{eq:twist4-P-forward}, the production phase
is absent and the shift is real, evaluated at the mean path $3R_A/4$.
The correction then multiplies the same nuclear form factor as the
twist-two amplitude. For $\xi MR_A\gg1$, Eq.~\eqref{eq:twist4-P-edge}
shows that the front and back of the nucleus contribute equally to the
twist-two weight, with opposite phases, so that it behaves as
$-3A\cos(R_A\sqrt{-t})/(R_A\sqrt{-t})^2$. The shift receives a
contribution only from the front. The correction then cannot be
absorbed into the nuclear form factor, since it is weighted by the path
$4\xi MR_A/\sqrt{-t}$ from the front rather than by the average over
production points. After the real part is taken, however, the front
carries the same factor $\cos(R_A\sqrt{-t})$ as the twist-two weight,
so at leading order in $1/(R_A\sqrt{-t})$ the shift vanishes at the same
diffractive minima. The minima are filled only through corrections of
relative order $1/(R_A\sqrt{-t})$, which the numerical evaluation of
Eq.~\eqref{eq:twist4-P-1d} retains.

\subsection{Resummation of nuclear-enhanced power corrections}
\label{sec:nuclear-resummation}

We now evaluate the term with $m$ field-strength pairs in
Eq.~\eqref{eq:OPE-light-ray-decomposed}, keep the part enhanced by the
nuclear size, and sum over $m$. The steps follow
Sec.~\ref{sec:nuclear-matrix-elements}: we first work at fixed impact
parameter and fixed path, and then sum over production points. At
fixed $m$ the $s$-channel current product is given in
Eqs.~\eqref{eq:OPE-light-ray-decomposed}
and~\eqref{eq:OPE-light-ray-decomposed2}. The chain positions
$a_j=n\cdot v_j$ satisfy $0\leq a_1\leq\cdots\leq a_m\leq n\cdot \zeta$.

We take the matrix element between the same nuclear states as at
twist four. At fixed production position we treat each pair as a
color singlet uncorrelated with the quark bilocal. For $m>1$ we
also neglect connected correlations between different pairs. The
spectator matrix element then factorizes into a product of single-pair
matrix elements. With the helicity-odd expectation value set to zero
as in Eq.~\eqref{eq:nuclear-scalar-restriction}, this gives
\begin{equation}
\langle E_m\rangle_{{\rm med},ij}\simeq
\delta_{ij}\prod_{k=1}^{m}
\frac{1}{N_c}\left\langle\operatorname{tr}_c
\mathcal S(a_k,b_\perp)\right\rangle_{\rm med},
\qquad
\langle O_m\rangle_{{\rm med},ij}\simeq0 .
\label{eq:resum-medium-average}
\end{equation}
The surviving terms in Eq.~\eqref{eq:OPE-light-ray-decomposed2} have the
vector and axial-vector quark projections of
Eq.~\eqref{eq:twist4-quark-ME}, and both acquire the same spectator
factor. When the gluon correlation length is short compared with
the path, Eq.~\eqref{eq:nuclear-S-qhat} gives, for each pair,
\begin{equation}
\frac{i g_s^2}{8(n\cdot q_f+i0)}\,
\frac{1}{N_c}\left\langle\operatorname{tr}_c
\mathcal S(a_j,b_\perp)\right\rangle_{\rm med}
\simeq -\frac{i(\bar n\cdot P)}{4M(n\cdot q_f)}
\int_{a_j}^{\infty}d(n\cdot z)\,\hat q(n\cdot z,b_\perp).
\label{eq:resum-pair-factor}
\end{equation}

For the uniform medium of Eq.~\eqref{eq:twist4-qhat-const}, the
integral in Eq.~\eqref{eq:resum-pair-factor} is the remaining path
ahead of the chain position, as in Eq.~\eqref{eq:nuclear-L},
\begin{equation}
\int_{a_j}^{\infty}d(n\cdot z)\,\hat q(n\cdot z,b_\perp)
=\hat q(b_\perp)\big[n\cdot \zeta_{\rm out}(b_\perp)-a_j\big]\,
\theta\big(n\cdot \zeta_{\rm out}(b_\perp)-a_j\big).
\label{eq:resum-pair-path}
\end{equation}
The term $\hat q\,n\cdot \zeta_{\rm out}$ is the path from the production
point to the downstream surface, and does not depend on the chain
position. The remaining terms depend on $a_j$, which is bounded by the
quark separation. At twist four they give the dispersive and surface
contributions, which are suppressed relative to the shift by
$1/(M|\rho|L)$ in the region $R_N\lesssim L_C\ll R_A$. We keep only the
first term. Using Eqs.~\eqref{eq:twist4-L}
and~\eqref{eq:twist4-shift-term}, every pair then contributes the same
constant factor,
\begin{equation}
-\frac{i(\bar n\cdot P)}{4M(n\cdot q_f)}\,\hat q(b_\perp)\,
n\cdot \zeta_{\rm out}(b_\perp)
=-\frac{i}{2}(\bar n\cdot P)\,\delta x(b_\perp),
\label{eq:resum-pair-shift}
\end{equation}
and the ordered chain integral gives
$\int_0^{n\cdot \zeta}\mathcal D_m v=(n\cdot \zeta)^m/m!$. Combining with the
phase of the quark matrix element, Eq.~\eqref{eq:twist4-quark-ME}, and
the photon phase, using
$\bar n\cdot q_f=(\xi-\rho)(\bar n\cdot P)$, the term with $m$
pairs is
\begin{align}
\left.\mathcal T_{{\rm DDVCS},A}^{\mu\alpha\, {\rm shift}}(\xi,\xi',b_\perp,Q)\right|_{s,\,m}
\simeq{}&\frac{\bar n\cdot P}{2}\sum_q e_q^2\int dx\,
\Phi_{q/A}^{\mu\alpha}(x,\xi,b_\perp; \mu = Q)
\int_0^\infty d(n\cdot \zeta)\,
e^{\frac{i}{2}(\bar n\cdot P)(x-\rho+i0)n\cdot \zeta}
\nn \\
&\times\frac{1}{m!}\left[-\frac{i}{2}(\bar n\cdot P)\,
\delta x(b_\perp)\,n\cdot \zeta\right]^m,
\label{eq:resum-m-pairs}
\end{align}
where the prefactor combines the factor $1/2$ of
Eq.~\eqref{eq:OPE-light-ray-decomposed2} with the normalization of
Eq.~\eqref{eq:twist4-quark-ME}. The integral over $n\cdot \zeta$ gives
\begin{align}
\left.\mathcal T_{{\rm DDVCS},A}^{\mu\alpha\, {\rm shift}}(\xi,\xi',b_\perp,Q)\right|_{s,\,m}
\simeq{}& i\sum_q e_q^2\int dx\,
\frac{\left[\delta x(b_\perp)\right]^m
\Phi_{q/A}^{\mu\alpha}(x,\xi,b_\perp; \mu = Q)}{(x-\rho+i0)^{m+1}}\nn \\
=& i\sum_q e_q^2\int dx\,
\frac{\left[\delta x(b_\perp)\right]^m}{m!}\,
\frac{\partial_x^m \Phi_{q/A}^{\mu\alpha}(x,\xi,b_\perp; \mu = Q)}{x-\rho+i0},
\label{eq:resum-m-derivative}
\end{align}
where the second form follows from $m$ integrations by parts. For
$m=1$ this is the shift term of Eq.~\eqref{eq:twist4-three-terms}.
The term with $m$ pairs is the $m$-th term of the Taylor expansion of
the GPD with step $\delta x(b_\perp)$.

The sum over $m$ is most easily performed before the integral over
$n\cdot \zeta$. The pairs then exponentiate and combine with the phase of
the quark propagator,
\begin{align}
\sum_{m=0}^{\infty}\left.\mathcal T_{{\rm DDVCS},A}^{\mu\alpha\, {\rm shift}}(\xi,\xi',b_\perp,Q)\right|_{s,\,m}
\simeq{}& \frac{\bar n\cdot P}{2}\sum_q e_q^2\int dx\,
\Phi_{q/A}^{\mu\alpha}(x,\xi,b_\perp; \mu = Q) \nn \\
& \times \int_0^\infty d(n\cdot \zeta)\,
e^{\frac{i}{2}(\bar n\cdot P)\left[x-\rho-\delta x(b_\perp)+i0\right]n\cdot \zeta},
\label{eq:resum-full-kernel}
\end{align}
and
\begin{align}
\sum_{m=0}^{\infty}\left.\mathcal T_{{\rm DDVCS},A}^{\mu\alpha\, {\rm shift}}(\xi,\xi',b_\perp,Q)\right|_{s,\,m}
\simeq{}& i\sum_q e_q^2\int dx\,
\frac{\Phi_{q/A}^{\mu\alpha}(x,\xi,b_\perp; \mu = Q)}{x-\rho-\delta x(b_\perp)+i0} \nn \\
=& i\sum_q e_q^2\int dx\,
\frac{\Phi_{q/A}^{\mu\alpha}\big(x+\delta x(b_\perp),\xi,b_\perp; \mu = Q\big)}{x-\rho+i0}.
\label{eq:resum-fixed-path}
\end{align}
The second form follows by shifting the integration variable, with the
GPD understood to vanish outside its support. Rescattering along the
path moves the pole of the quark propagator to $x=\rho+\delta x$;
equivalently, it translates the GPD by $\delta x$ in both the
principal-value and on-shell parts of the amplitude. Since the
integral in Eq.~\eqref{eq:resum-full-kernel} converges for any real
$\delta x$, this holds also where the series in
Eq.~\eqref{eq:resum-m-derivative} does not converge. The derivative
terms omitted in the light-cone expansion of the quark propagators must
remain small at the orders in $m$ that contribute,
$m(n\cdot\partial)/(n\cdot q_f)\ll1$.

We next sum over production points. As at twist four, a nucleon
centered at $(b_\perp,z_N)$ contributes the production phase
$e^{i\Delta_\perp\cdot b_\perp+2i\xi Mz_N}$ and the remaining path
$L(b_\perp,z_N)$, along which the shift is
\begin{equation}
\delta x(L)=\frac{2 \xi' \hat q L}{Q^2}.
\label{eq:resum-deltax}
\end{equation}

Since the fixed-path result, Eq.~\eqref{eq:resum-fixed-path}, depends
on the production point only through $L$, we group together the
nucleons with the same remaining path using the coherent path
distribution of Eq.~\eqref{eq:twist4-P}. The $u$-channel follows from the
crossing $x\to-x$ of Sec.~\ref{sec:OPE-nuclear}, which moves its pole from
$x=-\rho$ to $x=-\rho-\delta x$. Writing the quark structure in terms of
the vector and axial-vector projections of
Eq.~\eqref{eq:vector-axial-projections}, the resummed amplitude is
\begin{equation}
\boxed{
\begin{aligned}
\mathcal T_{{\rm DDVCS},A}^{\mu\alpha}(\xi,\xi',t,Q)
&\simeq i\sum_q e_q^2\int_0^{2R_A}dL\,
\mathcal P_A(L,\xi,t)\int dx \\
&\qquad\times\Big[-g_\perp^{\mu\alpha}\,
\hat C_V^{(0)}\big(x,\rho+\delta x(L),Q\big)\,
\Phi_{V,q/N}(x,\xi,t; \mu = Q) \\
&\qquad\quad+i\epsilon_\perp^{\mu\alpha}\,
\hat C_{\tilde V}^{(0)}\big(x,\rho+\delta x(L),Q\big)\,
\Phi_{\tilde V,q/N}(x,\xi,t; \mu = Q)\Big].
\end{aligned}}
\label{eq:nuclear-resummed-result}
\end{equation}
Here $\Phi_{V,q/N}$ and $\Phi_{\tilde V,q/N}$ are the nucleon
projections, and $\hat C_V^{(0)}$ and $\hat C_{\tilde V}^{(0)}$ are the tree-level
coefficients of Eq.~\eqref{eq:ddvcs-vector-axial-kernels} evaluated at
$\rho+\delta x(L)$. The nuclear amplitude is therefore the tree-level
nucleon amplitude with $\rho$ shifted by the amount accumulated along
each path, summed over paths with the coherent weight $\mathcal P_A$.
Only the $\rho$ in the hard coefficients is shifted; the GPDs keep their
arguments $\xi$ and $t$. Equivalently, shifting the integration variable,
the $s$-channel term contains the GPD translated by $+\delta x(L)$ and the
$u$-channel term the GPD translated by $-\delta x(L)$. Quarks and
antiquarks are therefore both probed at the larger momentum fraction
$\rho+\delta x(L)$, as in the DIS shift of Eq.~\eqref{eq:dis-shift}.
Expanding in $\delta x(L)$, the term of order $m$ is the contribution of
$m$ pairs, Eq.~\eqref{eq:resum-m-derivative}, together with its
$u$-channel counterpart, weighted by the $m$-th moment of
$\mathcal P_A$. In the $s$-channel the first two terms reproduce the
twist-four result, Eq.~\eqref{eq:twist4-compton-final}. The moments are
not needed separately: Eq.~\eqref{eq:nuclear-resummed-result} requires
only $\mathcal P_A$ itself, which is the single integral of
Eq.~\eqref{eq:twist4-P-1d}.

The limits follow from those of $\mathcal P_A$. In the forward limit,
Eq.~\eqref{eq:twist4-P-forward}, all nucleons contribute in phase, and
$\rho$ is shifted by the amount accumulated along each path,
averaged over the distribution of remaining paths. For
$\xi MR_A\gg1$, Eq.~\eqref{eq:twist4-P-edge} leaves only the front and
back of the nucleus. The part of the amplitude from the back is
unchanged, while the part from the front, with weight
$-3A\cos(R_A\sqrt{-t})/[2(R_A\sqrt{-t})^2]$ after the real part is taken, has $\rho$ shifted by
$\delta x(4\xi MR_A/\sqrt{-t})$, the shift along the path from the
front. Unlike its expansion in powers of $\delta x$,
Eq.~\eqref{eq:nuclear-resummed-result} remains finite when the GPD has
a discontinuous derivative at $x=\rho$, as can occur at $x=\xi$ in
DVCS. Near such a point, however, the dispersive and surface
contributions must also be retained. The conditions are those of the
shift term at twist four, together with the light-cone expansion
condition stated below Eq.~\eqref{eq:resum-fixed-path}, but the shift
itself need not be small. The numerical results of
Sec.~\ref{sec:n-Numerics} evaluate Eq.~\eqref{eq:nuclear-resummed-result}
with $\mathcal P_A$ from Eq.~\eqref{eq:twist4-P-1d}.

Repeating the calculation with the advanced boundary condition of
Eq.~\eqref{eq:A-advanced} gives Eq.~\eqref{eq:nuclear-resummed-result}
with $\mathcal P_A$ replaced by its complex conjugate. The two boundary
conditions therefore differ only in the imaginary part of $\mathcal P_A$,
which is odd in $\xi$ and violates time-reversal invariance, and which we
drop as discussed below Eq.~\eqref{eq:twist4-P-1d}. With the real part of
$\mathcal P_A$, both boundary conditions give the same resummed
amplitude.

\subsection{Connection to the resummed power corrections in DIS}
\label{sec:nuclear-dis-resummation}

We now take the forward DIS limit of the resummed amplitude,
Eq.~\eqref{eq:nuclear-resummed-result}, and compare it with the
resummed power corrections to the transverse structure function of
Ref.~\cite{Qiu:2003vd}. In the forward limit, $\xi\to0$, $t\to0$,
$\rho\to x_B$, and $P\cdot q_f\to Q^2/(2x_B)$, so that the shift
along a path $L$ becomes
\begin{equation}
\delta x(L)=\frac{x_B\,\hat q L}{Q^2}.
\label{eq:dis-shift}
\end{equation}
The production phase is absent, and for the uniform sphere the
coherent path distribution reduces to $A$ times the distribution of
remaining paths, Eq.~\eqref{eq:twist4-P-forward},
\begin{equation}
\mathcal P_A(L,\xi = 0,t = 0)=A\,\frac{3}{4R_A}\left(1-\frac{L^2}{4R_A^2}\right),
\qquad 0\leq L\leq2R_A .
\label{eq:dis-path-sphere}
\end{equation}
The calculation of Ref.~\cite{Qiu:2003vd} does not resolve the
geometry of the nucleus. Every struck quark is assigned the same
nuclear length, chosen so that the correction vanishes for $A=1$. In
our notation this corresponds to
\begin{equation}
\mathcal P_A(L,\xi = 0,t = 0)\;\longrightarrow\;
A\,\delta\!\left(L-\frac{3r_0}{4}\left(A^{1/3}-1\right)\right),
\label{eq:dis-path-single}
\end{equation}
where $3r_0A^{1/3}/4=3R_A/4$ is the mean path in the nucleus, and
$3r_0/4$ is the mean path in a sphere of radius $r_0$ with the same
density. This one-nucleon reference is a geometric extrapolation, not
a physical isolated nucleon, which has no other nucleons from which
the struck quark can rescatter.

The hadronic tensor, and with it the transverse structure function,
follows from the imaginary part of the forward amplitude. In
Eq.~\eqref{eq:nuclear-resummed-result} the imaginary part comes from
the delta-function term of the hard factor,
$1/(x-x_B+i0)\to-i\pi\,\delta(x-x_B)$, which evaluates the translated
GPD at $x=x_B$. Writing the leading-twist transverse structure
function of the nucleon as $F_T^{(\mathrm{LT})}$, as in
Ref.~\cite{Qiu:2003vd}, the transverse quark contribution per nucleon
is
\begin{equation}
\frac{F_T^A(x_B,Q^2)}{A}
\simeq\frac1A\int_0^{2R_A}dL\,\mathcal P_A(L,\xi = 0,t = 0)\,
F_T^{(\mathrm{LT})}\!\left(x_B\left[1+\frac{\hat qL}{Q^2}\right],Q^2\right).
\label{eq:dis-structure-function}
\end{equation}
With the single path of Eq.~\eqref{eq:dis-path-single}, this becomes a
single shifted structure function. Denoting the higher-twist scale of
Ref.~\cite{Qiu:2003vd} by $\xi_{\rm HT}^2$, the two results then take
the same form,
\begin{align}
\frac{F_T^A(x_B,Q^2)}{A}
&\simeq F_T^{(\mathrm{LT})}\!\left(
x_B\left[1+\frac{3\hat q r_0}{4Q^2}\left(A^{1/3}-1\right)\right],Q^2\right),
\notag\\
\frac{F_T^A(x_B,Q^2)}{A}\bigg|_{\mbox{\scriptsize Ref.~\cite{Qiu:2003vd}}}
&\simeq F_T^{(\mathrm{LT})}\!\left(
x_B\left[1+\frac{\xi_{\rm HT}^2}{Q^2}\left(A^{1/3}-1\right)\right],Q^2\right).
\label{eq:dis-shifted}
\end{align}

The two agree if the strength assigned to each pair satisfies
$3\hat q r_0/4=\xi_{\rm HT}^2$. We can check this identification using
the same small-$x$ gluon distribution $G_0(\mu)$ in both estimates. The
pair operator in Ref.~\cite{Qiu:2003vd} contains one ordering of the
two field strengths. Its matrix element is estimated there as
$G_0(\mu)/2$, giving
\begin{equation}
\xi_{\rm HT}^2\simeq
\frac{3\pi\alpha_s}{8r_0^2}\,\frac{G_0(\mu)}{2}.
\label{eq:dis-higher-twist-scale}
\end{equation}
Our definition of $\hat q$ in Eq.~\eqref{eq:nuclear-qhat-operator}
integrates over the full relative separation. With $N_c=3$, the
dilute-medium estimate of Eq.~\eqref{eq:nuclear-qhat-dilute} gives
\begin{equation}
\frac{3\hat q r_0}{4}
\simeq\frac{3\pi\alpha_s}{8r_0^2}\,G_0(\mu)
\simeq 2\,\xi_{\rm HT}^2 .
\label{eq:dis-shift-comparison}
\end{equation}
The single path and the one-nucleon subtraction therefore reproduce
the $x_B$, $Q^2$, and $A$ dependence of the result of
Ref.~\cite{Qiu:2003vd}. With the matrix element $G_0(\mu)/2$ of the
ordered pair, the coefficient of Ref.~\cite{Qiu:2003vd} is also
reproduced. Our pair operator instead contains both orderings,
$\mathcal O_{\nu\beta}=\mathcal O^{>}_{\nu\beta}+\mathcal O^{<}_{\nu\beta}$
in the notation below Eq.~\eqref{eq:OPE-composite-pair-b}, and with our
transport estimate the shift is twice as large. Deciding whether this
factor survives in inclusive DIS requires evaluating both operators
with the same final-state cuts. The predictions of
Sec.~\ref{sec:n-Numerics} fix $\hat q_0$ by matching to the shift of
Ref.~\cite{Qiu:2003vd} and are therefore independent of this factor.

\section{Extraction of the proton GPDs}
\label{sec:proton-Numerics}

In this section, we investigate the phenomenological implications of the nuclear modifications discussed above. We first
establish a proton baseline by parameterizing the GPDs
and fitting the helicity-independent and helicity-dependent DVCS cross
sections measured at Hall~A. This will allow us in the next section to examine
how these effects alter the nuclear GPDs and the
helicity-dependent cross section at Jefferson Lab
and EIC kinematics.

In Sec.~\ref{sec:UU-Hel}, we relate the Compton form
factors to the helicity-independent cross section and the
helicity-dependent cross section measured with a polarized lepton
beam. In Sec.~\ref{Sec:ParameterizationProton}, we introduce
the double-distribution parameterization and discuss
how its parameters control the skewness and transverse
structure of the proton GPDs. Sec.~\ref{sec:proton-baseline}
describes the experimental inputs, the choice and allowed
ranges of the fit parameters, and the treatment of
statistical, systematic, and normalization uncertainties.
The resulting proton fit and its comparison with the
data are presented in Sec.~\ref{sec:proton-results}.

\subsection{Helicity-independent and helicity-dependent cross sections}
\label{sec:UU-Hel}

We now relate the Compton form factors to the helicity-independent cross section
and the helicity-dependent cross section for DVCS on an unpolarized proton. Following Ref.~\cite{JeffersonLabHallA:2015dwe}, we refer to the helicity average and the helicity-dependent part of the cross section as the helicity-independent and helicity-dependent cross sections. Here helicity always refers to the electron beam, not to the partons. These
observables provide complementary sensitivity to the real and imaginary
parts of the Compton amplitude. For a fully polarized lepton beam with
helicity $h=\pm1$, we write
\begin{align}
\frac{d\sigma^h}{dx_B\,dQ^2\,d|t|\,d\phi}
&= 
\frac{\alpha_{\rm em}^3 x_B y^2}
{8\pi Q^4\sqrt{1+\gamma^2}}
\Big[
\mathcal B_{UU}(x_B,y,t,Q^2,\phi)
+\mathcal D_{UU}(x_B,y,t,Q^2)
\nn\\
&\quad
+\mathcal I_{UU}(x_B,y,t,Q^2,\phi)
+h\,\mathcal I_{LU}(x_B,y,t,Q^2,\phi)
\Big],
\label{eq:DVCS_helicity_cross_section}
\end{align}
where $\gamma=2x_BM/Q$, and $\mathcal B_{UU}$ and $\mathcal D_{UU}$ denote the reduced
Bethe--Heitler and DVCS squared amplitudes, respectively.
The quantities $\mathcal I_{UU}$ and $\mathcal I_{LU}$ are the
helicity-independent and helicity-dependent interference contributions.
Eq.~\eqref{eq:DVCS_helicity_cross_section} retains the leading-twist
quark contributions at leading order in the hard coefficients. At this
accuracy, the pure BH and DVCS terms are independent of the beam
helicity for an unpolarized target
\cite{Belitsky:2001ns}.

The helicity-independent cross section is the helicity average,
\begin{align}
\frac{d\sigma_{UU}}{dx_B\,dQ^2\,d|t|\,d\phi}
&\equiv
\frac12
\left[
\frac{d\sigma^+}{dx_B\,dQ^2\,d|t|\,d\phi}
+
\frac{d\sigma^-}{dx_B\,dQ^2\,d|t|\,d\phi}
\right]
\nonumber\\
&=
\frac{\alpha_{\rm em}^3 x_B y^2}
{8\pi Q^4\sqrt{1+\gamma^2}}
\Big[
\mathcal B_{UU}(x_B,y,t,Q^2,\phi)
+\mathcal D_{UU}(x_B,y,t,Q^2)
\nn\\
&\quad
+\mathcal I_{UU}(x_B,y,t,Q^2,\phi)
\Big].
\label{eq:DVCS_UU_cross_section}
\end{align}
The BH contribution depends on the proton Dirac and Pauli form factors,
$F_1(t)$ and $F_2(t)$, and contains no GPD dependence. The pure DVCS
contribution is bilinear in the CFFs. Using
$\xi=x_B/(2-x_B)$ at leading power, it takes the form
\begin{align}
\mathcal D_{UU}(x_B,y,t,Q^2)
&=
\frac{2(2-2y+y^2)}{y^2Q^2}\,
\mathcal C_{UU}^{\rm DVCS}(\xi,t,Q),
\label{eq:DVCS_UU_squared}
\\
\mathcal C_{UU}^{\rm DVCS}(\xi,t,Q)
&=
(1-\xi^2)
\left(
|\mathcal H(\xi,t,Q)|^2
+
|\tilde{\mathcal H}(\xi,t,Q)|^2
\right)
\nonumber\\
&\quad
-2\xi^2\operatorname{Re}
\left[
\mathcal H(\xi,t,Q)\,\mathcal E^*(\xi,t,Q)
+
\tilde{\mathcal H}(\xi,t,Q)\,\tilde{\mathcal E}^{\,*}(\xi,t,Q)
\right]
\nonumber\\
&\quad
-\left(\xi^2+\frac{t}{4M^2}\right)|\mathcal E(\xi,t,Q)|^2
-\xi^2\frac{t}{4M^2}|\tilde{\mathcal E}(\xi,t,Q)|^2.
\label{eq:CFF_DVCS_UU}
\end{align}

The interference contribution is linear in the CFFs. Its leading
$\cos\phi$ and $\sin\phi$ harmonics probe the real and imaginary parts
of the same combination,
\begin{align}
\mathcal C_{UU}^{\mathcal I}(\xi,t,Q)
&=
F_1(t)\,\mathcal H(\xi,t,Q)
+\xi\left[F_1(t)+F_2(t)\right]\tilde{\mathcal H}(\xi,t,Q)
\nonumber\\
&\quad
-\frac{t}{4M^2}F_2(t)\,\mathcal E(\xi,t,Q).
\label{eq:CFF_interference_UU}
\end{align}
Displaying these leading harmonics, we write
\begin{align}
\mathcal I_{UU}(x_B,y,t,Q^2,\phi)
&\simeq
k_{UU}(x_B,y,t,Q^2,\phi)\,
\cos\phi\,
\operatorname{Re}\left[\mathcal C_{UU}^{\mathcal I} (\xi,t,Q)\right],
\label{eq:interference_UU_harmonic}
\\
\mathcal I_{LU}(x_B,y,t,Q^2,\phi)
&\simeq
k_{LU}(x_B,y,t,Q^2,\phi)\,
\sin\phi\,
\operatorname{Im}\left[\mathcal C_{UU}^{\mathcal I}(\xi,t,Q) \right].
\label{eq:interference_LU_harmonic}
\end{align}
The factors $k_{UU}$ and $k_{LU}$ contain the leptonic kinematics,
the beam-charge dependence, and the BH lepton propagators
\cite{Belitsky:2001ns}, with an overall sign relative to the corresponding factors there because our CFFs differ from theirs by a sign. They are independent of the CFFs and their
$\phi$ dependence accounts for the propagator factors multiplying
the Fourier harmonics. Kinematically suppressed interference terms
and higher-twist harmonics are not shown  in
Eqs.~\eqref{eq:interference_UU_harmonic}
and~\eqref{eq:interference_LU_harmonic}.

The helicity-dependent cross section is defined as
\begin{align}
\frac{d\Delta \sigma}{dx_B\,dQ^2\,d|t|\,d\phi}
& \equiv
\frac12
\left[
\frac{d\sigma^+}{dx_B\,dQ^2\,d|t|\,d\phi}
-
\frac{d\sigma^-}{dx_B\,dQ^2\,d|t|\,d\phi}
\right] \nn \\
&=
\frac{\alpha_{\rm em}^3 x_B y^2}
{8\pi Q^4\sqrt{1+\gamma^2}}\, \mathcal I_{LU}(x_B,y,t,Q^2,\phi).
\label{eq:DVCS_helicity_difference}
\end{align}
Thus the helicity-dependent cross section isolates the imaginary part
of the interference combination, while the helicity-independent interference
probes its real part. 
At leading order, the imaginary parts of the CFFs sample the GPDs
at $x=\pm\xi$, whereas their real parts involve principal-value
integrals over $x$.

\subsection{Parameterization of the proton GPDs}
\label{Sec:ParameterizationProton}

We parameterize the proton GPDs using double distributions
(DDs), following the general construction employed in the
Goloskokov--Kroll (GK) model~\cite{Goloskokov:2007nt}.
At the input scale $\mu_0$, we write
\begin{align}
F_{q/P}(x,\xi,t;\mu = \mu_0)
&=
\int d\alpha\,d\beta\,
\Theta(1-|\alpha|-|\beta|)\, \delta(x-\beta-\xi\alpha)\,
D_{q/P}^{F}(\alpha,\beta,t).
\label{eq:GPD_Radon}
\end{align}
The DD support and Radon transform generate polynomiality conditions of the GPDs. We omit a possible
$D$-term contribution throughout this analysis.

For each partonic component, the DD is factorized as
\begin{align}
D_{q/P}^{F}(\alpha,\beta,t)
&=
w(\alpha,\beta,n_F)\,
f_{q/P}^{F}(\beta;\mu = \mu_0)\,
e^{t\, b_T^2\left(\beta\right)/4},
\label{eq:DD_factorized}
\\
b_T^2\left(\beta\right)
&=
4\left(b_F-\alpha'_F\ln|\beta| \right),
\label{eq:DD_t_profile}
\end{align}
where $f_{q/P}^{F}$ is the forward input and
\begin{align}
w(\alpha,\beta,n_F)
&=
\frac{\Gamma(2n_F+2)}
     {2^{2n_F+1}\Gamma(n_F+1)^2}
\frac{\big[(1-|\beta|)^2-\alpha^2\big]^{n_F}}
     {(1-|\beta|)^{2n_F+1}}
\label{eq:Radyushkin_profile}
\end{align}
is the Radyushkin profile. The parameters $n_F$, $\alpha'_F$,
and $b_F$ may depend on the type of GPD and partonic
flavor, and we suppress these indices  where unnecessary.

The forward limit of the GPDs is obtained by setting $t = 0$ and $\xi = 0$. In this limit, the Radon transform of the GPDs reduces to
\begin{align}
F_{q/P}(x,\xi = 0,t = 0;\mu = \mu_0)
&=
f_{q/P}^{F}(x;\mu = \mu_0) \int d\alpha\,
\Theta(1-|\alpha|-|x|)\,
w(\alpha,x,n_F).
\label{eq:GPD_forward_limit}
\end{align}
For $n_F>-1$, the integral in $\alpha$ reduces to unity such that the forward limit is enforced.  Increasing $n_F$ concentrates the profile near $\alpha=0$. Since the skewness dependence of the GPDs is generated via the delta function of $x=\beta+\xi\alpha$, as $n_F$ increases, the Radon transform is dominated by contributions near $\alpha = 0$. Thus, for large $n_F$ the GPD effectively has $x = \beta$ and the skewness-dependence of the GPD enters weakly. Smaller values of $n_F$ give greater weight to larger
$|\alpha|$, allowing stronger skewness effects.
For negative $n_F$, the profile is enhanced near
the boundaries $|\alpha|=1-|\beta|$. The forward inputs for
the quark $H$ and $\tilde H$ GPDs are
\begin{align}
f_{q/P}^{H}(\beta;\mu = \mu_0)
&=f_{q/P}(\beta;\mu = \mu_0),
\label{eq:H_forward}
\\
f_{q/P}^{\tilde H}(\beta;\mu = \mu_0)
&=\Delta f_{q/P}(\beta;\mu = \mu_0),
\qquad \beta>0.
\label{eq:Htilde_forward}
\end{align}
The negative-$\beta$ region is supplied by the
corresponding anti-quark inputs with the appropriate
vector and axial-vector sign conventions. The forward limits of $E$ and $\tilde E$ are not constrained by inclusive data.
We therefore take $E$ and $\tilde E$ from the GK model, as described in
Sec.~\ref{sec:proton-baseline}.

The parameters $\alpha'_F$ and $b_F$ determine the $t$ dependence.
To illustrate their roles, we set $\xi=0$ and Fourier
transform with respect to the transverse momentum
transfer $\bm{\Delta}_\perp$, where
$t=-\bm{\Delta}_\perp^2$. This yields
\begin{align}
F_{q/P}(x,\xi = 0,\bm{b}_\perp;\mu = \mu_0)
&=
\int\frac{d^2\bm{\Delta}_\perp}{(2\pi)^2}\,
e^{-i\bm{\Delta}_\perp\cdot\bm{b}_\perp}
F_{q/P}(x,\xi = 0,t = -\bm{\Delta}_\perp^2;\mu = \mu_0)
\nonumber\\
&=
\frac{1}{\pi b_T^2(x)}f_{q/P}^{F}(x;\mu = \mu_0)
\exp\!\left[-\frac{b_\perp^2}{b_T^2(x)}\right],
\label{eq:GPD_impact_parameter}
\end{align}
where $\bm{b}_\perp$ denotes the transverse position relative to the transverse center of momentum of the proton. We see from this expression that increasing $b_F$ broadens the transverse profile by
the same amount in mean-square width at every $x$.
On the other hand, a positive $\alpha'_F$ produces a
transverse width that grows toward smaller $|x|$,
correlating the longitudinal momentum fraction with
the transverse spatial distribution.

\subsection{Methodology of the proton fit}
\label{sec:proton-baseline}

We establish the proton baseline by fitting the Hall~A
DVCS measurements of Ref.~\cite{Defurne:2017paw}.
These provide the helicity-independent cross section and the
helicity-dependent cross section.
The sample contains 448 helicity-independent and 358 helicity-dependent
measurements, giving $N_{\rm pts}=806$. The Hall~A measurements cover $x_B\simeq0.36$,
$Q^2=1.50$, $1.75$, and $2.00~\mathrm{GeV}^2$, and
$0.18\leq|t|\leq0.36~\mathrm{GeV}^2$, at beam energies
of $3.355$, $4.455$, and $5.550~\mathrm{GeV}$.

\begin{figure}[t]
\centering
\includegraphics[width=0.95\textwidth]{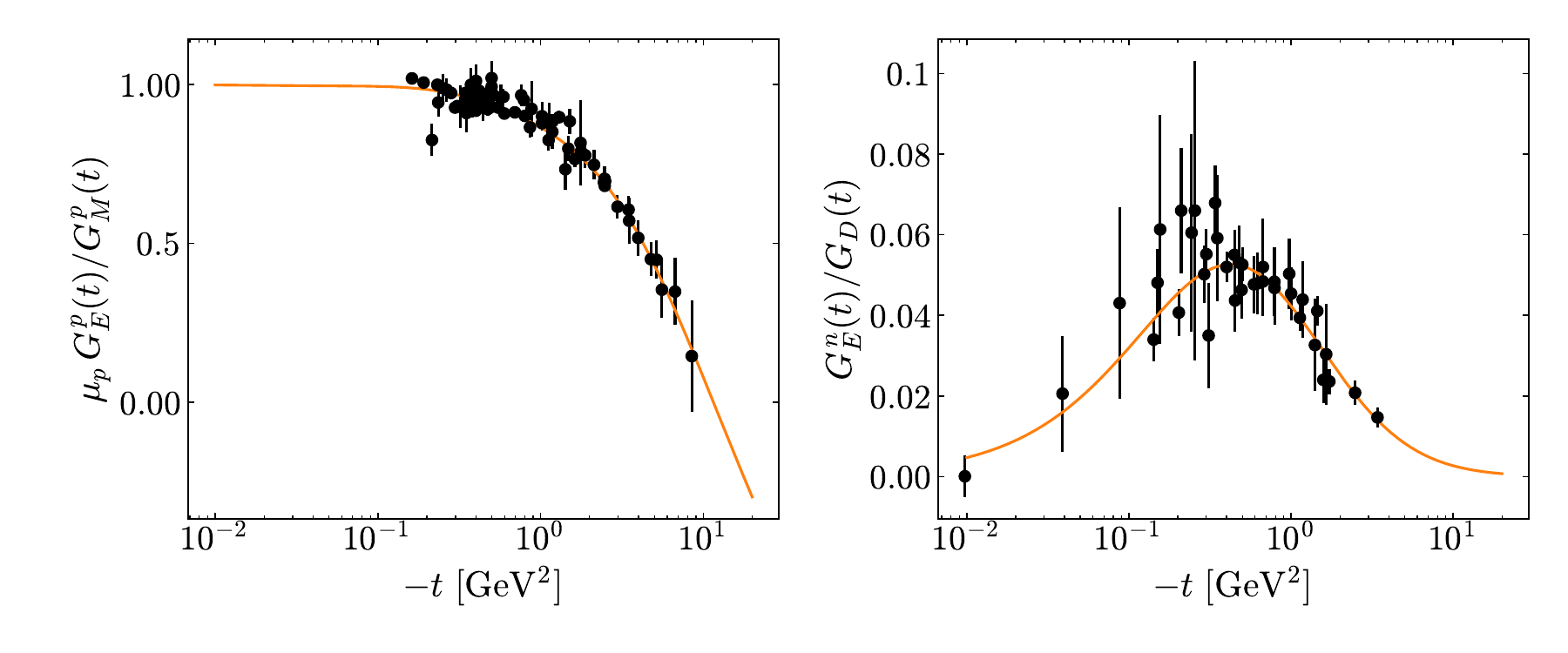}
\caption{Electromagnetic form factors evaluated using the
parameterization of Ref.~\cite{Ye:2017gyb}, compared with
experimental data included in that analysis. Left: recoil
proton polarization ratio $\mu_p G_E^p/G_M^p$. Right: neutron
electric form factor $G_E^n$ normalized by the dipole form
factor $G_D$.}
\label{fig:ff_validation}
\end{figure}

We use the unpolarized and polarized JAM
inputs~\cite{Cocuzza:2025qvf} at
$\mu_0=1.27~\mathrm{GeV}$, with all PDF parameters held
fixed. The theoretical cross sections include the
Bethe--Heitler contribution, the DVCS contribution,
and their interference, using the expressions in
Sec.~\ref{sec:UU-Hel}. The electromagnetic form factors
entering the Bethe--Heitler amplitude are taken from
Ref.~\cite{Ye:2017gyb} and are also held fixed. The proton Dirac and Pauli form factors are obtained from
the Sachs electric and magnetic form factors through
\begin{align}
F_1(t)&=\frac{G_E(t)+\tau G_M(t)}{1+\tau},
& F_2(t)&=\frac{G_M(t)-G_E(t)}{1+\tau},
& \tau&=-\frac{t}{4M^2}.
\label{eq:Sachs_to_Dirac_Pauli}
\end{align}
Fig.~\ref{fig:ff_validation} compares our implementation of this parameterization with the experimental data used in that analysis. The left panel shows
the recoil proton polarization ratio $\mu_p G_E^p/G_M^p$, where $\mu_p$ is the proton magnetic moment,
while the right panel shows the neutron electric form factor
normalized by
\begin{align}
G_D(t)&=\left(1-\frac{t}{0.71~\mathrm{GeV}^2}\right)^{-2}.
\label{eq:dipole_form_factor}
\end{align}
These measurements were included in the determination of
the form-factor parameterization. Their comparison with
our calculation checks the implementation of this input.

The largest contributions to the interference combination of
Eq.~\eqref{eq:CFF_interference_UU} come from $\mathcal H$ and
$\tilde{\mathcal H}$, and we fit the parameters of $H$ and $\tilde H$.
The Hall~A data cannot separate $E$ and
$\tilde E$ from $H$, and the forward limits of $E$ and $\tilde E$ are not
constrained by inclusive data. We therefore do not fit $E$ and
$\tilde E$, and fix them to the GK model in the form tabulated in
Ref.~\cite{Kroll:2012sm}. The valence contributions to $E$ are
normalized to the flavor anomalous magnetic moments, $\kappa_u=2\kappa_p+\kappa_n=1.67$ and
$\kappa_d=\kappa_p+2\kappa_n=-2.03$, where $\kappa_p$ and $\kappa_n$ are the anomalous magnetic moments of the proton and neutron, so that the Pauli form factor at $t=0$ is reproduced.
We set the sea contribution to $E$ to zero and fix the gluon
contribution by the second-moment sum rule of Ref.~\cite{Kroll:2012sm}.
For $\tilde E$, we include the $u$ and $d$ contributions constructed
from DDs and the pion-pole contribution of Ref.~\cite{Kroll:2012sm}.
The pion pole is supported in $|x|\leq\xi$ and is not of the form of
Eq.~\eqref{eq:GPD_Radon}. Its contribution to $\tilde{\mathcal E}$ is
real, and we add it analytically at each kinematic point. All four
CFFs enter the calculation with the full kinematic coefficients
specified in Sec.~\ref{sec:UU-Hel}.

We fit two common valence-profile parameters,
\begin{align}
\alpha'_{F,q_v}&=\alpha'_{\rm val},
& n_{F,q_v}&=n_{\rm val},
\label{eq:free_GPD_parameters}
\end{align}
while we follow the GK model to set $b_{F,q_v}=0$. Here $F\in\{H,\tilde H\}$ and $q\in\{u,d\}$.
The shared slope and exponent assume the same nonforward
profile for the two valence flavors in the polarized and
unpolarized sectors. For the sea and gluon
components of $H$ and $\tilde H$, we fix
\begin{align}
\alpha'_{F,j}&=0.15~\mathrm{GeV}^{-2},
& b_{F,j}&=2.58~\mathrm{GeV}^{-2},
& n_{F,j}&=2,
\label{eq:fixed_sea_gluon_profiles}
\end{align}
where $j\in\{\mathrm{sea},g\}$. These choices are motivated
by Ref.~\cite{Goloskokov:2007nt}, retaining the constant
term of its sea/gluon residue slope and adopting the
same profiles for the polarized sector. In total, we
have two fit parameters associated with the behavior
of the GPDs entering the fit.

We now turn to the allowed ranges of these parameters.
For $b_F=0$, Eq.~\eqref{eq:GPD_impact_parameter} gives
the root-mean-square transverse width at zero skewness,
\begin{align}
b_T(x)&=2\sqrt{-\alpha'_F\ln|x|}.
\label{eq:valence_transverse_size}
\end{align}
Since $\ln|x|<0$ for $0<|x|<1$, a real transverse
width requires $\alpha'_F\geq0$. Increasing $\alpha'_F$
then broadens the transverse distribution at fixed $x$.

To illustrate the size associated with these slopes,
we consider the imaginary part of the DVCS amplitude.
At leading order, this contribution samples the GPDs
at $x=\pm\xi$. The Hall~A measurements at $x_B\simeq0.36$ therefore
probe the crossover points at $|x|\simeq0.22$. For $\alpha'_F=2$--$4~\mathrm{GeV}^{-2}$, this corresponds
to $b_T\simeq0.69$--$0.97~\mathrm{fm}$. Thus, the upper
end allows a transverse width of approximately
$1~\mathrm{fm}$ at the momentum fraction selected by
the imaginary amplitude. Guided by this size estimate,
we choose
\begin{align}
0\leq\alpha'_{\rm val}\leq4~\mathrm{GeV}^{-2}.
\label{eq:alpha_parameter_bounds}
\end{align}
This estimate uses the zero-skewness distribution to
interpret the profile parameters at the relevant
momentum fraction and  does not assign a transverse
density interpretation to the GPD at nonzero skewness.
The upper limit is, therefore, a numerical choice
motivated by a hadronic size scale.

To determine the range of $n_{\rm val}$, we first study
the Radon transform. At $x=\pm\xi$, the integration line
passes through $(\alpha,\beta)=(\pm1,0)$. Since the PDFs
can diverge at $\beta=0$, the convergence of the integral
depends on both the small-$\beta$ behavior of the forward
input and the profile exponent $n_F$. For $x > 0$ and $\xi > 0$, we have
\begin{align}
F_{q/P} & (x,x,t;\mu = \mu_0) \nn \\
& =\int d\alpha\,d\beta\,
\Theta(1-|\alpha|-|\beta|)\,
\delta(x-\beta-x\alpha) w(\alpha,\beta,n_F)\,
f_{q/P}^{F}(\beta;\mu = \mu_0)\,
e^{t b_T^2(\beta)/4}
\nonumber\\
&=\frac{1}{x}\int d\beta\,
\Theta\!\left(1-\left|1-\frac{\beta}{x}\right|-|\beta|\right)\, w\!\left(1-\frac{\beta}{x},\beta,n_F\right)
f_{q/P}^{F}(\beta;\mu = \mu_0)\,
e^{t b_T^2(\beta)/4}.
\label{eq:crossover_radon_integral}
\end{align}
Expanding the integrand in the limit $\beta\rightarrow0^+$,
the integrand scales like $\beta^{a+n_F-\alpha't}$, where
$a$ describes the small-$\beta$ behavior of the PDF.
For the JAM valence PDFs $\Delta f_{d_v/P}$ is the most divergent, with a value of $a$ of $-0.4412$. Requiring the integral to converge for all $t\leq0$, with $\alpha'\geq0$,
implies $n_F>-1-a$. Thus, we require $n_{\rm val}>-0.5588$. This condition also satisfies the profile-normalization
requirement $n_F>-1$. Convergence imposes no upper bound
on $n_{\rm val}$.

We now turn to the treatment of experimental uncertainties.
The measurements contain statistical uncertainties,
point-to-point systematic uncertainties, and an overall
normalization uncertainty. We combine the first two
contributions in quadrature,
\begin{align}
\sigma_i^2
&=\sigma_{i,\mathrm{stat}}^2
+\delta_{\mathrm{sys}}^2 D_i^2,
& \delta_{\mathrm{sys}}&=0.032,
\label{eq:fit_diagonal_variance}
\end{align}
where $D_i$ denotes the measured value of the $i$-th data point, either the helicity-independent or the helicity-dependent cross section.
The point-to-point systematic uncertainties are taken
to be uncorrelated, and $\sigma_i$ is evaluated from
the data and held fixed throughout the fit.

The normalization uncertainty instead produces a
correlated change in the measurements at a given
beam energy. To account for this contribution, we
introduce two normalization factors for each energy:
$\mathcal N_e$, common to the helicity-independent and helicity-dependent
cross sections, and $\mathcal N_e^{\rm hel}$, which acts only
on the helicity-dependent cross section. Denoting the theoretical
helicity-independent and helicity-dependent cross sections by
\begin{align}
U_i(\theta)
&=\frac{1}{2}\left(
\frac{d\sigma_i^+}{d\mathcal{PS}}
+\frac{d\sigma_i^-}{d\mathcal{PS}}\right),
\nonumber\\
V_i(\theta)
&=\frac{1}{2}\left(
\frac{d\sigma_i^+}{d\mathcal{PS}}
-\frac{d\sigma_i^-}{d\mathcal{PS}}\right),
\label{eq:fit_observables}
\end{align}
with $d\mathcal{PS}=dx_B\,dQ^2\,d|t|\,d\phi$ and
$\theta=(\alpha'_{\rm val},n_{\rm val})$, the predictions
entering the fit are
\begin{align}
U_i^{\mathrm{fit}}
&=\frac{U_i(\theta)}{\mathcal N_e},
& V_i^{\mathrm{fit}}
&=\frac{V_i(\theta)}{\mathcal N_e\mathcal N_e^{\rm hel}}.
\label{eq:normalized_predictions}
\end{align}
Thus, $\mathcal N_e$ changes both cross sections
by the same relative amount, while $\mathcal N_e^{\rm hel}$
allows an additional change in the helicity-dependent cross section. Here, $e\in\{3,4,5\}$ labels the $3.355$ GeV, $4.455$ GeV, and $5.550$ GeV beam configurations.

We constrain these factors to remain near unity
through Gaussian penalties. The common normalization
has a relative uncertainty of $2.3\%$. We assign the
remaining uncertainty of the helicity-dependent cross section independently, so
that its total normalization uncertainty
is $3.0\%$ to first order:
\begin{align}
\delta_{\mathcal N}&=0.023,
& \delta_{\mathcal N^{\rm hel}}
&=\sqrt{0.030^2-\delta_{\mathcal N}^2}
\simeq0.0193.
\label{eq:normalization_factors}
\end{align}
Each of the three beam energies has its own pair
$(\mathcal N_e,\mathcal N_e^{\rm hel})$, giving six normalization
parameters. We assume that these pairs are independent
between energies. This prescription specifies the
correlations adopted in our analysis; correlations
among the point-to-point uncertainties are neglected.

Combining the cross-section residuals and normalization
penalties, we minimize
\begin{align}
\chi^2&=\chi^2_{\mathrm{data}}+\chi^2_{\mathrm{norm}},
\label{eq:proton_fit_chi2}
\\
\chi^2_{\mathrm{data}}
&=\sum_e\Bigg\{
\sum_{i\in U_e}
\left[\frac{D_i-U_i(\theta)/\mathcal N_e}{\sigma_i}\right]^2 +
\sum_{i\in V_e}
\left[\frac{D_i-V_i(\theta)/(\mathcal N_e\mathcal N_e^{\rm hel})}
{\sigma_i}\right]^2\Bigg\},
\label{eq:proton_fit_chi2_data}
\\
\chi^2_{\mathrm{norm}}
&=\sum_e\left[
\frac{(\mathcal N_e-1)^2}{\delta_{\mathcal N}^2}
+\frac{(\mathcal N_e^{\rm hel}-1)^2}{\delta_{\mathcal N^{\rm hel}}^2}
\right],
\label{eq:proton_fit_chi2_norm}
\end{align}
where $U_e$ and $V_e$ denote the helicity-independent and
helicity-dependent datasets at beam energy $e$.
The first contribution measures the agreement with
the data after normalization, while the second
penalizes departures from the quoted experimental
normalizations. The normalization uncertainties
therefore enter through $\chi^2_{\mathrm{norm}}$
and are not included in $\sigma_i$.

\subsection{Results for the proton baseline}
\label{sec:proton-results}

We now examine the proton baseline obtained with the fitting
procedure described in Sec.~\ref{sec:proton-baseline}.

The fit gives
\begin{align}
\alpha'_{\rm val}&=0.886\pm0.047~\mathrm{GeV}^{-2},
& n_{\rm val}&=-0.386\pm0.022,
\label{eq:proton_fit_parameters}
\end{align}
\begin{align}
    \mathcal{N}_3 = 1.067,
    \qquad
    \mathcal{N}_4 = 1.064,
    \qquad
    \mathcal{N}_5 = 1.136, \nn 
    \\
    \mathcal{N}_3^{\rm hel} = 1.102,
    \qquad
    \mathcal{N}_4^{\rm hel} = 1.182,
    \qquad
    \mathcal{N}_5^{\rm hel} = 1.226.
    \label{eq:Norm}
\end{align}
For the $N_{\rm pts}=806$ measurements, the cross-section
residuals contribute
$\chi^2_{\rm data}/N_{\rm pts}\simeq3.00$.
Including the penalties for shifts in the experimental
normalizations increases the total to $\chi^2/N_{\rm pts} \simeq3.38$. The fitted normalization factors are given in
Eq.~\eqref{eq:Norm}. The common
factors $\mathcal N_3$ and $\mathcal N_4$ depart from unity by about
$2.9$ standard deviations, and $\mathcal N_5$ by $5.9$. The
additional factors $\mathcal N_e^{\rm hel}$ increase
with beam energy and depart substantially from their
nominal value. Since the helicity-dependent prediction enters
as $V/(\mathcal N_e\mathcal N_e^{\rm hel})$, these factors reduce
its magnitude relative to the unscaled calculation.

\begin{figure}[t]
\centering
\includegraphics[width=\linewidth]{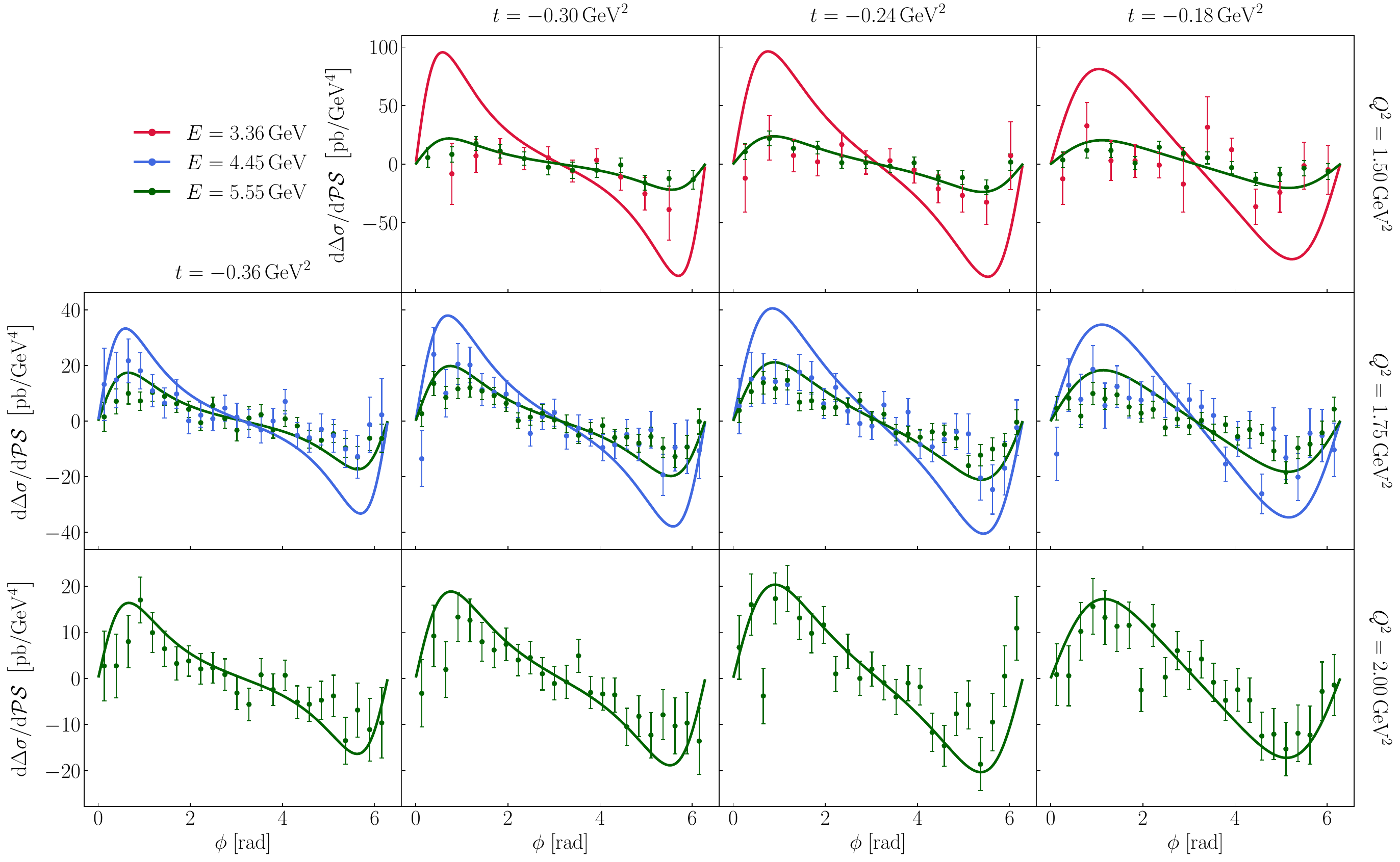}
\caption{Helicity-dependent proton cross section
$V$
as a function of the azimuthal angle $\phi$ for the Hall~A
kinematics of Ref.~\cite{Defurne:2017paw}. Curves show the
fit with $E$ and $\tilde E$ fixed to the GK model
(Sec.~\ref{sec:proton-baseline}), divided by the fitted normalization
factors $\mathcal N_e\mathcal N_e^{\rm hel}$, and points show the experimental
data. Rows correspond to $Q^2=1.50$, $1.75$, and
$2.00~\mathrm{GeV}^2$, and columns to the indicated
values of $t$. Red, blue, and green denote beam energies
$E=3.355$, $4.455$, and $5.550~\mathrm{GeV}$, respectively. The experimental data are at $x_B = 0.36$.}
\label{fig:hallA_Hel}
\end{figure}

The normalization penalties contribute approximately
$\chi^2_{\rm norm}\simeq306$, of which approximately
$255$ comes from the additional factors $\mathcal N_e^{\rm hel}$.
The fit therefore exhibits substantial tension with
the quoted normalization uncertainties of the helicity-dependent cross section.
Moreover, $\chi^2_{\rm data}/N_{\rm pts}\simeq3.00$
shows that discrepancies remain after these shifts
are allowed. Fitted separately, the two observables prefer
substantially different values of $\operatorname{Im}\mathcal H$: at
$t=-0.24~\mathrm{GeV}^2$ the helicity-dependent data favor a value
roughly a factor of three smaller than the helicity-independent data.
In the simultaneous fit this appears as the overshoot of the
helicity-dependent cross section at the two lower beam energies in
Fig.~\ref{fig:hallA_Hel}. Kinematic power corrections, which grow with $-t/Q^2$ and were found to raise
the helicity-independent cross section at the larger values of $-t$ in the
Hall~A kinematics~\cite{Braun:2012hq,Braun:2014sta}, may contribute to this
tension, but the fit does not distinguish them
from limitations of the restricted GPD parameterization
or the assumed uncertainty correlations. The omission of the $D$ term may also affect the
simultaneous description of the two observables.
At the accuracy considered here, it contributes
to the real part of the Compton amplitude and
therefore modifies $U$, while leaving $V$ unchanged
at fixed values of the remaining GPD parameters.
Its inclusion could consequently alter the balance
between the two datasets in the simultaneous fit.
As our purpose is to establish a proton baseline
for the nuclear calculation, we leave a detailed
investigation of these effects to future work.

\begin{figure}[t]
\centering
\includegraphics[width=\linewidth]{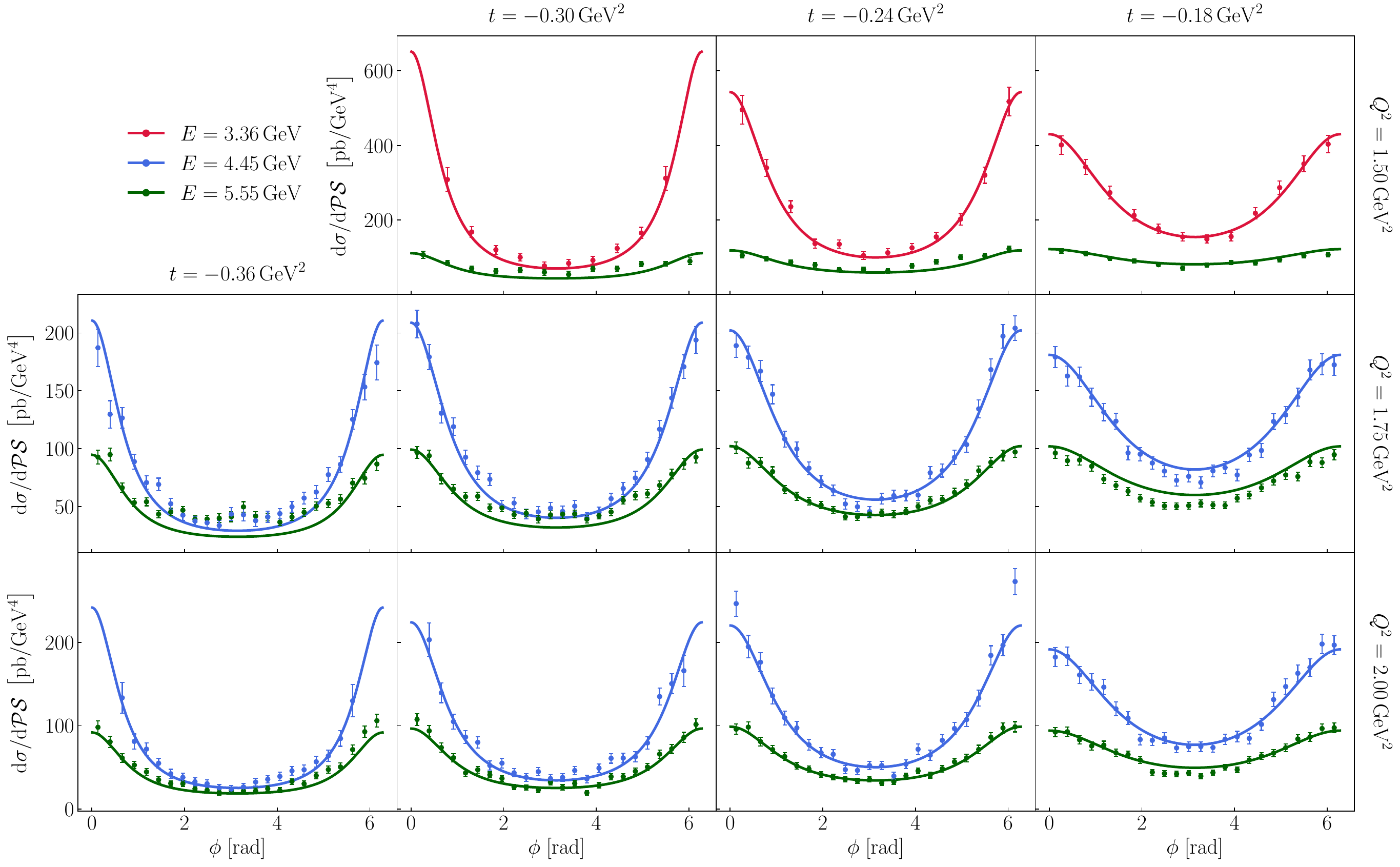}
\caption{Helicity-independent proton cross section $U$ as a function
of the azimuthal angle $\phi$ for the Hall~A kinematics of
Ref.~\cite{Defurne:2017paw}. Curves show the fit with $E$ and
$\tilde E$ fixed to the GK model (Sec.~\ref{sec:proton-baseline}),
divided by the fitted normalization factor $\mathcal N_e$, and points
show the experimental data.
Rows correspond to $Q^2=1.50$, $1.75$, and
$2.00~\mathrm{GeV}^2$, and columns to the indicated
values of $t$. Red, blue, and green denote beam energies
$E=3.355$, $4.455$, and $5.550~\mathrm{GeV}$, respectively. The experimental data are at $x_B = 0.36$.}
\label{fig:hallA_xsec}
\end{figure}

\begin{figure}[t]
\centering
\includegraphics[width=\textwidth]{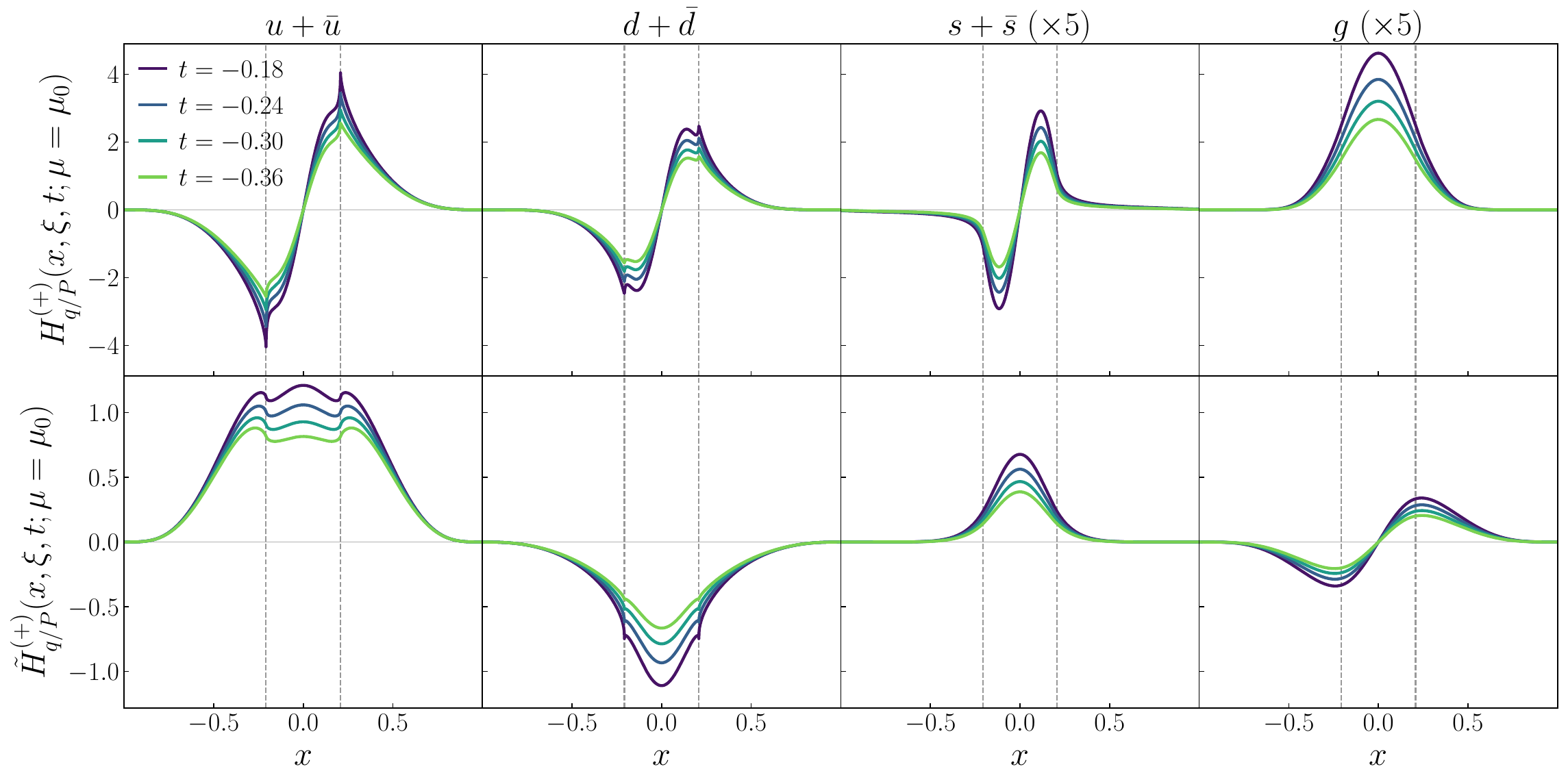}
\caption{Proton GPD channels at $\mu=\mu_0$ and
$\xi=0.21$. The upper and lower rows show $H$ and
$\tilde H$, respectively. Columns show the
$u+\bar u$, $d+\bar d$, $s+\bar s$, and gluon channels.
The strange and gluon curves are multiplied by five.
The curves correspond to $t=-0.18$, $-0.24$, $-0.30$,
and $-0.36~\mathrm{GeV}^2$, as indicated in the legend. The quark curves show the combinations of
Eq.~\eqref{eq:Cplus_GPDs}.}
\label{fig:gpd_shapes}
\end{figure}

Figures~\ref{fig:hallA_xsec} and \ref{fig:hallA_Hel}
compare the helicity-independent and helicity-dependent cross sections
with the measurements. The rows correspond to the
three values of $Q^2$, while the columns show the
available momentum-transfer bins. The helicity-independent cross sections contribute $\chi^2\simeq1277$ for
448 points, and the helicity-dependent cross
sections contribute $\chi^2\simeq1141$ for 358 points. Fig.~\ref{fig:gpd_shapes} illustrates the proton GPDs
at $\mu_0$ and $\xi\simeq0.21$ for the fitted parameters of
Eq.~\eqref{eq:proton_fit_parameters}. For the quarks, we show the combinations that enter the
Compton form factors at leading order~\cite{Diehl:2003ny},
\begin{align}
H^{(+)}_{q/P}(x,\xi,t;\mu = \mu_0)&=H_{q/P}(x,\xi,t;\mu = \mu_0)-H_{q/P}(-x,\xi,t;\mu = \mu_0),
\nonumber\\
\tilde H^{(+)}_{q/P}(x,\xi,t;\mu = \mu_0)&=\tilde H_{q/P}(x,\xi,t;\mu = \mu_0)+\tilde H_{q/P}(-x,\xi,t;\mu = \mu_0),
\label{eq:Cplus_GPDs}
\end{align}
whose forward limits for $x>0$ are $f_{q/P}(x;\mu = \mu_0)+f_{\bar q/P}(x;\mu = \mu_0)$ and
$\Delta f_{q/P}(x;\mu = \mu_0)+\Delta f_{\bar q/P}(x;\mu = \mu_0)$. The upper and lower
rows show the $H$ and $\tilde H$ channels, respectively,
for the momentum transfers indicated in the legend.
The different flavor magnitudes and signs arise from
the unpolarized and polarized forward inputs. Although
the valence components share the same profile parameters,
their different longitudinal distributions give different
GPD shapes after the Radon transform. With $b_{F,q_v}=0$,
the common input slope is
\begin{align}
b_T^2(\beta)=-4\alpha'_{\rm val}\ln|\beta|, 
\label{eq:fitted_valence_t_profile}
\end{align}
which produces stronger suppression with $|t|$ at smaller
$|\beta|$. The sea and gluon channels instead retain the
fixed profiles specified in Sec.~\ref{sec:proton-baseline}.

\section{Predictions for nuclear DVCS}
\label{sec:n-Numerics}

Finally, we combine the results of the preceding sections into
predictions for coherent DVCS on nuclei, $e+A\rightarrow e+A+\gamma$,
at JLab and the future EIC. 
We proceed as follows. In Sec.~\ref{sec:nuclear-parameterization}, we construct
the nuclear GPDs from the proton and neutron inputs,
replace the uniform sphere approximation by realistic nuclear densities
with $\hat q$ following the local density, and determine the
kinematic region in which the dispersive and surface contributions
can be neglected. In Sec.~\ref{sec:nuclear-gpd-results},
we examine the nuclear GPDs along $x=\xi$, where the imaginary part
of the Compton form factor samples them at leading order. Finally,
Sec.~\ref{sec:nuclear-predictions} presents predictions
for the nuclear helicity-dependent cross section.

\subsection{Treatment of the nuclear GPDs}
\label{sec:nuclear-parameterization}

We consider the coherent process
\begin{align}
e+A\rightarrow e+A+\gamma,
\end{align}
in which the nucleus remains intact, and evaluate the resummed amplitude of
Eq.~\eqref{eq:nuclear-resummed-result} numerically. The analytic results of
Sec.~\ref{sec:nGPDs} use the uniform sphere of Eq.~\eqref{eq:twist2-density},
which makes the path geometry transparent. For predictions we replace it with
realistic nuclear densities and let $\hat q$ depend on the local density.

The sum over struck nucleons in Eq.~\eqref{eq:twist2-struck-sum} runs over the
$Z$ protons and $N$ neutrons. We take both to be distributed according to the nucleon density $\rho_A$, normalized to $A$, neglecting more detailed nuclear structure effects such as binding, Fermi motion, and neutron skin effects in the distribution. We also retain only the one-body term of Eq.~\eqref{eq:nuclear-body-expansion}. For $x_B\lesssim0.23$ the Ioffe length exceeds the internucleon spacing, so the phase permits the higher-body terms discussed in Sec.~\ref{sec:nuclear-states}. Their size is set by nuclear matrix elements that we do not model. The combination $A\,\Phi_{q/N}^{\mu\alpha}$
in Eq.~\eqref{eq:nuclear-resummed-result} then stands for
$Z\,\Phi_{q/P}^{\mu\alpha}+N\,\Phi_{q/n}^{\mu\alpha}$, with the neutron
distributions obtained from the proton ones by isospin symmetry,
\begin{align}
\Phi_{u/n}^{\mu\alpha}(x,\xi,t;\mu = Q)
&=\Phi_{d/P}^{\mu\alpha}(x,\xi,t;\mu = Q),
\\
\Phi_{d/n}^{\mu\alpha}(x,\xi,t;\mu = Q)
&=\Phi_{u/P}^{\mu\alpha}(x,\xi,t;\mu = Q),
\label{eq:neutron_isospin}
\end{align}
and the strange-quark and gluon distributions taken to be the same in both
nucleons.

The nuclear GPD requires the density of nucleon centers, $\rho_A$, whereas
elastic electron scattering measures the charge density, in which each nucleon
center is smeared by the charge distribution of the nucleon. Since the nucleon GPD already contains the finite size of the nucleon, using the charge density would count it twice. Following Ref.~\cite{Broniowski:2007nz}, we choose $\rho_A$ such that, folded with the charge distribution of the nucleon, it reproduces the measured charge density; see also Ref.~\cite{Wu:2025sgt}. Neglecting spin-orbit contributions and taking the neutron density proportional to the proton density, the nuclear
charge form factor is
\begin{equation}
F_{1,A}(t)=F_A(t)\left[Z\,G_E^p(t)+N\,G_E^n(t)\right],
\qquad F_{1,A}(0)=Z,
\label{eq:bh-charge-ff}
\end{equation}
where $F_A(t)$ is the Fourier transform of $\rho_A/A$ and the nucleon electric
form factors are those of Ref.~\cite{Ye:2017gyb}, as in the proton analysis.
The same form factor enters the Bethe--Heitler amplitude. We take $\rho_A$ to
have the two-parameter Fermi form,
\begin{equation}
\rho_A(b_\perp,z)=\frac{\rho_{\rm F}}{1+\exp\!\left[\left(\sqrt{b_\perp^2+z^2}-c\right)/a\right]},
\qquad
\rho_{\rm F}=\frac{3A}{4\pi c^3\left(1+\pi^2a^2/c^2\right)},
\label{eq:rhoA}
\end{equation}
and obtain $c$ and $a$ from the Fermi fits to the measured charge densities,
$\rho_{\rm ch}\propto\{1+\exp[(r-c_{\rm ch})/a_{\rm ch}]\}^{-1}$, by removing the
contribution of the nucleon size to the mean square radius and to the surface
width. Both sets of parameters are listed in
Table~\ref{tab:fermi}.

\begin{table}[t]
  \centering
  \begin{tabular}{lccccc}
    \hline
    & $c_{\rm ch}$ [fm] & $a_{\rm ch}$ [fm] & $\langle r^2\rangle_{\rm ch}^{1/2}$ [fm]
    & $c$ [fm] & $a$ [fm] \\
    \hline
    ${}^{107}$Ag & 5.301 & 0.523 & 4.544 & 5.336 & 0.466 \\
    ${}^{197}$Au & 6.38  & 0.535 & 5.327 & 6.408 & 0.482 \\
    ${}^{208}$Pb & 6.62  & 0.546 & 5.515 & 6.647 & 0.494 \\
    \hline
  \end{tabular}
  \caption{Two-parameter Fermi charge densities and the corresponding point
  densities. The Au and Pb parameters are from Ref.~\cite{DeVries:1987atn}.
  For ${}^{208}$Pb we use the fit tabulated for ${}^{207}$Pb, whose root mean
  square radius differs by 0.2\%. The Ag parameters are from
  Ref.~\cite{Borrel:2024ylg}.
  }
  \label{tab:fermi}
\end{table}

We now take the transport coefficient to be proportional to the nucleon density
\begin{equation}
\hat q(b_\perp,z)=\frac{\hat q_0}{\rho_0}\,\rho_A(b_\perp,z),
\label{eq:qhat-local}
\end{equation}
where $\rho_0$ is the density of a uniform sphere of radius $R_A=r_0A^{1/3}$,
$r_0=1.2$~fm, which holds exactly $A$ nucleons. We fix $\hat q_0$ by matching the
mean forward shift in this sphere, with the path inside the struck nucleon removed,
$x_B\,\hat q_0\,\tfrac34(R_A-r_0)/Q^2$ from Eq.~\eqref{eq:dis-shift}, to the shift
$x_B\,\xi_{\rm HT}^2(A^{1/3}-1)/Q^2$ of Ref.~\cite{Qiu:2003vd}, with $\xi_{\rm HT}^2=0.12~{\rm GeV}^2$, which gives
\begin{equation}
\hat q_0=\frac{4\,\xi_{\rm HT}^2}{3\,r_0}=0.133~{\rm GeV}^2/{\rm fm}.
\label{eq:qhat0-matching}
\end{equation}
The integral of the transport coefficient along the remaining path
in Eq.~\eqref{eq:resum-pair-factor} is then $\hat q_0L$, with
\begin{equation}
L(b_\perp,z_N)=\frac{1}{\rho_0}\int_{z_N}^\infty dz\,\rho_A(b_\perp,z),
\label{eq:thickness-length}
\end{equation}
which for the uniform sphere is the geometric remaining path of
Eq.~\eqref{eq:twist4-production-path}. From each path we subtract $3r_0/4$,
the mean path within a sphere of radius $r_0$ at the same density, so that,
as in Ref.~\cite{Qiu:2003vd}, the shift vanishes for $A=1$. For ${}^{208}$Pb
with the density of Table~\ref{tab:fermi}, the mean subtracted path then lies
within about $3\%$ of the matched value $\tfrac34(R_A-r_0)$. With this definition, the shift of Eq.~\eqref{eq:resum-deltax} and the coherent
path distribution of Eq.~\eqref{eq:twist4-P} keep their form and  only the meaning
of $L$ changes. We now note that since the translated nucleon
Compton form factor varies slowly with $L$ while $\mathcal P_A$ oscillates, we
compute it on a grid in $L$ and integrate its interpolation against
$\mathcal P_A$ directly at each $(\xi,t)$.

The resummed amplitude keeps only the part of each gluon pair that grows with
the path $L$ of the struck quark, and drops the dispersive and surface terms,
which are instead set by the Ioffe length $1/(M\xi)$. We therefore show
predictions only where $1/(M\xi L)<1/2$, taking for $L$ the mean path in a sphere,
$3R_A/4$ with $R_A=r_0A^{1/3}$. For ${}^{107}$Ag, ${}^{197}$Au, and ${}^{208}$Pb
this requires $x_B\gtrsim0.20$, $0.16$, and $0.16$, using Eq.~\eqref{eq:nuclear-xi-xB}. Light nuclei are excluded:
for ${}^4$He the condition would require $x_B\gtrsim0.55$, beyond the existing
coherent measurements~\cite{CLAS:2017udk}. The same condition fixes the most
forward accessible point. A short Ioffe length means a large longitudinal
momentum transfer, and $R_A\sqrt{-t_{\min}}=2\xi MR_A>16/3$, beyond the first
zero of the nuclear form factor at $R_A\sqrt{-t}\simeq4.49$. Our predictions
therefore never include the first coherent peak and lie past the first
diffractive minimum. Describing the peak, and light nuclei, requires the
dispersive and surface terms, which we leave for future work. Reference~\cite{Qiu:2003vd} applies this class of contributions for $x\ll1/(2r_0M)\simeq0.1$. The predictions below apply it at larger $x_B$ and are conditional on the length enhancement persisting there.

\subsection{Forms of the nuclear GPDs}
\label{sec:nuclear-gpd-results}

In the impulse approximation of Sec.~\ref{sec:nuclear-parameterization},
the zeros of the nuclear form factor fix the diffractive minima of the
coherent DVCS amplitude. We examine how rescattering changes this pattern
by following the $u$-quark GPD along the crossover line $x=\xi$.
This line enters the imaginary part of the Compton form factor through
the leading-order $s$-channel pole. The helicity-dependent cross section considered
in Sec.~\ref{sec:nuclear-predictions} probes the imaginary part of the
full, charge-weighted amplitude.

At a fixed production point, rescattering translates the momentum fraction
entering the nucleon GPD by $\delta x(L)$, where $L$ is the effective path
length of Eq.~\eqref{eq:thickness-length}. Summing over production points in
Eq.~\eqref{eq:nuclear-resummed-result} gives the effective distribution
entering the $s$-channel amplitude,
\begin{align}
H_{q/A}(x,\xi,t;\mu = Q)
=&\int_0^\infty dL\,\mathcal P_A(L,\xi,t)
\bigg[
\frac{Z}{A}\,H_{q/P}\big(x+\delta x(L),\xi,t;\mu = Q\big)
\nonumber\\
&\hspace{42mm}+
\frac{N}{A}\,H_{q/n}\big(x+\delta x(L),\xi,t;\mu = Q\big)
\bigg],
\label{eq:nuclear-gpd-translated}
\end{align}
with the neutron GPD obtained by isospin symmetry,
Eq.~\eqref{eq:neutron_isospin}. To compare nuclei on a per-nucleon basis,
we normalize the $u$-quark distribution to the proton GPD at the same
kinematics,
\begin{equation}
R_u^A(\xi,t;Q)
=\frac{H_{u/A}(\xi,\xi,t;\mu = Q)}{A\,H_{u/P}(\xi,\xi,t;\mu = Q)}.
\label{eq:nuclear_gpd_ratio}
\end{equation}

The origin of the diffractive structure is simplest to see with the shift
turned off. In a spherical nucleus, the nucleon GPDs factor out of the path integral, leaving
$\int dL\,\mathcal P_A(L,\xi,t)=A F_A(t)$. Thus
\[
\left.R_u^A(\xi,t;Q)\right|_{\delta x=0}
=F_A(t)\left[\frac{Z}{A}+\frac{N}{A}
\frac{H_{d/P}(\xi,\xi,t;\mu = Q)}{H_{u/P}(\xi,\xi,t;\mu = Q)}\right].
\]
At a zero of $F_A(t)$, contributions from different production points
cancel. Once the shift is included, each path samples the nucleon GPD at
a different $x=\xi+\delta x(L)$. This changes the relative weights of
the contributions, so their sum can remain finite at the original zero.

\begin{figure}[t]
\centering
\includegraphics[width=\textwidth]{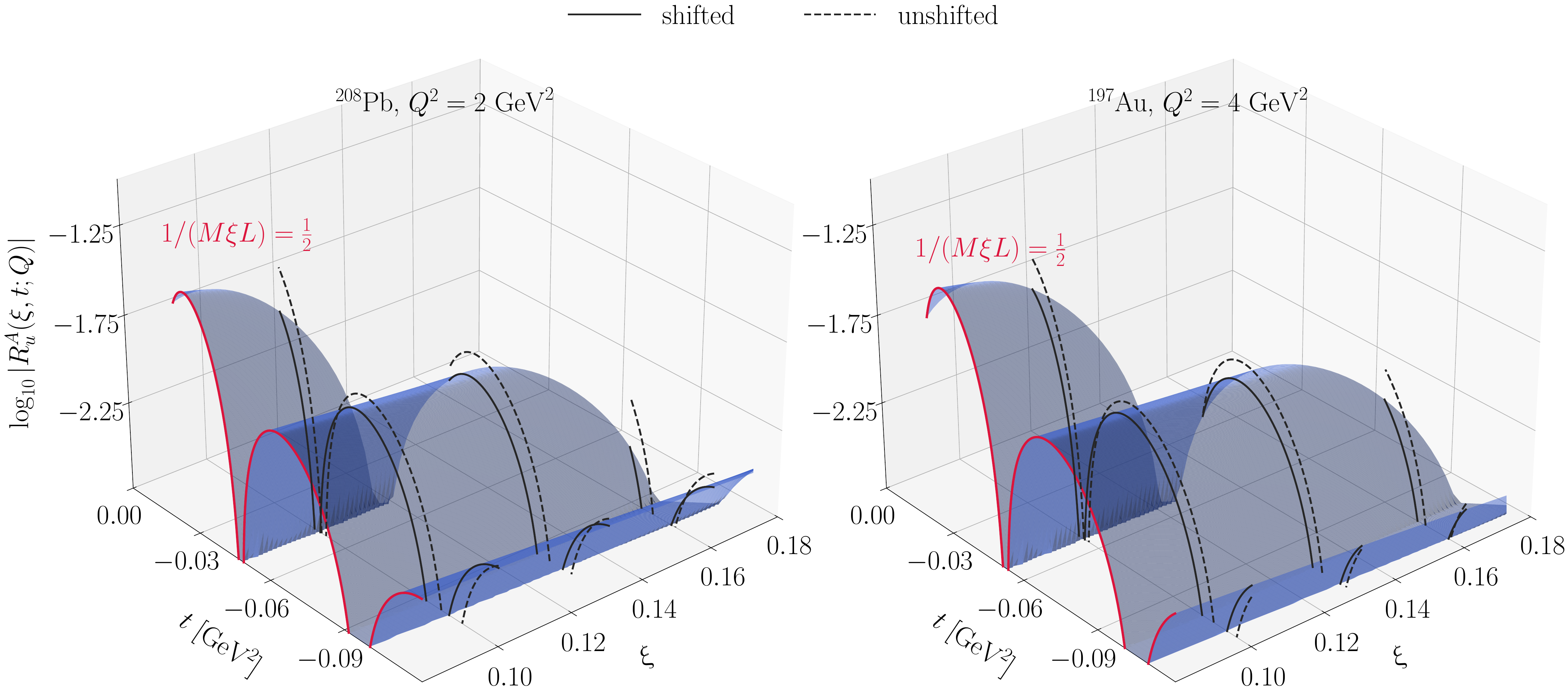}
\caption{Per-nucleon $u$-quark GPD ratio at $x=\xi$,
Eq.~\eqref{eq:nuclear_gpd_ratio}, plotted as $\log_{10}|R_u^A|$
for ${}^{208}$Pb at $Q^2=2~\mathrm{GeV}^2$ (left) and ${}^{197}$Au
at $Q^2=4~\mathrm{GeV}^2$ (right). The surfaces show the resummed
result in the physical region $t\leq t_{\min}(\xi)\simeq-(2\xi M)^2$.
Solid and dashed curves show the results with and without the shift,
respectively, at fixed $\xi=0.10$, $0.13$, and $0.16$. At each
form-factor zero the unshifted ratio vanishes, so the dashed curve
falls below the logarithmic plotting range. The red curve marks
$1/(M\xi L)=1/2$ with $L=3R_A/4$, the lower limit in $\xi$ adopted for the
shift approximation in Sec.~\ref{sec:nuclear-parameterization}.}
\label{fig:nuclear_gpd_ratio}
\end{figure}

Fig.~\ref{fig:nuclear_gpd_ratio} shows this effect for \({}^{208}\)Pb
at $Q^2=2~\mathrm{GeV}^2$ and \({}^{197}\)Au at $Q^2=4~\mathrm{GeV}^2$.
Over the range shown, $0.08\leq\xi\leq0.18$, the longitudinal momentum
transfer alone places $|t_{\min}|$ beyond the first zero of $F_A(t)$.
The visible lobes therefore lie outside the forward coherent peak.
Within the lobe near $t=-0.07~\mathrm{GeV}^2$, the translation samples a
smaller nucleon GPD. For $0.08\leq\xi\leq0.12$, it reduces $|R_u^A|$
by $17$--$25\%$ for Pb and $14$--$21\%$ for Au relative to the unshifted
result. At the neighboring form-factor zero, the unshifted ratio vanishes,
so we express the residual signal as a fraction of the neighboring lobe
height. At $-t\simeq0.10~\mathrm{GeV}^2$ for Pb this fraction is
$10$--$16\%$. At $-t\simeq0.11~\mathrm{GeV}^2$ for Au it is $7$--$12\%$.

A nuclear $D$-term can also produce a signal at a form-factor zero in
coherent DVCS~\cite{Guo:2026lzw}. Its concentration near the nuclear
surface gives it a different $t$ dependence from $F_A(t)$. At leading
order the $D$-term contributes to the real part of $\mathcal H_A$ and
vanishes on the crossover line. Rescattering changes the GPD sampled at
the pole and also enters the principal-value integral. The signal at the
form-factor zeros in Fig.~\ref{fig:nuclear_gpd_ratio}, whose nuclear GPD contains no $D$-term, arises
entirely from rescattering. Filling of the minima alone therefore cannot separate the two effects. Beam-helicity and
beam-charge measurements in the neighborhood of a minimum offer
complementary sensitivity to the imaginary and real parts of
$\mathcal H_A$. Varying $Q^2$ at fixed $\xi$ and $t$ provides a further
test, since the leading rescattering shift falls as $1/Q^2$, whereas
the leading-twist $D$-term evolves logarithmically.

\subsection{Experimental Predictions}
\label{sec:nuclear-predictions}

The helicity-dependent cross section in coherent DVCS probes the imaginary part of
the nuclear Compton form factor. For an unpolarized nuclear target, we define the helicity-dependent cross section as in Eq.~\eqref{eq:DVCS_helicity_difference}. At the accuracy of Sec.~\ref{sec:UU-Hel}, this cross section arises from
interference between the Bethe--Heitler and DVCS amplitudes. For a spin-zero
target it is proportional to $F_{1,A}(t)\,\mathrm{Im}\,\mathcal H_A$.
The spin-zero expression applies directly to \({}^{208}\)Pb. We also use it
for \({}^{197}\)Au, neglecting the higher multipoles of its spin-$3/2$
ground state. At fixed kinematics the charge form factor and the leptonic
prefactor are common to the shifted and unshifted calculations. Their
cancellation gives
\[
\frac{d\Delta\sigma_{A}^{\rm shifted}}
     {d\Delta\sigma_{A}^{\rm unshifted}}
=
\frac{\mathrm{Im}\,\mathcal H_A^{\rm shifted}}
     {\mathrm{Im}\,\mathcal H_A^{\rm unshifted}}.
\]

We evaluate the helicity-dependent cross section at $t=-0.07~\mathrm{GeV}^2$, near the
maximum of the lobe between the second and third form-factor zeros for both
Pb and Au. This choice matters for the ratio. As discussed in
Sec.~\ref{sec:nuclear-gpd-results}, rescattering changes the cancellation
among production points and can displace a zero of
$\mathrm{Im}\,\mathcal H_A$. Close to the unshifted zero, even a small
displacement can give a large ratio or reverse its sign. Inside the lobe,
the ratio measures the change in magnitude of the helicity-dependent cross section.
We fix $\phi=90^\circ$ in the Trento convention and vary $x_B$ from $0.16$
to $0.24$, within the range identified in
Sec.~\ref{sec:nuclear-parameterization} for these nuclei.

For Jefferson Lab we consider a $10.6$~GeV electron beam on Pb at
$Q^2=2~\mathrm{GeV}^2$, giving $0.42\leq y\leq0.63$. This setting
illustrates the size of the correction at low $Q^2$. Identifying the
coherent final state by tagging the recoil would require detecting a Pb
nucleus with kinetic energy $|t|/(2M_A)\simeq0.2$~MeV, below current
recoil-detection thresholds. At the EIC, a veto on nuclear breakup in the
far-forward detectors can be used to select coherent events. For Au we use
the $5\times41$~GeV beam setting at $Q^2=4~\mathrm{GeV}^2$
($0.020\leq y\leq0.031$) and the $9\times100$~GeV early-science setting
at $Q^2=10~\mathrm{GeV}^2$ ($0.012\leq y\leq0.017$)
\cite{AbdulKhalek:2021gbh,ePIC:2026sgq}.

\begin{figure}[t]
\centering
\includegraphics[width=\linewidth]{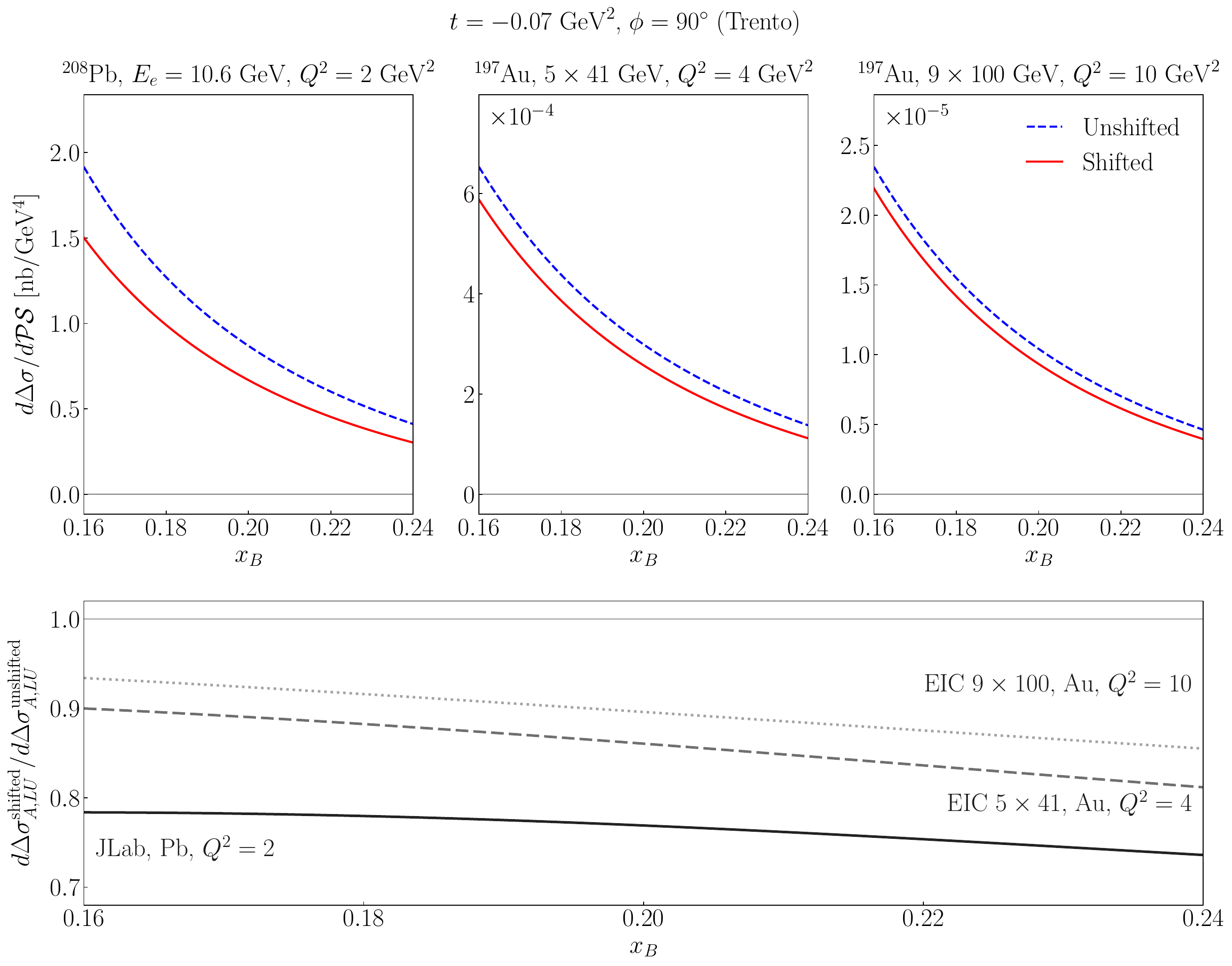}
\caption{Helicity-dependent cross section for coherent DVCS as a function of $x_B$
at $t=-0.07~\mathrm{GeV}^2$ and $\phi=90^\circ$.
The upper panels show the helicity-dependent nuclear cross section with
(solid) and without (dashed) the resummed shift. From left to right, the
settings are \({}^{208}\)Pb at Jefferson Lab ($E_e=10.6$~GeV,
$Q^2=2~\mathrm{GeV}^2$) and \({}^{197}\)Au at the EIC
($5\times41$~GeV, $Q^2=4~\mathrm{GeV}^2$, and $9\times100$~GeV,
$Q^2=10~\mathrm{GeV}^2$). The lower panel shows the shifted result
divided by the unshifted result for each setting.}
\label{fig:nuclear_helicity_predictions}
\end{figure}

Fig.~\ref{fig:nuclear_helicity_predictions} shows a suppression at this momentum
transfer throughout the $x_B$ range studied. As $x_B$ increases from
$0.16$ to $0.24$, the reduction for Pb grows from about $22\%$ to $26\%$.
For Au it grows from $10\%$ to $19\%$ at $Q^2=4~\mathrm{GeV}^2$ and from
$7\%$ to $15\%$ at $Q^2=10~\mathrm{GeV}^2$. The comparison at fixed
nucleus shows the smaller relative effect at higher $Q^2$, consistent
with the $1/Q^2$ dependence of the shift at fixed $x_B$ in
Eq.~\eqref{eq:resum-deltax}. The absolute helicity-dependent cross sections in the
upper panels are also smaller at the EIC, where the low inelasticity
suppresses the helicity-dependent interference.

\section{Conclusions}
\label{sec:conclusions}

Coherent DVCS offers a way to study where partons are distributed in a
nucleus and how an energetic quark interacts with nuclear matter between
the two photon vertices. We have connected these two questions at the level
of the off-forward Compton amplitude. The same gluon field-strength
correlation that governs transverse momentum broadening in cold nuclear
matter enters the leading nuclear-length-enhanced correction to DVCS.
The momentum transfer supplies information specific to an exclusive
measurement because it controls the interference between quarks produced at
different positions and hence between paths through different amounts
of nuclear matter.

We began with DDVCS on a free nucleon. The two photon virtualities
allow the position of the hard propagator pole to vary independently
of the skewness. We used this freedom to trace both the forward DIS
limit and the DVCS limit to the same current correlator. In position
space, approaching the propagator pole gives the intermediate quark a
long formation length. Even at the pole, the Fourier phase of the
light-ray correlator retains a finite Ioffe length, and the nucleon
matrix element weights the separations available in the exclusive
final state. This distinction matters in a nucleus, where spectator
nucleons can supply gluon fields over distances considerably larger
than a nucleon radius.

For a nuclear target we constructed the light-cone operator expansion
with successive gluon interactions along the intermediate quark line.
Keeping their longitudinal ordering and the momentum transfer allowed
us to identify which terms acquire a power of the remaining nuclear
length. At twist four, one color-singlet pair of field strengths gives
three contributions to the $s$-channel amplitude. A first derivative
of the nucleon GPD is weighted by the remaining path, a second
derivative describes dispersion over the separation of the currents,
and a surface term records where the medium ends. Their sum cancels
the apparent higher-order propagator poles. In the local,
independent-scattering approximation, the symmetric transverse
correlator fixes the strength of the length-enhanced term through
the jet transport coefficient $\hat q$. The expansion also identifies
an antisymmetric correlator whose matrix element could be investigated
with polarized nuclear targets.

For independent gluon pairs we resummed the leading length enhancement
at each order. At a fixed production point the result translates the
momentum fraction entering the nucleon GPD by
$\delta x(L)=2 \xi' \hat q L/Q^2$ for a uniform medium. In forward
DIS the shift reduces to $x_B\hat q L/Q^2$. Using a single effective
path with the one-nucleon subtraction recovers the $x_B$, $Q^2$, and
$A$ dependence of the inclusive result of Ref.~\cite{Qiu:2003vd}.
A comparison of its absolute normalization requires evaluating the
ordered gluon correlators with the same final-state cuts. For DVCS,
the resummed amplitude retains the coherent distribution of paths
$\mathcal P_A(L,\xi,t)$. At a zero of the nuclear form factor, the
unshifted contributions from different production points cancel.
Rescattering changes the momentum fraction sampled along each path,
so a finite contribution can survive at the original zero. This is
how the spatial distribution of rescattering enters the diffractive
structure of the amplitude.

We evaluated this effect using a double-distribution parameterization
of the proton GPDs constrained by helicity-independent and helicity-dependent
Jefferson Lab Hall~A cross sections. The fit retains tension with both the helicity-independent and the helicity-dependent data, and requires sizable normalization factors for the helicity-dependent data. For nuclei
we combined proton and neutron GPDs with point densities inferred from
elastic charge distributions and took $\hat q$ to follow the local
density. We evaluated the shift along each path before summing over
production points. Requiring $1/(M\xi L)\lesssim 1/2$, with
$L=3R_A/4$ the mean path in a sphere, selects kinematics where the
length-enhanced term is expected to dominate. For Pb and Au this places
the predictions beyond the first diffractive minimum.

The crossover GPD retains a finite value at the unshifted form-factor
zeros. Inside a lobe, the observable consequence is a suppression of the helicity-dependent cross section. At $t=-0.07~\mathrm{GeV}^2$ and
$\phi=90^\circ$, rescattering reduces the coherent helicity-dependent cross section for \({}^{208}\)Pb by about $22$--$26\%$ at
$Q^2=2~\mathrm{GeV}^2$ over $0.16\leq x_B\leq0.24$. For
\({}^{197}\)Au in the spin-zero approximation, the reduction is
$10$--$19\%$ at $Q^2=4~\mathrm{GeV}^2$ and $7$--$15\%$ at
$Q^2=10~\mathrm{GeV}^2$. These results suggest a measurement at the
Electron--Ion Collider. One could resolve a diffractive lobe in $t$ and repeat
the scan at a second $Q^2$ on the same nucleus and at the same $x_B$.
The lobe interior tests the size of the correction to
$\mathrm{Im}\,\mathcal H_A$, while the neighborhood of a minimum
tests its geometric weight. At Jefferson Lab, tagging the
approximately $0.2$~MeV Pb recoil in our example is a practical
limitation. At the EIC, far-forward detection of nuclear breakup offers
a complementary means of selecting coherent events.

The finite-path calculation sets the next theoretical priorities.
Including the dispersive and surface terms in the phenomenology is
necessary to reach the forward coherent peak and to address lighter
nuclei at lower $x_B$. There the Ioffe length can be comparable to the
nuclear path, and the cancellations present at twist four must be
preserved in extending the resummation. Quantitative extraction of
$\hat q$ will also require propagating uncertainties from the proton
GPDs and testing the independent-spectator approximation with correlated
nuclear matrix elements. A nuclear $D$-term provides a particularly
important comparison because it can also contribute at a form-factor
zero~\cite{Guo:2026lzw}. At leading order it enters the real part of the Compton form
factor, whereas rescattering also changes the imaginary part. Access
to both parts of the amplitude would help distinguish the two
mechanisms. DDVCS offers a further test by varying the location of the
hard pole at fixed skewness.

The connection to transport in cold nuclear matter gives this program applications beyond
electron--ion scattering. A direct comparison would combine the
geometric information in coherent DVCS with transverse momentum
broadening in semi-inclusive DIS and in Drell--Yan production in
proton--nucleus collisions~\cite{Ru:2019qvz,Ru:2023ars}. After matching
the initial- and final-state operator orderings, one could test whether
the same spatial profile of cold nuclear matter accounts for both the
diffractive pattern and the accumulated broadening. Extending the
off-forward calculation to exclusive vector-meson production would
also permit comparisons with coherent photoproduction in
ultraperipheral ion collisions, once the gluon channel and the longer
coherence lengths relevant at small $x$ are included
\cite{Mantysaari:2017dwh,Mantysaari:2022sux,Mantysaari:2023xcu}.
For hadronic nucleus--nucleus collisions, an independently constrained
cold-matter contribution would improve the baseline for identifying
broadening generated in the hot medium. The broader opportunity is to
use exclusive electron scattering to determine where transport takes
place in a cold nucleus, and to test that spatial information with the
partons that traverse it in nuclear collisions.

\section*{Acknowledgments}
The authors thank Ian Cloët for useful discussions.  The work of J.T. and I.V. is supported by the US Department of Energy through the Los Alamos National Laboratory. Los Alamos National Laboratory is operated by Triad National Security, LLC, for the National Nuclear Security Administration of the U.S. Department of Energy (Contract No. 89233218CNA000001). The research performed by W.K., J.T., and I.V. is further funded by LANL’s Laboratory Directed Research and Development (LDRD) program. W.K. is also supported by National Natural Science Foundation of China (NSFC) under Grant No.~12575140 and No.~12647103. S.~B. acknowledges support from the U.S. National Science Foundation under Grant No.~PHY-2609761. The work of J.T. was also supported by the U.S. Department of Energy, Office of
Science, Office of Nuclear Physics (NP) and Office of Advanced
Scientific Computing Research (ASCR), through the Scientific
Discovery through Advanced Computing (SciDAC) Program's ASCR--NP
partnership and the FASTMath Institute under
Contract No.~DE-AC02-06CH11357. The authors acknowledge the use of Claude Fable 5.2 (Anthropic) for writing assistance. We take responsibility for all results.
\appendix
\section{Kinematics}
\label{App:Kin}

\subsection{The Symmetric Frame}

We take $\Delta=P_f-P_i=q_i-q_f$ and $t=\Delta^2$. For massless
leptons the external momenta satisfy
\begin{equation}
 P_i^2=P_f^2=M^2,\qquad \ell_i^2=\ell_f^2=0,\qquad
 q_i^2=-Q^2,\qquad q_f^2=Q'^2 .
\end{equation}
The DVCS limit is $Q'^2=0$. We use the light-cone component order
$(\bar n\cdot v,n\cdot v,v_x,v_y)$ of Sec.~\ref{sec:Vacuum}.
In the symmetric frame the transverse momenta of the initial and final
protons are $-\bm\Delta_\perp/2$ and $+\bm\Delta_\perp/2$, respectively,
with
\begin{equation}
 \bm\Delta_\perp=|\bm\Delta_\perp|(\cos\varphi_\Delta,\sin\varphi_\Delta),
 \qquad
 \Delta_\perp^2=-(1-\xi^2)t-4M^2\xi^2 .
 \label{eq:DeltaAzimuth}
\end{equation}
Here $\varphi_\Delta$ is the coordinate azimuth of the momentum transfer.
We use $\phi$ below for the physical azimuth defined by the outgoing photon.

Equation~\eqref{eq:pq} gives the photon momenta to the accuracy used in
the hard amplitude. With the longitudinal boost chosen so that
$\bar n\cdot P=Q/(2\xi')$, one has $\bar n\cdot q_i=-Q$. The exact
incoming virtuality then fixes $n\cdot q_i=Q-\Delta_\perp^2/(4Q)$,
and momentum conservation fixes $n\cdot q_f=n\cdot q_i-n\cdot\Delta$.
Replacing both small corrections by zero gives the common component
$n\cdot q_i=n\cdot q_f=Q$ displayed in Eq.~\eqref{eq:pq}.

Choosing the transverse $x$ axis along the incoming lepton transverse
momentum, the leading-power lepton momenta are
\begin{align}
 \ell_i^\mu &\simeq \frac{Q}{y}
       \big(1-y,\,1,\,\sqrt{1-y},\,0\big), \nonumber\\
 \ell_f^\mu &\simeq \frac{Q}{y}
       \big(1,\,1-y,\,\sqrt{1-y},\,0\big).
 \label{eq:leptonMomenta}
\end{align}
At this order $\ell_i-\ell_f$ has longitudinal components $(-Q,Q)$.
The transverse component $\bm q_{i\perp}=\bm\Delta_\perp/2$ enters
at the next order in $|\bm\Delta_\perp|/Q$ in the lepton momenta.

To define the Trento azimuth covariantly, we project onto the plane
orthogonal to $P_i$ and $q_i$~\cite{Bacchetta:2004jz}. With
$\gamma=2Mx_B/Q$ and $\epsilon^{0123}=+1$, the transverse tensors are
\begin{align}
 g_\perp^{\mu\nu}
 &= g^{\mu\nu}
 -\frac{q_i^\mu P_i^\nu+P_i^\mu q_i^\nu}
 {(P_i\cdot q_i)(1+\gamma^2)}
 +\frac{\gamma^2}{1+\gamma^2}
 \left(\frac{q_i^\mu q_i^\nu}{Q^2}
       -\frac{P_i^\mu P_i^\nu}{M^2}\right),
 \label{eq:gperp}\\
 \epsilon_\perp^{\mu\nu}
 &=\frac{\epsilon^{\mu\nu\rho\sigma}P_{i\rho}q_{i\sigma}}
 {(P_i\cdot q_i)\sqrt{1+\gamma^2}} .
 \label{eq:epsilonperp}
\end{align}
Writing $a_\perp^\mu=g_\perp^{\mu\nu}a_\nu$ and
$|a_\perp|=\sqrt{-a_\perp^2}$ for this projection, we have
\begin{align}
 \cos\phi &=
 -\frac{\ell_{i\mu}q_{f\nu}g_\perp^{\mu\nu}}
 {|\ell_{i\perp}|\,|q_{f\perp}|},
 &
 \sin\phi &=
 -\frac{\ell_{i\mu}q_{f\nu}\epsilon_\perp^{\mu\nu}}
 {|\ell_{i\perp}|\,|q_{f\perp}|}.
 \label{eq:phi}
\end{align}
These expressions apply in either frame whenever both planes are defined.
In particular, at the collinear recoil endpoint $|q_{f\perp}|=0$ the
production plane has no azimuth.

\subsection{The Trento Frame}
\label{Sec:Trento}

\begin{figure}[hbt]
\centering
\includegraphics[width=0.55\linewidth]{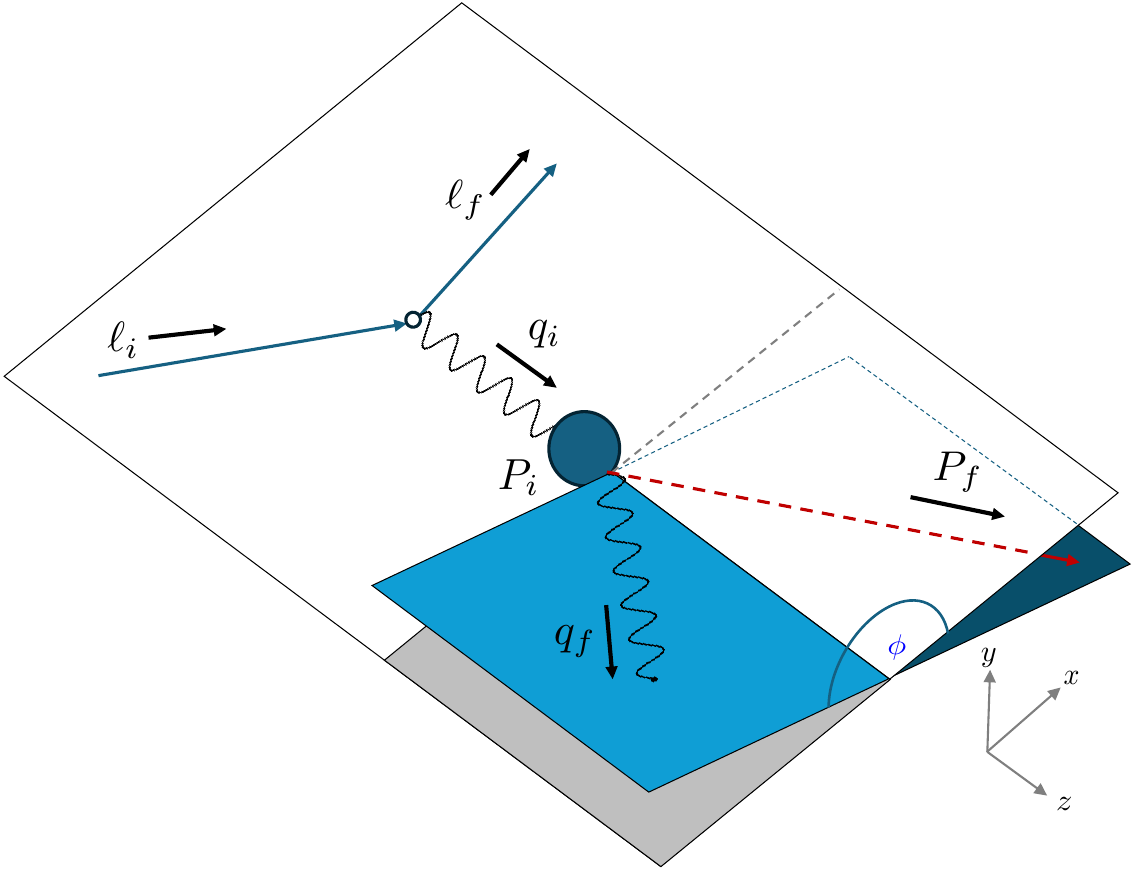}
\caption{DDVCS in the initial-proton rest frame. The incoming virtual
photon defines $+z$, and the incoming lepton has positive $x$ momentum.
The azimuth $\phi$ orients the outgoing photon about $+z$ relative to
the lepton plane.}
\label{fig:Trento}
\end{figure}

We work in the initial-proton rest frame and use Cartesian components
$(v^0,v_x,v_y,v_z)$ with right-handed spatial axes as in
Fig.~\ref{fig:Trento}. The incoming momenta are
\begin{equation}
 P_i^\mu=(M,0,0,0),\qquad q_i^\mu=(\nu,0,0,k),\qquad
 \nu=\frac{Q^2}{2Mx_B},\qquad k=|\bm q_i|=\sqrt{\nu^2+Q^2}.
 \label{eq:TrentoPiQi}
\end{equation}
The beam energy is $E=\nu/y$. The lepton mass-shell conditions give
$\ell_i\cdot q_i=-Q^2/2$, which fixes the longitudinal momentum. The
two leptons have the same transverse momentum,
\begin{equation}
 \ell_z=\frac{\nu E+Q^2/2}{k},\qquad
 \ell_T=\sqrt{E^2-\ell_z^2}
       =\frac{Q}{y\sqrt{1+\gamma^2}}
          \sqrt{1-y-\frac{\gamma^2 y^2}{4}} .
\end{equation}
Their exact four-vectors are therefore
\begin{equation}
 \ell_i^\mu=(E,\ell_T,0,\ell_z),\qquad
 \ell_f^\mu=(E-\nu,\ell_T,0,\ell_z-k).
 \label{eq:TrentoLeptonsLP}
\end{equation}

The two hadronic mass shells determine the energy and longitudinal
components of the transfer. From $(P_i+\Delta)^2=M^2$ and
$(q_i-\Delta)^2=Q'^2$ one obtains
\begin{equation}
 \Delta^0=-\frac{t}{2M},\qquad
 \Delta_z=\frac{\nu\Delta^0+(Q^2+Q'^2-t)/2}{k}.
\end{equation}
The magnitude of the transverse recoil then follows from $\Delta^2=t$.
Denoting it by $p_T$ in the Trento frame, we have
\begin{equation}
 p_T=\sqrt{(\Delta^0)^2-\Delta_z^2-t},\qquad
 \bm q_{fT}=p_T(\cos\phi,\sin\phi),\qquad
 \bm P_{fT}=-\bm q_{fT}.
 \label{eq:TrentoTransverseMomenta}
\end{equation}
The corresponding leading-power relation to the symmetric-frame
transfer is $p_T\simeq|\bm\Delta_\perp|/(1+\xi)$. Keeping the exact expression
gives
\begin{align}
 P_f^\mu
 &=\big(M+\Delta^0,\,-p_T\cos\phi,\,-p_T\sin\phi,\,\Delta_z\big),
 \label{eq:TrentoPf}\\
 q_f^\mu
 &=\big(\nu-\Delta^0,\,p_T\cos\phi,\,p_T\sin\phi,\,k-\Delta_z\big).
 \label{eq:TrentoQfExplicit}
\end{align}
These momenta conserve four-momentum and give $q_f^2=Q'^2$ for DDVCS
and $q_f^2=0$ in the real-photon limit. With the axes of
Fig.~\ref{fig:Trento}, $\epsilon_\perp^{12}=-1$, so
Eq.~\eqref{eq:phi} returns the azimuth of $(q_{fx},q_{fy})$ with the
sign shown in Eq.~\eqref{eq:TrentoTransverseMomenta}.

\section{Hadronic and leptonic tensors}
\label{appendix:Tensors}

The proton enters the Bethe--Heitler amplitude through a single
electromagnetic current. With momentum transfer $\Delta=q_i-q_f$,
translation invariance gives
\begin{align}
\mathcal{T}_{\rm BH}^{\alpha}\left(\xi,t,Q\right)
& =
\int d^4\zeta_1\,
e^{-i(q_i-q_f)\cdot \zeta_1}
\,
\langle p(P_f)|J^\alpha(\zeta_1)|p(P_i)\rangle \nn \\
& =
(2\pi)^4
\delta^{(4)}(P_f-P_i-q_i+q_f)
\,
\bar{u}(P_f)
\left[
F_1(t)\gamma^\alpha
+
F_2(t)\frac{i\sigma^{\alpha\beta}\Delta_\beta}{2M}
\right]
u(P_i).
\end{align}
Here $u(P_i)$ and $\bar u(P_f)$ are the external proton spinors.
The proton Dirac and Pauli form factors, $F_1(t)$ and $F_2(t)$,
are parameterized in Sec.~\ref{sec:proton-baseline}.

On the electron line, the DDVCS contribution contains one current
in the amplitude and one in its complex conjugate. The corresponding
leptonic tensor is
\begin{align}
\mathcal{L}^{(e)}_{\alpha\beta\,{\rm DDVCS}}\left(Q,\phi\right)
=
\langle e(\ell_f)|J_\alpha(0)|e(\ell_i)\rangle
\,
\langle e(\ell_i)|J_\beta(0)|e(\ell_f)\rangle
.
\end{align}
In the BH contribution, the beam electron emits the outgoing time-like
photon. The indices $\mu,\nu$ refer to that photon, while $\alpha,\beta$
refer to the photon exchanged with the proton. The electron-line tensor is
\begin{align}
\mathcal{L}^{(e)\,\mu\nu}_{\alpha\beta\,{\rm BH}}\left(\xi', Q,\phi\right)
= &
\int d^4\zeta_2\,
e^{i q_f\cdot \zeta_2}
\,
\langle e(\ell_f)|
T\{J^\mu(\zeta_2)J_\alpha(0)\}
|e(\ell_i)\rangle
\nn\\
&\times
\int d^4\zeta_2'\,
e^{-i q_f\cdot \zeta_2'}
\,
\langle e(\ell_i)|
T\{J_\beta(0)J^\nu(\zeta_2')\}
|e(\ell_f)\rangle
.
\end{align}
The two interference terms in Eq.~\eqref{eq:BHDVCS} pair the DDVCS
electron current with the BH current product. They correspond to the
two choices of which amplitude is complex conjugated,
\begin{align}
\mathcal{L}^{(e)\,\nu}_{\alpha\beta\,{\rm I}}\left(\xi', Q,\phi\right)
&=
\left \langle e(\ell_f) \left | J_\alpha(0) \right | e(\ell_i) \right \rangle
\int d^4\zeta_2'\,
e^{-i q_f\cdot \zeta_2'}
\,
\langle e(\ell_i)|
T\{J_\beta(0)J^\nu(\zeta_2')\}
|e(\ell_f)\rangle
,
\nn\\
\bar{\mathcal{L}}^{(e)\,\mu}_{\alpha\beta\,{\rm I}}\left(\xi', Q,\phi\right)
&=
\int d^4\zeta_2\,
e^{i q_f\cdot \zeta_2}
\,
\langle e(\ell_f)|
T\{J^\mu(\zeta_2)J_\alpha(0)\}
|e(\ell_i)\rangle 
\left \langle e(\ell_i) \left | J_\beta(0) \right | e(\ell_f) \right \rangle
.
\end{align}

At tree level and leading power, the proton Compton tensor is given by
Eq.~\eqref{eq:vacuum-compton-factorization}. The coefficient functions
of Eq.~\eqref{eq:ddvcs-vector-axial-kernels} have poles at
$x=\pm\rho$, where $\rho=2\xi'-\xi$ follows from the quark
virtualities in Eq.~\eqref{eq:tree-virtualities}. The real parts of
the Compton form factors follow from the principal-value integrals, and
the imaginary parts sample the GPDs at these two poles. Thus the DVCS
expressions in Eq.~\eqref{eq:dvcs-cff-real-imaginary} extend to DDVCS
by using $\rho$ for the pole positions while retaining $\xi$ as the
skewness argument of each GPD. In terms of the four Compton form
factors, the tensor reads
\begin{align}
\mathcal{T}^{\mu\alpha}_{\rm DDVCS}(\xi,\xi',t,Q)
= &
i\,
\frac{1}{2\,\bar n\!\cdot\! P}\,
\bar u(P_f)
\Bigg\{
-g_\perp^{\mu\alpha}
\left[
\slashed{\bar n}\,
\mathcal{H}(\xi,\xi',t,Q)
+
\frac{i\sigma^{\bar n\Delta}}{2M}\,
\mathcal{E}(\xi,\xi',t,Q)
\right]
\nonumber\\
&
+
i\epsilon_\perp^{\mu\alpha}
\left[
\slashed{\bar n}\gamma_5\,
\tilde{\mathcal{H}}(\xi,\xi',t,Q)
+
\frac{\bar n\!\cdot\!\Delta}{2M}\,
\gamma_5\,
\tilde{\mathcal{E}}(\xi,\xi',t,Q)
\right]
\Bigg\}
u(P_i).
\end{align}

\section{Method of regions analysis of DDVCS}\label{app:Regions}

The proton-collinear region of the one-loop DDVCS amplitude determines
the renormalization of the quark light-ray operator. We use its ultraviolet
pole to extract the leading-order flavor-nonsinglet vector evolution kernel
away from $x=x_i$. The calculation also tests whether the two photon orderings yield the same collinear kernel after their respective
hard coefficients have been factored out. We treat the endpoint using the known
nonsinglet distribution and its sum rule.

We first fix the tree-level normalization in Sec.~\ref{subsec:Decomp}.
Section~\ref{sec:NLO-calculation-outline} describes how the longitudinal
integrations determine the support in $x$. We apply this procedure to
the triangles and boxes in Sec.~\ref{sec:collinear-region} and compare
the resulting pole residue with the one-loop quark-in-quark matrix
element in the DVCS limit in Sec.~\ref{sec:DVCS-limit}.

\subsection{Tensor decomposition and tree-level matching}\label{subsec:Decomp}

We define $T^{\mu\nu}=i\,\mathcal T_{\rm DDVCS}^{\mu\nu}$, with
$\mathcal T_{\rm DDVCS}^{\mu\nu}$ as in Eq.~\eqref{eq:compton-tensor}.
At leading twist the transverse tensor decomposes as
\begin{equation}
  T^{\mu\nu}\left(\xi,\xi',t,Q\right)
  =
  -g_\perp^{\mu\nu}\,
  \mathcal T_V\left(\xi,\xi',t,Q\right)
  +
  i\epsilon_\perp^{\mu\nu}\,
  \mathcal T_{\tilde V}\left(\xi,\xi',t,Q\right)
  +
  \mathcal O\left(\frac{\Lambda_{\rm QCD}}{Q}\right),
  \label{eq:DDVCS-tensor-decomposition}
\end{equation}
where $\mathcal T_V$ and $\mathcal T_{\tilde V}$ are the vector and axial-vector
amplitudes. Since $g_{\perp\mu\nu}g_\perp^{\mu\nu}=d_\perp$, the
normalization of the vector projector depends on the number of transverse
dimensions, $d_\perp=d-2=2-2\epsilon$. The two projections are
\begin{align}
  \mathcal T_V\left(\xi,\xi',t,Q\right)
  & =
  -\frac{g_{\perp\mu\nu}}{d_\perp}
  T^{\mu\nu}\left(\xi,\xi',t,Q\right),
  \label{eq:DDVCS-vector-projector}
  \\
  \mathcal T_{\tilde V}\left(\xi,\xi',t,Q\right)
  & =
  -\frac{i}{2} \epsilon_{\perp\, \mu \nu}
  T^{\mu\nu}\left(\xi,\xi',t,Q\right).
  \label{eq:DDVCS-axial-projector}
\end{align}
The vector amplitude factorizes in terms of bare quantities as
\begin{equation}
  \mathcal T_V\left(\xi,\xi',t,Q\right)
  =
  \sum_q e_q^2
  \int_{-1}^{1}dx_i\,
  \hat C_{V,q}
  \left(x_i,\xi,\xi',Q\right)\,
  \hat F_{V,q/P}(x_i,\xi,t),
  \label{eq:vector-factorization-bare}
\end{equation}
where $\hat F_{V,q/P}$ is the matrix element of the bare vector
quark light-ray operator. Between proton states its two spinor structures
define $\hat H_{q/P}$ and $\hat E_{q/P}$. The axial-vector amplitude
likewise involves the polarized quark correlator and $\hat C_{\tilde V,q}$.
We suppress the dependence on the bare coupling and the dimensional
regulator.

With our definition of $T^{\mu\nu}$, the tree-level coefficients carry
an overall minus sign relative to Eq.~\eqref{eq:ddvcs-vector-axial-kernels}.
The photon kinematics enters through the pole positions set by
$\rho=2\xi'-\xi$. For the vector projection the two photon orderings give
\begin{equation}
  \hat C_{V,q}^{(0),s}
  \left(x,\rho,Q\right)
  =
  -\frac{1}{x-\rho+i0},
  \qquad
  \hat C_{V,q}^{(0),u}
  \left(x,\rho,Q\right)
  =
  -\frac{1}{x+\rho-i0}.
  \label{eq:DDVCS-tree-channel-coefficients}
\end{equation}
The dimensional-regularization scale enters the bare loop integral.
The factorization-scale dependence of the GPD follows from
renormalization of the light-ray operator.

\subsection{Outline of the one-loop calculation}
\label{sec:NLO-calculation-outline}
\begin{figure}[htb]
  \centering
  \begin{minipage}{0.49\textwidth}
    \centering
    \includegraphics[width=\textwidth]{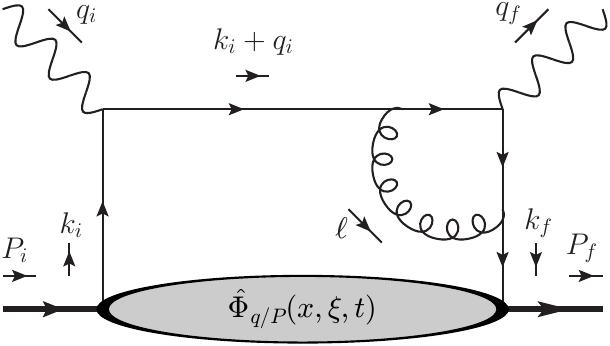}\\[0.3ex]
    (a)
  \end{minipage}
  \hfill
  \begin{minipage}{0.49\textwidth}
    \centering
    \includegraphics[width=\textwidth]{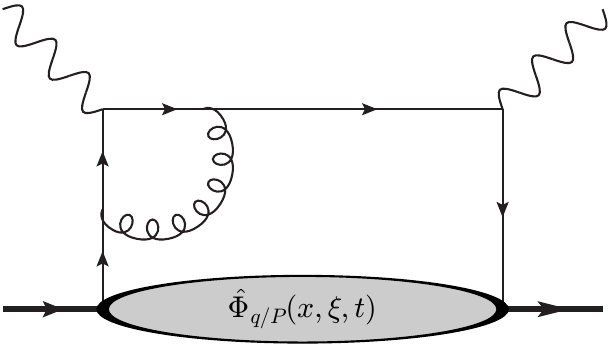}\\[0.3ex]
    (b)
  \end{minipage}
  \\[1.5ex]
  \begin{minipage}{0.49\textwidth}
    \centering
    \includegraphics[width=\textwidth]{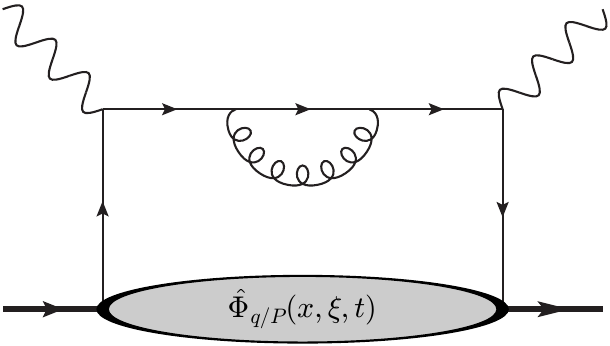}\\[0.3ex]
    (c)
  \end{minipage}
  \hfill
  \begin{minipage}{0.49\textwidth}
    \centering
    \includegraphics[width=\textwidth]{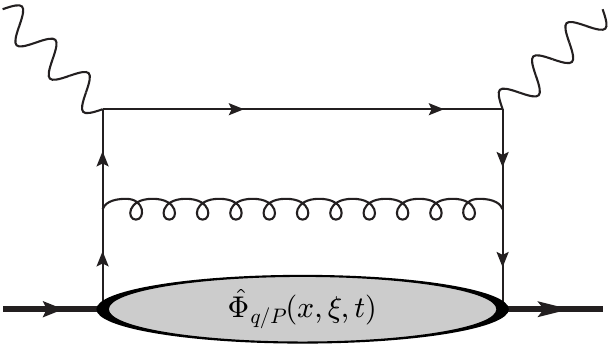}\\[0.3ex]
    (d)
  \end{minipage}
  \caption{
    One-loop diagrams contributing to the $s$-channel quark amplitude.
    The corresponding crossed $u$-channel diagrams, labeled
    $(e)$--$(h)$, are obtained by interchanging the two photon
    vertices. External-leg diagrams are scaleless in dimensional
    regularization, but their ultraviolet and infrared poles must be
    distinguished when determining the endpoint
    $\delta(x-x_i)$ contribution to the evolution kernel.
  }
  \label{fig:1v2}
\end{figure}
We project the partonic tensor onto its vector component and divide out
the common tree-level external-state matrix element. The resulting
one-loop amplitude is
\begin{equation}
  \hat{\mathcal T}_{V,q/q}^{(1)}
  \left(x_i,\xi,\xi',t,Q\right)
  =
  \sum_r
  \hat{\mathcal T}_{V,q/q}^{(1),r}
  \left(x_i,\xi,\xi',t,Q\right),
  \label{eq:NLO-diagram-sum}
\end{equation}
where $r$ runs over the triangle, box, and external-leg topologies.
For each diagram we write
\begin{align}
  \hat{\mathcal T}_{V,q/q}^{(1),r}
  \left(x_i,\xi,\xi',t,Q\right)
  =
  \int\frac{d^d\ell}{(2\pi)^d}\,
  \mathcal M^{(r)}
  \left(
    \bar n\cdot\ell,
    n\cdot\ell,
    \bm{\ell}_T,
    x_i,\xi,\xi',t,Q
  \right).
  \label{eq:NLO-full-loop-amplitude}
\end{align}
We use $\mathcal M^{(r)}$ also for the integrand after each successive
integration, suppressing the loop components already integrated out.
With $n\cdot\bar n=2$, the light-cone measure is
\begin{equation}
  \int\frac{d^d\ell}{(2\pi)^d}
  =
  \frac{1}{2}
  \int\frac{d\bar n\cdot\ell}{2\pi}
  \int\frac{dn\cdot\ell}{2\pi}
  \int\frac{d^{d-2}\bm{\ell}_T}{(2\pi)^{d-2}}.
  \label{eq:NLO-light-cone-measure}
\end{equation}
To resolve the momentum fraction $x$ of the light-ray operator, we insert
a delta function. On the physical support its integral over $x$ is unity,
\begin{equation}
  1
  =
  \int_{-1}^{1}dx\,
  \delta\!\left(
    x-x_i+
    \frac{\bar n\cdot\ell}{\bar n\cdot P}
  \right),
  \label{eq:NLO-x-identity}
\end{equation}
so $\bar n\cdot\ell=(x_i-x)\,\bar n\cdot P$. Including the Jacobian
from the light-cone measure gives
\begin{align}
  \mathcal M^{(r)}
  \left(
    n\cdot\ell,\bm{\ell}_T,
    x,x_i,\xi,\xi',t,Q
  \right)
   \equiv &
  \frac{1}{2}
  \int\frac{d\bar n\cdot\ell}{2\pi}\,
  \delta\!\left(
    x-x_i+
    \frac{\bar n\cdot\ell}{\bar n\cdot P}
  \right)
  \nonumber\\
  &\times
  \mathcal M^{(r)}
  \left(
    \bar n\cdot\ell,
    n\cdot\ell,
    \bm{\ell}_T,
    x_i,\xi,\xi',t,Q
  \right).
  \label{eq:NLO-after-lbar-integration}
\end{align}
We perform the other longitudinal integration by residues,
\begin{align}
  \mathcal M^{(r)}
  \left(
    \bm{\ell}_T,
    x,x_i,\xi,\xi',t,Q
  \right)
  \equiv
  \int\frac{dn\cdot\ell}{2\pi}\,
  \mathcal M^{(r)}
  \left(
    n\cdot\ell,\bm{\ell}_T,
    x,x_i,\xi,\xi',t,Q
  \right),
  \label{eq:NLO-after-n-integration}
\end{align}
writing the residue at $n\cdot\ell=n\cdot\ell_j$ as
\begin{align}
  \mathcal R_j^{(r)}
  \left(
    \bm{\ell}_T,
    x,x_i,\xi,\xi'
  \right)
  \equiv
  \underset{n\cdot\ell=n\cdot\ell_j}{\operatorname{Res}}\,
  \mathcal M^{(r)}
  \left(
    n\cdot\ell,\bm{\ell}_T,
    x,x_i,\xi,\xi'
  \right).
  \label{eq:NLO-general-residues}
\end{align}
The integral is then
\begin{equation}
  \mathcal M^{(r)}
  \left(
    \bm{\ell}_T,
    x,x_i,\xi,\xi'
  \right)
  =
  i\sum_j
  s_j\,
  \Theta_j(x,x_i,\xi)\,
  \mathcal R_j^{(r)}
  \left(
    \bm{\ell}_T,
    x,x_i,\xi,\xi'
  \right),
  \label{eq:NLO-residue-sum}
\end{equation}
where $\Theta_j$ selects the values of $x$ for which the pole lies
inside the contour. The sign $s_j$ is positive for closure in the upper
half-plane and negative for closure in the lower half-plane. The
remaining loop integration is
\begin{align}
  \mathcal M^{(r)}
  \left(
    x;\,
    x_i,\xi,\xi',t,Q
  \right)
  \equiv
  \int\frac{d^{d-2}\bm{\ell}_T}{(2\pi)^{d-2}}\,
  \mathcal M^{(r)}
  \left(
    \bm{\ell}_T,
    x,x_i,\xi,\xi',t,Q
  \right),
  \label{eq:NLO-after-transverse-integration}
\end{align}
and the contribution of diagram $r$ is obtained by integrating over
the momentum fraction,
\begin{equation}
  \hat{\mathcal T}_{V,q/q}^{(1),r}
  \left(x_i,\xi,\xi',t,Q\right)
  =
  \int_{-1}^{1}dx\,
  \mathcal M^{(r)}
  \left(
    x;\,
    x_i,\xi,\xi',t,Q
  \right).
  \label{eq:NLO-final-diagram-amplitude}
\end{equation}
The method of regions assigns a scaling to the loop momentum and retains
the corresponding leading term of the integrand. In the hard region,
\begin{equation}
  \ell^\mu\sim Q(1,1,1),
  \label{eq:NLO-outline-hard-scaling}
\end{equation}
the expansion gives the bare one-loop hard coefficient
$\hat C_{V,q}^{(1)}$. Our interest here is the proton-collinear
region,
\begin{equation}
  \left(
    \bar n\cdot\ell,\,
    n\cdot\ell,\,
    \ell_T
  \right)
  \sim
  Q\left(1,\lambda^2,\lambda\right),
  \label{eq:NLO-outline-collinear-scaling}
\end{equation}
which gives the one-loop quark-in-quark matrix element
$\hat F_{V,q/q}^{(1)}(x,x_i,\xi,t)$ convoluted
with the tree-level hard coefficient. With massless on-shell external
quarks and the collinear kinematics used to extract the kernel, the
transverse loop integral is scaleless. Dimensional regularization sets
its sum of ultraviolet and infrared contributions to zero. Keeping
their origins explicit gives
\begin{align}
  \hat F_{V,q/q}^{(1)}
  \left(x,x_i,\xi,t\right)
  =
  \left(
    \frac{1}{\epsilon_{\mathrm{UV}}}
    -
    \frac{1}{\epsilon_{\mathrm{IR}}}
  \right)
  \mathcal P_{V,q\leftarrow q}^{(0)}
  \left(x,x_i,\xi\right).
  \label{eq:partonic-correlator-pole-separation}
\end{align}
The ultraviolet residue determines the leading-order flavor-nonsinglet
kernel $\mathcal P_{V,q\leftarrow q}^{(0)}(x,x_i,\xi)$. It depends on
the momentum fractions of the light-ray operator and is independent of
$t$, $Q$, $Q'$, and $\xi'$.

We work in light-cone gauge, $\bar n\cdot A=0$, with gluon propagator
\begin{equation}
  D_{\rho\sigma}(\ell)
  =
  \frac{-i}{\ell^2+i0}
  \left[
    g_{\rho\sigma}
    -
    \frac{
      \bar n_\rho\,\ell_\sigma
      +
      \bar n_\sigma\,\ell_\rho
    }{
      \bar n\cdot\ell
    }
  \right].
  \label{eq:LCgauge-prop}
\end{equation}
The same prescription for the gauge pole at $\bar n\cdot\ell=0$ is
understood in all diagrams.

\subsection{Collinear region and the leading-order GPD evolution kernel}
\label{sec:collinear-region}

\subsubsection{Triangle diagrams}
\label{sec:tri}

Consider the triangle graph in Fig.~\ref{fig:1v2}(a). After the
$\bar n\cdot\ell$ integration, the longitudinal integrand is
\begin{equation}
\mathcal M^{(a)}
\left(
n\cdot\ell,\bm{\ell}_T,
x,x_i,\xi,\xi'
\right),
\label{eq:tri-longitudinal-amplitude}
\end{equation}
where the remaining external kinematic arguments are suppressed.
The three propagators have poles at
\begin{align}
n\cdot\ell_1
&=
-\frac{\bm{\ell}_T^2-i0}
{(x-\xi)\,\bar n\cdot P},
\label{eq:tri-pole-1}
\\
n\cdot\ell_2
&=
-\frac{\bm{\ell}_T^2-i0}
{(x-x_i)\,\bar n\cdot P},
\label{eq:tri-pole-2}
\\
n\cdot\ell_3
&=
\frac{
-\bm{\ell}_T^2+i0
+
2\xi'(\bar n\cdot P)^2
(x-\rho)
}
{(x-\rho)\,\bar n\cdot P}.
\label{eq:tri-pole-3}
\end{align}
Closing the $n\cdot\ell$ contour in the lower half-plane selects the
poles according to their $i0$ prescriptions. For graph $(a)$ the
residues of Eq.~\eqref{eq:NLO-general-residues} are
\begin{align}
\mathcal R_j^{(a)}
\left(
\bm{\ell}_T,
x,x_i,\xi,\xi'
\right)
\equiv
\underset{n\cdot\ell=n\cdot\ell_j}{\operatorname{Res}}\, 
\mathcal M^{(a)}
\left(
n\cdot\ell,\bm{\ell}_T,
x,x_i,\xi,\xi'
\right),
\qquad
j=1,2,3.
\label{eq:tri-residues}
\end{align}
Under the proton-collinear scaling of
Eq.~\eqref{eq:NLO-outline-collinear-scaling}, the candidate
$\lambda^{-2}$ terms cancel within each vector-projected residue,
\begin{equation}
\left.
\mathcal R_j^{(a)}
\right|_{\mathcal O(\lambda^{-2})}
= 0,
\qquad
j=1,2,3,
\label{eq:tri-vanish}
\end{equation}
so the leading collinear contribution vanishes before the transverse
integration,
\begin{equation}
\left.
\mathcal M^{(a)}
\left(
\bm{\ell}_T,
x,x_i,\xi,\xi'
\right)
\right|_{||}
= 0.
\label{eq:tri-a-transverse-amplitude-zero}
\end{equation}
The other triangle, Fig.~\ref{fig:1v2}(b), and the crossed graphs
$(e)$ and $(f)$ give the same cancellation. Summing the triangle
contributions gives
\begin{equation}
\left.
\hat{\mathcal T}_{V,q/q,\triangle}^{(1)}
\left(x_i,\xi,\xi',t,Q\right)
\right|_{||}
= 0.
\label{eq:all-triangles-collinear-zero}
\end{equation}
\subsubsection{Box diagrams}
\label{sec:boxes}

The non-endpoint collinear pole comes from the box in
Fig.~\ref{fig:1v2}(d) and its crossed partner $(h)$. For graph $(d)$ the four longitudinal propagator poles are
\begin{subequations}
\label{eq:box-poles}
\begin{align}
n\cdot\ell_1 &=
-\frac{\bm{\ell}_T^2-i0}
{(x-x_i)\,\bar n\cdot P},
\label{eq:box-pole-1}
\\
n\cdot\ell_2 &=
-\frac{\bm{\ell}_T^2-i0}
{(x-\xi)\,\bar n\cdot P},
\label{eq:box-pole-2}
\\
n\cdot\ell_3 &=
-\frac{\bm{\ell}_T^2-i0}
{(x+\xi)\,\bar n\cdot P},
\label{eq:box-pole-3}
\\
n\cdot\ell_4 &=
\frac{
-\bm{\ell}_T^2+i0
+
2\xi'(\bar n\cdot P)^2(x-\rho)
}
{(x-\rho)\,\bar n\cdot P}.
\label{eq:box-pole-4}
\end{align}
\end{subequations}
For $\bar n\cdot P>0$, the first three poles lie inside the lower
contour when $x<x_i$, $x<\xi$, and $x<-\xi$, respectively. The
corresponding support factors are
\begin{equation}
\theta(x_i-x),
\qquad
\theta(\xi-x),
\qquad
\theta(-\xi-x).
\label{eq:box-pole-support}
\end{equation}
Their products separate the regions of the $x$ integral at $x_i$
and at the GPD crossover points $\pm\xi$. Defining the box residues by
\begin{align}
\mathcal R_j^{(d)}
\left(
\bm{\ell}_T,
x,x_i,\xi,\xi'
\right)
\equiv
\underset{n\cdot\ell=n\cdot\ell_j}{\operatorname{Res}}\, 
\mathcal M^{(d)}
\left(
n\cdot\ell,\bm{\ell}_T,
x,x_i,\xi,\xi'
\right)\, 
\qquad
j=1,\ldots,4,
\label{eq:box-residues}
\end{align}
gives the longitudinal integral
\begin{align}
\mathcal M^{(d)}
\left(
\bm{\ell}_T,
x,x_i,\xi,\xi'
\right)
= i\sum_{j=1}^{4}
s_j\, 
\Theta_j(x,x_i,\xi)\, 
\mathcal R_j^{(d)}
\left(
\bm{\ell}_T,
x,x_i,\xi,\xi'
\right),
\label{eq:box-residue-sum}
\end{align}
with $s_j$ and $\Theta_j$ as in Eq.~\eqref{eq:NLO-residue-sum}.
The collinear expansion gives
\begin{equation}
\mathcal R_1^{(d)} \sim \ell_T^{-2},
\qquad
\mathcal R_2^{(d)} \sim \ell_T^{-2},
\qquad
\mathcal R_3^{(d)} \sim \ell_T^{-2},
\qquad
\mathcal R_4^{(d)} \sim 0.
\label{eq:box-hard-residue-vanishes}
\end{equation}
Only the first three residues generate a logarithmic transverse integral.
Within each support region we combine their coefficients of
$\ell_T^{-2}$ and use
\begin{equation}
  \mu^{2\epsilon}
  \int
  \frac{d^{d-2}\ell_T}{(2\pi)^{d-2}\,\ell_T^2}
  =
  \frac{(4\pi)^\epsilon}{4\pi\,\Gamma(1-\epsilon)}
  \left(
    \frac{1}{\epsilon_{\rm UV}}
    -
    \frac{1}{\epsilon_{\rm IR}}
  \right).
  \label{eq:scaleless-transverse-integral}
\end{equation}
The coefficient of $a_s\equiv\alpha_s/(4\pi)$, the expansion parameter of Sec.~\ref{sec:power-counting}, in the $s$-channel collinear amplitude can
then be written as
\begin{align}
\left.
\hat{\mathcal T}_{V,q/q,s}^{(1)}
\left(x_i,\xi,\xi',t,Q\right)
\right|_{||}
&=
-iC_F
\left(
\frac{1}{\epsilon_{\mathrm{UV}}}
-
\frac{1}{\epsilon_{\mathrm{IR}}}
\right)
\nonumber\\
&\quad\times
\int_{-1}^{1}dx\, 
\bar n\cdot P
\sum_r
\Theta_r(x,x_i,\xi)\, 
\mathcal B_r^{(s)}
\left(x,x_i,\xi,\xi'\right).
\label{eq:box-s-master}
\end{align}
Here $\Theta_r$ selects the support region and $\mathcal B_r^{(s)}$
is the contribution of the $s$-channel box, Fig.~\ref{fig:1v2}(d).
Matching the pole in this channel to the tree-level coefficient gives
\begin{align}
\left.
\hat{\mathcal T}_{V,q/q,s}^{(1)}
\left(x_i,\xi,\xi',t,Q\right)
\right|_{\mathrm{||,pole}}
= \left(
\frac{1}{\epsilon_{\mathrm{UV}}}
-
\frac{1}{\epsilon_{\mathrm{IR}}}
\right)
\int_{-1}^{1}dx\,
&\hat C_{V,q}^{(0),s}
\left(x,\rho,Q\right)
\nonumber \\
&\times
\mathcal P_{V,q\leftarrow q}^{(0),s}
\left(x,x_i,\xi\right).
\label{eq:box-s-channel-matching}
\end{align}
The individual box residues depend on $\xi'$. In the matched expression
this dependence belongs entirely to $\hat C_{V,q}^{(0),s}$,
leaving a distribution in $x$, $x_i$, and $\xi$. Interchanging the
photon vertices and carrying out the same matching in the $u$ channel
gives
\begin{align}
\left.
\hat{\mathcal T}_{V,q/q,u}^{(1)}
\left(x_i,\xi,\xi',t,Q\right)
\right|_{\mathrm{||,pole}}
= \left(
\frac{1}{\epsilon_{\mathrm{UV}}}
-
\frac{1}{\epsilon_{\mathrm{IR}}}
\right)
\int_{-1}^{1}dx\, 
&\hat C_{V,q}^{(0),u}
\left(x,\rho,Q\right)
\nonumber\\
&\times
\mathcal P_{V,q\leftarrow q}^{(0),u}
\left(x,x_i,\xi\right).
\label{eq:box-u-channel-matching}
\end{align}
Both hard coefficients multiply the matrix element of the same vector
light-ray operator. Factorization therefore requires
\begin{equation}
\mathcal P_{V,q\leftarrow q}^{(0),s}
\left(x,x_i,\xi\right)
= \mathcal P_{V,q\leftarrow q}^{(0),u}
\left(x,x_i,\xi\right)
\equiv
\mathcal P_{V,q\leftarrow q}^{(0)}
\left(x,x_i,\xi\right).
\label{eq:s-u-kernel-equality}
\end{equation}
Matching each ordering separately keeps its hard pole explicit. The
sum of the box contributions is
\begin{equation}
\left.
\hat{\mathcal T}_{V,q/q,\square}^{(1)}
\right|_{||}
= \left.
\hat{\mathcal T}_{V,q/q,s}^{(1)}
\right|_{||}
+
\left.
\hat{\mathcal T}_{V,q/q,u}^{(1)}
\right|_{||},
\label{eq:combined-box-collinear}
\end{equation}
and its pole factorizes as
\begin{align}
\left.
\hat{\mathcal T}_{V,q/q,\square}^{(1)}
\left(x_i,\xi,\xi',t,Q\right)
\right|_{\mathrm{||,pole}}
= \left(
\frac{1}{\epsilon_{\mathrm{UV}}}
-
\frac{1}{\epsilon_{\mathrm{IR}}}
\right)
\int_{-1}^{1}dx\, 
&\hat C_{V,q}^{(0)}
\left(x,\xi,\xi',Q\right)
\nonumber\\
&\times
\mathcal P_{V,q\leftarrow q}^{(0)}
\left(x,x_i,\xi\right).
\label{eq:box-collinear-matching}
\end{align}
The boxes determine the kernel at $x\ne x_i$. For the endpoint we use
the known nonsinglet plus prescription and $\delta(x-x_i)$ term, with
the normalization constrained by quark-number conservation. An
independent derivation of the endpoint requires the virtual and
external-leg contributions.
The self-energy graphs, Fig.~\ref{fig:1v2}(c) and its crossed partner $(g)$, have both ends of the gluon on the intermediate quark line. In the proton-collinear region this line reduces to the Wilson line of the light-ray operator, so these graphs correspond to Wilson-line self-interactions, which vanish for a light-like Wilson line. They contribute only to the hard coefficient.
\subsection{DVCS limit}
\label{sec:DVCS-limit}

We check the non-endpoint kernel against the one-loop quark-in-quark
matrix element of Ref.~\cite{Bertone:2022frx}. We take the real-photon
limit of Eq.~\eqref{eq:dvcs-real-photon-limit} and specialize to an
external quark carrying the full longitudinal momentum of the
partonic state,
\begin{equation}
  x_i\longrightarrow 1.
  \label{eq:DVCS-partonic-limit}
\end{equation}
At $x_i=1$ the regions requiring $x>x_i$ have empty support. For
$\xi<x<1$ the quark DGLAP contribution is
\begin{equation}
  \left.
  \mathcal P_{V,q\leftarrow q}^{(0)}(x,1,\xi)
  \right|_{\rm DGLAP}
  =
  \frac{2C_F\,(1+x^2-2\xi^2)}
       {(1-\xi^2)(1-x)}\,
  \theta(x-\xi)\theta(1-x),
  \label{eq:P-DVCS-DGLAP}
\end{equation}
and for $-\xi<x<\xi$ the ERBL contribution is
\begin{equation}
  \left.
  \mathcal P_{V,q\leftarrow q}^{(0)}(x,1,\xi)
  \right|_{\rm ERBL}
  =
  \frac{C_F\,(x+\xi)(1-x+2\xi)}
       {\xi(1+\xi)(1-x)}\,
  \theta(\xi-x)\theta(x+\xi).
  \label{eq:P-ERBL}
\end{equation}
The quark-in-quark kernel vanishes for $-1<x<-\xi$ at this order.
To compare ultraviolet residues, we take the coefficient of
$1/\epsilon_{\rm UV}$ in Eq.~\eqref{eq:partonic-correlator-pole-separation}
at $x_i=1$. The common factor $\mu^{2\epsilon}S_\epsilon$, with $S_\epsilon$ the $\overline{\rm MS}$ factor of Ref.~\cite{Bertone:2022frx}, tends
to unity in this coefficient. Away from the endpoint, the one-loop
matrix element of Ref.~\cite{Bertone:2022frx} reads
\begin{align}
  \hat F_{q/q}^{[1]}(x,\xi)
  =
  &\,
  \frac{C_F\sqrt{1-\xi^2}\,\theta(1-x)}
       {\xi(1-x)}
  \Bigg[
    \theta(x+\xi)\,
    \frac{(x+\xi)(1-x+2\xi)}{1+\xi}
    \nonumber\\
    &\hspace{4.0cm}
    -
    \theta(x-\xi)\,
    \frac{(x-\xi)(1-x-2\xi)}{1-\xi}
  \Bigg]
  \frac{\mu^{2\epsilon}S_\epsilon}{\epsilon_{\rm UV}}.
  \label{eq:Bertone-one-loop-GPD}
\end{align}
For $\xi<x<1$ both step functions contribute, giving
\begin{equation}
  \left.
  \hat F_{q/q}^{[1]}(x,\xi)
  \right|_{\rm DGLAP}
  =
  \frac{
    2C_F\,(1+x^2-2\xi^2)
  }{
    (1-x)\sqrt{1-\xi^2}
  }\,
  \frac{\mu^{2\epsilon}S_\epsilon}{\epsilon_{\rm UV}}.
  \label{eq:Bertone-DGLAP}
\end{equation}
For $-\xi<x<\xi$ only the first step function contributes, giving
\begin{equation}
  \left.
  \hat F_{q/q}^{[1]}(x,\xi)
  \right|_{\rm ERBL}
  =
  \frac{
    C_F\,(x+\xi)(1-x+2\xi)\sqrt{1-\xi^2}
  }{
    \xi(1+\xi)(1-x)
  }\,
  \frac{\mu^{2\epsilon}S_\epsilon}{\epsilon_{\rm UV}}.
  \label{eq:Bertone-ERBL}
\end{equation}
Comparing these expressions with Eqs.~\eqref{eq:P-DVCS-DGLAP}
and~\eqref{eq:P-ERBL} gives the same overall conversion factor in both
regions. To express the reduced kernel in the normalization of the
displayed one-loop residue, we define
\begin{equation}
  {\mathcal P'}_{q\leftarrow q}^{V,(0)}(x,1,\xi)
  \equiv
  \sqrt{1-\xi^2}\;
  \mathcal P_{V,q\leftarrow q}^{(0)}(x,1,\xi).
  \label{eq:P-normalization-conversion}
\end{equation}
Taking the residue at $\epsilon_{\rm UV}=0$ then gives
\begin{equation}
  \left.
  {\mathcal P'}_{q\leftarrow q}^{V,(0)}
  \right|_{\rm DGLAP}
  =
  \epsilon_{\rm UV}\,
  \left.
  \hat F_{q/q}^{[1]}
  \right|_{\rm DGLAP},
  \qquad
  \left.
  {\mathcal P'}_{q\leftarrow q}^{V,(0)}
  \right|_{\rm ERBL}
  =
  \epsilon_{\rm UV}\,
  \left.
  \hat F_{q/q}^{[1]}
  \right|_{\rm ERBL}.
  \label{eq:DVCS-kernel-agreement}
\end{equation}
The comparison establishes pointwise agreement in the quark DGLAP
and ERBL regions, including the relative normalization between them.
A distribution-level check at $x=1$ would additionally test the
virtual and external-leg terms that complete the plus prescription
and the endpoint contribution.

\section{Transverse-momentum broadening in Semi-Inclusive DIS}
\label{app:broadening}

In semi-inclusive DIS (SIDIS), rescattering in the nucleus broadens the
transverse-momentum distribution of the struck quark. In inclusive DIS,
the same transverse momentum enters the on-shell condition for the final
quark. We use these two observations to relate the nuclear-enhanced
contribution to the second transverse moment in SIDIS to the shift of
the transverse structure function in inclusive DIS. We work in the
forward kinematics of Sec.~\ref{sec:nuclear-dis-resummation}, at fixed
production point and impact parameter, and retain one spectator gluon
pair as in Sec.~\ref{sec:nuclear-matrix-elements}. This comparison fixes
the normalization of the shift in terms of the transport coefficient
of Eq.~\eqref{eq:nuclear-qhat-operator}.

\subsection{The transverse-momentum-dependent quark distribution}

After absorbing the photon, the struck quark propagates along $\bar n$
with large light-cone component $n\cdot q$. Its interactions with the
spectator field enter the SIDIS quark distribution through future-pointing
Wilson lines. With $D_\mu=\partial_\mu-igA_\mu$ (the opposite sign of $g$ to Sec.~\ref{sec:OPE-nuclear}; results quadratic in $g$ are unaffected), the distribution is
\begin{align}
f_{q/A}\left(x,\bm k_\perp; \mu, \frac{\zeta_{\rm CS}}{\mu^2}\right) =\int\frac{d(n\cdot\zeta)}{4\pi}\frac{d^2\bm\zeta_\perp}{(2\pi)^2}\,
e^{\frac i2 x(\bar n\cdot P)\,n\cdot\zeta-i\bm k_\perp\cdot\bm\zeta_\perp} \Big\langle A\Big|\bar\chi_c^q(0)\,
\frac{\slashed{\bar n}}{2}\,
\chi_c^q(\zeta)\Big|A\Big\rangle ,
\label{eq:app-tmd}
\end{align}
where $\zeta^\mu=(n\cdot\zeta)\,\bar n^\mu/2+\zeta_\perp^\mu$ and $\zeta_{\rm CS}$ is the Collins--Soper scale.
Each quark field carries a Wilson line to future light-cone infinity.
We evaluate the operator in a covariant gauge with fields vanishing at
infinity, where the transverse link at infinity reduces to unity
\cite{Belitsky:2002sm}. In the retarded light-cone prescription of
Sec.~\ref{sec:OPE-nuclear}, the longitudinal links reduce to unity,
and the transverse derivative below can be expressed through the gluon
field of Eq.~\eqref{eq:A-advanced}. We leave the Wilson lines
implicit, including those connecting field-strength insertions to the
quark fields.

Integration over $\bm k_\perp$ sets $\bm\zeta_\perp=0$. The two
longitudinal Wilson lines then lie on the same ray, and their common
segment cancels. The remaining straight link joins $0$ and $\zeta$.
At the order considered here this gives the forward collinear
distribution of Eq.~\eqref{eq:quark-light-ray-correlator},
\begin{equation}
\int d^2\bm k_\perp\, f_{q/A}\left(x,\bm k_\perp; \mu, \frac{\zeta_{\rm CS}}{\mu^2}\right)=f_{q/A}\left(x; \mu\right).
\label{eq:app-tmd-normalization}
\end{equation}
Thus the rescattering considered here redistributes transverse momentum
while preserving the zeroth moment. In the cut-diagram description,
the contribution with one gluon on each side of the final-state cut
cancels against those with both gluons on the same side
\cite{Guo:1998rd}.

\subsection{Broadening in SIDIS}

The second moment weights this redistribution by $\bm k_\perp^2$.
In coordinate space each factor of transverse momentum corresponds to
a derivative at $\bm\zeta_\perp=0$. Differentiating the quark field
together with its Wilson line gives
\begin{equation}
i\partial_\perp^\alpha \chi_c^q(\zeta)
=
\Big[iD_\perp^\alpha
+g\int_0^\infty ds\,\bar n\cdot F^\alpha(\zeta+s\bar n)\Big]\chi_c^q(\zeta),
\label{eq:app-derivative}
\end{equation}
where $\bar n\cdot F^\alpha$ is defined in Sec.~\ref{sec:OPE-nuclear}.
The covariant derivative acts at the quark endpoint. The integral
inserts the field strength along the outgoing path and gives the
transverse momentum transferred to the quark by the medium
\cite{Boer:2003cm}. In the forward matrix element, translation
invariance allows one derivative to act on the conjugate field at
the origin. The second moment then reads
\begin{align}
& \int d^2\bm k_\perp\,k_\perp^\alpha k_\perp^\beta\,f_{q/A}\left (x,\bm k_\perp; \mu, \frac{\zeta_{\rm CS}}{\mu^2}\right )
= \int\frac{d(n\cdot\zeta)}{4\pi}\,
e^{\frac i2 x(\bar n\cdot P)\,n\cdot\zeta}\Big\langle A\Big|\bar\chi_c^q(0) 
\nn \\
&\times 
\Big[-i\overleftarrow D_\perp^\alpha+g\int_0^\infty ds\,\bar n\cdot F^\alpha(s\bar n)\Big] \frac{\slashed{\bar n}}{2}
\Big[iD_\perp^\beta+g\int_0^\infty ds'\,\bar n\cdot F^\beta(\zeta+s'\bar n)\Big]
\chi_c^q(\zeta)\Big|A\Big\rangle .
\label{eq:app-second-moment}
\end{align}
The term with two covariant derivatives contains the intrinsic
transverse momentum of the nucleon. The terms with a single spectator
field strength vanish in the independent-scattering approximation of
Eq.~\eqref{eq:nuclear-color-fierz}, since the spectator has vanishing
expectation value for a single color-octet insertion. The nuclear
length enhancement comes from the term with two field strengths.
Their relative separation is limited by the gluon correlation length,
while their common position can range along the remaining path.
Keeping this length-enhanced contribution, setting $n\cdot z=2s$ and
$n\cdot\tilde z=n\cdot\zeta+2s'$, and taking the contraction
$\bm k_\perp^2=-g_{\perp\alpha\beta}k_\perp^\alpha k_\perp^\beta$ gives
\begin{align}
\int d^2\bm k_\perp\,\bm k_\perp^2\,f_{q/A}\left (x,\bm k_\perp; \mu, \frac{\zeta_{\rm CS}}{\mu^2}\right )
=&-\frac{g^2}{4}\,g_{\perp\alpha\beta}
\int\frac{d(n\cdot\zeta)}{4\pi}\,e^{\frac i2 x(\bar n\cdot P)\,n\cdot\zeta}
\int_0^\infty\!d(n\cdot z)\int_{n\cdot\zeta}^\infty\!d(n\cdot\tilde z)
\nn\\
\times\Big\langle A\Big| \bar\chi_c^q(0)\,
\bar n\cdot F^\alpha\!\Big(\frac{\bar n}{2}n\cdot z\Big)\,
 & \frac{\slashed{\bar n}}{2}\,
\bar n\cdot F^\beta\!\Big(\frac{\bar n}{2}n\cdot\tilde z\Big)\,
\chi_c^q(\zeta)\Big|A\Big\rangle +\mathcal{O}\left(\frac{\Lambda_{\rm QCD}^2}{Q^2}\right).
\label{eq:app-broadening-correlator}
\end{align}
The lower integration limits place each field strength downstream of
its own quark endpoint. The two insertions lie on opposite sides of
the final-state cut, so their longitudinal positions can occur in
either order~\cite{Guo:1998rd}. The only longitudinal Fourier phase
is conjugate to the quark separation. The two gluon arguments of the
correlator are therefore evaluated at zero momentum fraction.

Equation~\eqref{eq:nuclear-independent} factorizes this matrix
element into the collinear quark distribution and the color-averaged
gluon-pair correlator in the spectator medium. To leading order in
the ratio of the quark separation to the remaining path, the two
lower limits can be set to zero. When the gluon correlation length
is also short compared with the path, the relative separation of the
pair can be integrated over the full light ray, as in
Eq.~\eqref{eq:nuclear-S-qhat}. The intrinsic nucleon contribution
is understood to be subtracted in the broadening below. With the
operator normalization of Eq.~\eqref{eq:nuclear-qhat-operator} and
the rest-frame path element of Eq.~\eqref{eq:nuclear-path-conversion},
we obtain
\begin{align}
\Delta\langle\bm k_\perp^2\rangle
& \equiv
\frac{1}{f_{q/A}(x)}\int d^2\bm k_\perp\,\bm k_\perp^2\,f_{q/A}\left (x,\bm k_\perp; \mu, \frac{\zeta_{\rm CS}}{\mu^2}\right ) \nn \\
& =\frac{\bar n\cdot P}{2M}\int_0^\infty d(n\cdot z)\,
\hat q(n\cdot z,b_\perp).
\label{eq:app-broadening-qhat}
\end{align}
Thus each element of the remaining rest-frame path contributes its
length times the local $\hat q$ to the broadening. For the uniform
medium of Eq.~\eqref{eq:twist4-qhat-const}, the integral gives
$\hat q(b_\perp)L(b_\perp)$ at fixed production point. Averaging with
the forward path distribution of Eq.~\eqref{eq:twist4-P-forward} gives
$3\hat qR_A/4$ for a uniform sphere. The color matrices in
Eq.~\eqref{eq:app-broadening-correlator} supply the factor
$C_F/(N_c^2-1)=1/(2N_c)$. With this factor included, the result agrees
with the quark-level broadening expressed with the prefactor
$4\pi^2\alpha_s/N_c$ in Ref.~\cite{Guo:1998rd}.

The path convention matters when comparing transport coefficients.
Reference~\cite{Ru:2019qvz} writes its quark--gluon correlator as
$T_{qg}(x,0,0,\mu^2)\simeq 9R_A f_{q/A}(x,\mu^2)\,\hat q(x,\mu)/(8\pi^2\alpha_s)$.
Inserting this relation into the quark-level broadening formula of
that reference gives $3R_A\hat q/2$, which is the mean length of the full chord through the production point in a uniform sphere. Our uniform-sphere average
weights the local coefficient by the mean remaining path $3R_A/4$, since only the medium downstream of the production point contributes.
For the same broadening and radius, the geometry-averaged coefficient
in Ref.~\cite{Ru:2019qvz} is therefore one half of the constant
coefficient in Eq.~\eqref{eq:app-broadening-qhat}.

\subsection{Inclusive DIS}

We now evaluate the transverse structure function in the same
one-pair approximation. We keep the transverse momentum in the
on-shell condition for the outgoing quark in the leading-order hard
part. In the forward kinematics, $\bar n\cdot q=-x_B\,\bar n\cdot P$
and $2P\cdot q=(\bar n\cdot P)(n\cdot q)=Q^2/x_B$, so the outgoing
quark has virtuality
\begin{equation}
p'^2=2 P\cdot q\,(x-x_B)-\bm k_\perp^2 .
\label{eq:app-onshell}
\end{equation}
For transverse photon polarizations, the contraction with
$-g_\perp^{\mu\nu}$ selects $n\cdot p'$ in the hard numerator.
At this order the numerator has no term proportional to
$\bm k_\perp^2$. The on-shell condition then fixes the momentum
fraction sampled by the hard scattering, giving
\begin{equation}
\frac{F_1^A(x_B,Q^2)}{A}
=\frac{1}{2A}\sum_q e_q^2\int d^2\bm k_\perp\,
f_{q/A}\!\left(x_B+\frac{\bm k_\perp^2}{2 P\cdot q},\bm k_\perp\right),
\label{eq:app-F1}
\end{equation}
where the sum includes quarks and antiquarks. The collinear term
reproduces Eq.~\eqref{eq:dis-leading-order-structure-functions}.
Expanding the distribution about $x=x_B$ at fixed $\bm k_\perp$ and
using Eq.~\eqref{eq:app-tmd-normalization} gives
\begin{equation}
\frac{F_1^A(x_B,Q^2)}{A}
\simeq\frac{1}{2A}\sum_q e_q^2\left[f_{q/A}(x_B)
+\frac{1}{2 P\cdot q}\,\frac{\partial}{\partial x}
\int d^2\bm k_\perp\,\bm k_\perp^2\,f_{q/A}\left (x,\bm k_\perp; \mu, \frac{\zeta_{\rm CS}}{\mu^2}\right )\Big|_{x=x_B}\right].
\label{eq:app-F1-expanded}
\end{equation}
The first term contains the zeroth moment. The second contains the
$x$ derivative of the moment that enters SIDIS broadening. In the
independent-scattering model used here, the zero-momentum spectator
correlator is taken to be independent of the momentum fraction of the
struck quark at fixed scale and production point. The length-enhanced
moment then factorizes as
$\Delta\langle\bm k_\perp^2\rangle f_{q/A}(x)$, and the derivative
acts on the collinear distribution. This yields
\begin{equation}
\frac{F_1^A(x_B,Q^2)}{A}
\simeq\frac{1}{2A}\sum_q e_q^2\left[f_{q/A}(x_B)
+x_B\,\frac{\Delta\langle\bm k_\perp^2\rangle}{Q^2}\,
f_{q/A}'(x_B)\right],
\label{eq:app-F1-shift}
\end{equation}
Equation~\eqref{eq:app-F1-shift} is the first-order expansion of the
translation $x_B\to x_B(1+\Delta\langle\bm k_\perp^2\rangle/Q^2)$.
At fixed path it reproduces Eq.~\eqref{eq:dis-shift}. Averaging over
production points gives the one-pair term in
Eq.~\eqref{eq:dis-structure-function}. The longitudinal projection
selects $\bar n\cdot p'=\bm k_\perp^2/(n\cdot p')$ in the hard
numerator, so the length-enhanced contribution to $F_L$ also depends
on the broadening through $\Delta\langle\bm k_\perp^2\rangle/Q^2$.

The two observables thus probe the same second transverse moment in
different ways. SIDIS measures the excess transverse
momentum squared. In the transverse structure function of inclusive
DIS, that excess enters as a shift of the sampled momentum fraction by
$x_B\,\Delta\langle\bm k_\perp^2\rangle/Q^2$. Once both observables
are averaged over production points in the same way,
Eqs.~\eqref{eq:app-broadening-qhat} and~\eqref{eq:app-F1-shift}
relate them at this order with no additional normalization factor.

Two conditions enter the comparison with nuclear DVCS. First, we
retain the length-enhanced rescattering at zero gluon momentum
fraction. The remaining combination of double-scattering terms in
Ref.~\cite{Guo:1998rd} is localized on the scale of a nucleon under
the short-coherence-length assumption. At sufficiently small $x_B$
this argument fails and those terms must also be included. In DVCS the relevant length is $1/(M\xi)$, which over the range $0.16\lesssim x_B\lesssim0.24$ of Sec.~\ref{sec:nuclear-parameterization} is between about $1.8$ and $2.6$~fm, comparable to the spacing between nucleons.

Second, the DVCS pair operator of Eq.~\eqref{eq:OPE-composite-pair-b}
has the same transverse and color contractions as
Eq.~\eqref{eq:app-broadening-correlator}, and its two field strengths
likewise have no mutual longitudinal ordering. The lower limits differ.
In SIDIS each integral starts at its quark endpoint. In the DVCS
amplitude both start at the chain position between the two currents.
When the current separation is short compared with the remaining path,
the leading length-enhanced term is insensitive to this difference.
The finite-path dependence is retained in the dispersive and surface
terms of Eqs.~\eqref{eq:twist4-dispersive-term}
and~\eqref{eq:twist4-surface-term}. It is for the length-enhanced shift
that the DVCS calculation uses the same $\hat q$ as SIDIS broadening,
with unit relative normalization.

\section{Coherent path distribution}
\label{app:geometry}

For a uniform sphere, the dependence of the nuclear amplitude on the
production point can be organized in terms of the remaining path
$L(b_\perp,z_N)$ of Eq.~\eqref{eq:twist4-production-path}. The coherent
distribution $\mathcal P_A(L,\xi,t)$ sums the production phases of
nucleons with the same remaining path. We retain the full phase of
Eq.~\eqref{eq:twist4-P} throughout this appendix. The distribution
used in Eq.~\eqref{eq:twist4-P-1d} is its real part.

The Fourier transform with respect to $L$ is
\begin{align}
\mathcal W_A(\kappa;\xi,t) & \equiv\int_0^{2R_A}dL\,e^{i\kappa L}\,
\mathcal P_A(L,\xi,t)\nn \\
& =\int d^2b_\perp\,dz_N\,\rho_A(b_\perp,z_N)\,
e^{i\Delta_\perp\cdot b_\perp+2i\xi Mz_N}\,e^{i\kappa L(b_\perp,z_N)}.
\label{eq:app-W}
\end{align}
Differentiation with respect to the conjugate variable $\kappa$ generates
the path moments,
\begin{equation}
\int_0^{2R_A}dL\,L^m\,\mathcal P_A(L,\xi,t)
=(-i)^m\,\partial_\kappa^m\mathcal W_A(\kappa;\xi,t)\Big|_{\kappa=0}.
\label{eq:app-moments}
\end{equation}
The zeroth moment gives the twist-two weight in
Eq.~\eqref{eq:sphere-FF-t}. The first moment weights the twist-four
shift in Eq.~\eqref{eq:twist4-shift-P}, and the $m$-th moment weights
the leading length-enhanced term with $m$ gluon pairs. In the
position-space representation of the resummed amplitude, $\kappa$ is
proportional to the current separation $n\cdot \zeta$. Equivalently, one
can integrate the translated nucleon GPD directly against
$\mathcal P_A$, as in Eq.~\eqref{eq:nuclear-resummed-result}.

\subsection{Reduction to one dimension}

At fixed $b_\perp$, let $s=\sqrt{R_A^2-b_\perp^2}$ be the half-length
of the chord. The production point ranges from $z_N=-s$ to $z_N=s$, and
the remaining path is $L=s-z_N$. Integrating over $z_N$ and the azimuth
of $b_\perp$ gives
\begin{equation}
\mathcal W_A(\kappa;\xi,t)
=4\pi\rho_0\int_0^{R_A}db_\perp\,b_\perp\,J_0(|\Delta_\perp|b_\perp)\,
e^{i\kappa s}\,\frac{\sin\!\big[(2\xi M-\kappa)s\big]}{2\xi M-\kappa}.
\label{eq:app-W-1d}
\end{equation}
As $\kappa\to2\xi M$, the ratio $\sin[(2\xi M-\kappa)s]/(2\xi M-\kappa)$
tends to $s$, so the integrand is regular. The same geometry gives the distribution at fixed $L$
by setting $z_N=s-L$ in Eq.~\eqref{eq:twist4-P}.

Changing variables from $b_\perp$ to $s$ gives
$b_\perp\,db_\perp=-s\,ds$. The factor of $s$ in the measure can be
generated by differentiating the function
\begin{equation}
\mathcal K_A(q;\Delta_\perp)\equiv
\int_0^{R_A}ds\,J_0\!\left(|\Delta_\perp|\sqrt{R_A^2-s^2}\right)e^{iqs},
\label{eq:app-K-def}
\end{equation}
with respect to $q$. Equation~\eqref{eq:app-W-1d} then becomes
\begin{equation}
\mathcal W_A(\kappa;\xi,t)
=-\frac{2\pi\rho_0}{2\xi M-\kappa}
\Big[\partial_q\mathcal K_A(q;\Delta_\perp)\big|_{q=2\xi M}
-\partial_q\mathcal K_A(q;\Delta_\perp)\big|_{q=2\kappa-2\xi M}\Big].
\label{eq:app-W-K}
\end{equation}
The first derivative is evaluated at the downstream end of the chord,
where $L=0$ and only the production phase remains. The second is
evaluated at the upstream end, where $L=2s$ and the path contributes
the additional phase $2\kappa s$.

\subsection{Integrating the longitudinal distance}

The cosine transform is a Sonine--Gegenbauer integral,
\begin{align}
{\rm Re}\,\mathcal K_A(q;\Delta_\perp)
& =\int_0^{R_A}ds\,J_0\!\left(|\Delta_\perp|\sqrt{R_A^2-s^2}\right)\cos(qs) \nn \\
& =\frac{\sin\!\left(R_A\sqrt{\Delta_\perp^2+q^2}\right)}{\sqrt{\Delta_\perp^2+q^2}}.
\label{eq:app-K-re}
\end{align}
At $\kappa=0$ the imaginary part of $\mathcal K_A$ drops out of
Eq.~\eqref{eq:app-W-K}, and the real part gives the uniform-sphere
form factor of Eq.~\eqref{eq:sphere-FF-t}. For the sine transform
at finite $\Delta_\perp$, we expand $\sin(qs)$ in odd powers of $s$.
Using $s^{2n+1}ds=-(R_A^2-b_\perp^2)^n\,b_\perp\,db_\perp$, each
term can be integrated with Sonine's first integral,
\begin{equation}
\int_0^{R_A}db\,b\,(R_A^2-b^2)^nJ_0(|\Delta_\perp|b)
=\frac{2^nn!\,R_A^{n+1}}{|\Delta_\perp|^{n+1}}\,J_{n+1}(|\Delta_\perp|R_A).
\label{eq:app-sonine}
\end{equation}
The resulting series is
\begin{equation}
{\rm Im}\,\mathcal K_A(q;\Delta_\perp)
=R_A\sum_{n=0}^{\infty}(-1)^n\,\frac{2^nn!}{(2n+1)!}\,(qR_A)^{2n+1}\,
\frac{J_{n+1}(|\Delta_\perp|R_A)}{(|\Delta_\perp|R_A)^{n+1}}.
\label{eq:app-K-im}
\end{equation}
The series converges for all real $q$. At large $|q|R_A$, many terms
can be needed to reproduce the oscillations of the integral. At
$\Delta_\perp=0$ the Bessel factor in Eq.~\eqref{eq:app-K-def} is
unity, and both parts follow directly from
$\mathcal K_A(q;0)=i\left(1-e^{iqR_A}\right)/q$.

\subsection{First moment}

Differentiating Eq.~\eqref{eq:app-W-K} once gives the geometric weight
of the twist-four shift,
\begin{equation}
-i\,\partial_\kappa\mathcal W_A(\kappa;\xi,t)\Big|_{\kappa=0}
=-\frac{i}{2\xi M}\Big[\mathcal W_A(0;\xi,t)
+4\pi\rho_0\,\partial_q^2\mathcal K_A(q;\Delta_\perp)\big|_{q=-2\xi M}\Big].
\label{eq:app-m1-K}
\end{equation}
The limit $\xi\to0$ is regular. At $\xi=0$ the two terms in brackets
cancel because
$4\pi\rho_0\,\partial_q^2\mathcal K_A(0;\Delta_\perp)=-\mathcal W_A(0;0,t)$.
At fixed $\Delta_\perp$, the imaginary part of the bracket starts at
linear order in $\xi$ and the real part at quadratic order. Writing
$u=R_A\sqrt{\Delta_\perp^2+4\xi^2M^2}\simeq R_A\sqrt{-t}$
as in Eq.~\eqref{eq:sphere-FF-t}, we obtain
\begin{align}
-i\,\partial_\kappa\mathcal W_A(\kappa;\xi,t)\Big|_{\kappa=0}
={}&\frac{2\pi\rho_0}{\xi M}\int_0^{R_A}db_\perp\,b_\perp\,
J_0(|\Delta_\perp|b_\perp)\,s\,\sin(2\xi Ms)
\nn\\
&-6iA\,\xi MR_A^2\,
\frac{(3-u^2)\sin u-3u\cos u}{u^5}.
\label{eq:app-m1}
\end{align}
The two terms follow from $L=s-z_N$. The half-chord $s$ is even under
$z_N\to-z_N$ and gives the real part of the moment. The depth term $-z_N$
is odd and gives the imaginary contribution on the second line.
This contribution equals $i$ times the derivative of the twist-two
weight with respect to $2\xi M$ at fixed $\Delta_\perp$. For the
real part, Eq.~\eqref{eq:app-K-im} gives
\begin{equation}
{\rm Re}\left[-i\,\partial_\kappa\mathcal W_A\Big|_{\kappa=0}\right]
=3AR_A\sum_{n=0}^{\infty}(-1)^n\,\frac{2^{n+1}(n+1)!}{(2n+1)!}\,
(2\xi MR_A)^{2n}\,
\frac{J_{n+2}(|\Delta_\perp|R_A)}{(|\Delta_\perp|R_A)^{n+2}}.
\label{eq:app-m1-series}
\end{equation}
At $\xi=0$ only the first term survives, giving the half-chord-weighted
transverse form factor
$6AR_A\,J_2(|\Delta_\perp|R_A)/(|\Delta_\perp|R_A)^2$.
As $\Delta_\perp\to0$ this tends to $A\cdot3R_A/4$, the number of
nucleons times their mean remaining path.

\subsection{Limits}

In the forward limit, $\xi=0$ and $\Delta_\perp=0$, all production
points contribute in phase. Equation~\eqref{eq:twist4-P-forward} then
gives the normalized path distribution after division by $A$. Its
characteristic function is
\begin{equation}
\frac{\mathcal W_A(\kappa;0,0)}{A}
=\frac32\left[\frac{i}{2\kappa R_A}-\frac{2e^{2i\kappa R_A}}{(2\kappa R_A)^2}
+\frac{2i\left(1-e^{2i\kappa R_A}\right)}{(2\kappa R_A)^3}\right].
\label{eq:app-W-forward}
\end{equation}
The first two moments are $\langle L\rangle=3R_A/4$ and
$\langle L^2\rangle=4R_A^2/5$.

A closed form also follows at $t_{\rm min}$ for finite $\xi$.
Here $\Delta_\perp=0$, so the transverse Bessel factor is unity.
At fixed $0\leq L\leq2R_A$ the allowed half-chords range from $L/2$
to $R_A$. Integrating over this interval gives
\begin{align}
\mathcal P_A(L,\xi,t_{\rm min})
& =2\pi\rho_0 \nn \\
&\times \left[
e^{2i\xi M(R_A-L)}\left(\frac{R_A}{2i\xi M}+\frac{1}{4\xi^2M^2}\right)
-e^{-i\xi ML}\left(\frac{L}{4i\xi M}+\frac{1}{4\xi^2M^2}\right)\right].
\label{eq:app-P-tmin}
\end{align}
The first term comes from the upper limit $s=R_A$, on the beam axis, where
$z_N=R_A-L$. The second comes from the lower limit $s=L/2$, on the upstream
surface, where the remaining path is the full chord. As $\xi\to0$,
their sum gives Eq.~\eqref{eq:twist4-P-forward}. The first moment is
\begin{align}
\int_0^{2R_A}dL\,L\,\mathcal P_A(L,\xi,t_{\rm min})
= & \frac{3AR_A}{u^4} \Big\{\big[(2-u^2)\cos u+2u\sin u-2\big] \nn \\
&
-i\big[(3-u^2)\sin u-3u\cos u\big]\Big\},
\label{eq:app-m1-tmin}
\end{align}
where $u=2\xi MR_A$. For small $u$ the first moment is
$A\cdot3R_A/4\,[1-\tfrac{8i}{15}\xi MR_A]$ through linear order.
For large $u$ its leading behavior is $-(3AR_A/u^2)\,e^{-iu}$.

For $\xi MR_A\gg1$ the production phase oscillates along each chord.
If $g(L)$ varies slowly over the length $1/(2\xi M)$, integration by
parts in $z_N$ gives the leading endpoint contribution,
\begin{equation}
\int_{-s}^{s}dz_N\,e^{2i\xi Mz_N}\,g(s-z_N)
\simeq\frac{e^{2i\xi Ms}\,g(0)-e^{-2i\xi Ms}\,g(2s)}{2i\xi M}.
\label{eq:app-Z-ends}
\end{equation}
The remaining transverse integral is dominated by the two points
where the momentum transfer is normal to the nuclear surface.
For momentum transfer close to the longitudinal direction,
$|\Delta_\perp|\ll 2\xi M$, one can see this explicitly by expanding
$s\simeq R_A-b_\perp^2/(2R_A)$. The stationary points in this
approximation are at $b_\perp=\pm\Delta_\perp R_A/(2\xi M)$, and
the Gaussian integral samples an area of order $\pi R_A/(\xi M)$ at
each end. The phase at the stationary point and the remaining path
at the upstream end have the respective expansions
$2\xi MR_A+\Delta_\perp^2R_A/(4\xi M)\simeq R_A\sqrt{-t}$ and
$2R_A-\Delta_\perp^2R_A/(4\xi^2M^2)\simeq4\xi MR_A/\sqrt{-t}$.

Combining these expansions, the two ends give Eq.~\eqref{eq:twist4-P-edge}. Away from cancellations of the leading term, the
relative corrections are of order $1/(R_A\sqrt{-t})$ in this
large-transfer limit. For $g=1$, both ends contribute to the leading
twist-two weight $-3A\cos(R_A\sqrt{-t})/(R_A\sqrt{-t})^2$. For
$g(L)=e^{i\kappa L}$ the same expression gives $\mathcal W_A$ when
$|\kappa|\ll2\xi M$. For $g(L)=L$ the downstream end has zero
weight, and the upstream end alone gives
$-\frac{3A}{2(R_A\sqrt{-t})^2}\,\frac{4\xi MR_A}{\sqrt{-t}}\,e^{-iR_A\sqrt{-t}}$, whose real part, with $\cos(R_A\sqrt{-t})$, is the weight used in the main text.
When $\xi MR_A\lesssim1$, oscillations no longer isolate the ends
of a typical chord. The forward limit follows from
Eq.~\eqref{eq:app-m1} or Eq.~\eqref{eq:app-W-forward}.

\subsection{Summary}

For a uniform sphere, the twist-two weight and the imaginary part of
the first moment have elementary expressions at arbitrary momentum
transfer. The real part of the first moment can be evaluated from the
single integral in Eq.~\eqref{eq:app-m1} or the series in
Eq.~\eqref{eq:app-m1-series}. At zero transverse transfer,
Eq.~\eqref{eq:app-P-tmin} gives the full path distribution for any
skewness. These results provide checks on the geometric integration.
For the heavy nuclei considered in Sec.~\ref{sec:n-Numerics},
$2\xi MR_A$ is typically between five and ten, where corrections to
the surface approximation remain appreciable. The predictions
therefore use direct integration with the realistic densities of
Sec.~\ref{sec:nuclear-parameterization}.

\bibliographystyle{JHEP}
\bibliography{bib}
\end{document}